\documentclass[sigconf, nonacm]{acmart}

\newcommand\vldbdoi{XX.XX/XXX.XX}
\newcommand\vldbpages{XXX-XXX}
\newcommand\vldbvolume{20}
\newcommand\vldbissue{1}
\newcommand\vldbyear{2027}
\newcommand\vldbauthors{\authors}
\newcommand\vldbtitle{\shorttitle} 
\newcommand\vldbavailabilityurl{https://github.com/hyojeongyunn/search-knobs-to-workload-depth}
\newcommand\vldbpagestyle{plain} 

\usepackage{enumitem}
\theoremstyle{acmdefinition}
\newtheorem{problem}{Problem}
\theoremstyle{acmplain}
\usepackage{caption}
\usepackage{array}
\usepackage{multirow}
\usepackage{subcaption}
\usepackage{placeins}
\usepackage{float}
\usepackage{amsmath}
\usepackage{stfloats}
\usepackage{tcolorbox}   % prompt box in the appendix

\newcommand{\squishlist}{
   \begin{list}{$\bullet$}
    { \setlength{\itemsep}{1pt}
      \setlength{\parsep}{0pt}
      \setlength{\topsep}{2pt}
      \setlength{\partopsep}{0pt}
      \setlength{\listparindent}{-2pt}
      \setlength{\itemindent}{-5pt}
      \setlength{\leftmargin}{1.5em}
      \setlength{\labelwidth}{0em}
      \setlength{\labelsep}{0.5em} 
    } 
}
\newcommand{\squishlistend}{
    \end{list}  }

\AtBeginDocument{%
  }

\begin{document}

\title[From Search Knobs to Workload Depth: Workload-Calibrated ANNS Evaluation for Cross-Modal Retrieval]{%
  From Search Knobs to Workload Depth: Workload-Calibrated ANNS Evaluation for Cross-Modal Retrieval%
  \texorpdfstring{\\\phantom{X}}{}%
}

\author{Hyojeong Yun}
\affiliation{
  \institution{POSTECH}
}
\email{hjyun@dblab.postech.ac.kr}

\author{Hyunjoon Kim}\authornotemark[1]
\affiliation{
  \institution{Hanyang University}
}
\email{hyunjoonkim@hanyang.ac.kr}

\author{Wook-Shin Han}
\authornote{Corresponding authors}
\affiliation{
  \institution{GSAI, POSTECH}
}
\email{wshan@dblab.postech.ac.kr}

\begin{abstract}
Approximate Nearest Neighbor Search (ANNS) benchmarks commonly compare indexes at fixed small retrieval depths such as \(K=10\) or \(K=100\). This convention can misrepresent cross-modal candidate generation, where the first-stage index must retrieve a candidate pool large enough to include task positives for a downstream reranker. We show that this depth is a workload property rather than a benchmark constant: on image--text workloads, the exact embedding depth needed for semantic coverage can range from hundreds to hundreds of thousands of candidates.

We present a workload-calibrated experimental analysis of ANNS indexes in this large-\(K\) regime. We distinguish \emph{semantic coverage depth}, which measures how deep exact embedding search must retrieve to include task positives at a target coverage level, from \emph{reranker-effective depths}, which identify representative measured depths with near-optimal downstream utility. Using these depths, we re-eval\-u\-ate rep\-re\-sen\-ta\-tive raw-distance graph, out-of-dis\-tri\-bu\-tion (OOD)-spe\-cial\-ized graph, graph--quanti\-zation hybrid, par\-ti\-tion-based, and scan-like methods under both \(K\)NN-Recall@\(K\) and task-level Target-Hit@\(K\).

Our results show that ANNS leaderboards are depth-dependent. Graph--quantization hybrids such as SymphonyQG are strong at shallow and moderate depths, but workload-calibrated depths expose different winners depending on the dataset, depth, and accuracy objective. Representative latency breakdowns explain this shift: raw graph search increasingly exposes frontier and visited-state costs, compressed graph search reduces scoring cost while retaining traversal overhead, and partition-based methods can benefit from contiguous scoring over selected partitions. These findings support depth-aware ANNS evaluation: measure semantic coverage and reranker utility, specify the accuracy objective, and compare routing and scoring implementations at the resulting depths.
\end{abstract}
\settopmatter{printfolios=true}
\maketitle

\pagestyle{\vldbpagestyle}
\begingroup\small\noindent\raggedright\textbf{PVLDB Reference Format:}\\
\vldbauthors. \vldbtitle. PVLDB, \vldbvolume(\vldbissue): \vldbpages, \vldbyear.\\
\href{https://doi.org/\vldbdoi}{doi:\vldbdoi}
\endgroup
\begingroup
\renewcommand\thefootnote{}\footnote{\noindent
This work is licensed under the Creative Commons BY-NC-ND 4.0 International License. Visit \url{https://creativecommons.org/licenses/by-nc-nd/4.0/} to view a copy of this license. For any use beyond those covered by this license, obtain permission by emailing \href{mailto:info@vldb.org}{info@vldb.org}. Copyright is held by the owner/author(s). Publication rights licensed to the VLDB Endowment. \\
\raggedright Proceedings of the VLDB Endowment, Vol. \vldbvolume, No. \vldbissue\ %
ISSN 2150-8097. \\
\href{https://doi.org/\vldbdoi}{doi:\vldbdoi} \\
}\addtocounter{footnote}{-1}\endgroup

\ifdefempty{\vldbavailabilityurl}{}{
\vspace{.3cm}
\noindent\begin{minipage}{\linewidth}
\begingroup\small\noindent\raggedright\textbf{PVLDB Artifact Availability:}\\
The source code, data, and/or other artifacts have been made available at \url{\vldbavailabilityurl}.
\endgroup
\end{minipage}\par
}

\vspace{-1em}

\section{Introduction}
\label{sec:introduction}

Approximate Nearest Neighbor Search (ANNS) is a core primitive in modern vector data systems~\cite{weaviate2016, milvus2019, qdrant2021}, supporting retrieval-aug\-mented generation~\cite{lewis2020retrieval, guu2020retrieval, abootorabi2025ask}, recommendation~\cite{covington2016deep}, multimodal search~\cite{radford2021learning, li2021align}, and large-scale semantic retrieval~\cite{karpukhin2020dense}. Over the past decade, ANNS benchmarks have provided the main empirical basis for choosing among index families, typically by comparing recall--throughput trade-offs at fixed retrieval depths such as \(K=10\) or \(K=100\)~\cite{aumuller2020ann,simhadri2022results,aumuller2026results}. These benchmarks have been invaluable for standardizing evaluation, but they also embed an implicit assumption: the retrieval depth used in the benchmark is close to the depth at which real workloads operate.\looseness=-1

Beyond research benchmarks, commercial vector-search systems also expose practical knobs for navigating the recall--latency trade-off. For example, the systems provide parameters such as \(topK\) or \(limit\) for the number of returned results, search-breadth controls such as \(nprobe\) or \(ef\), and quantization controls~\cite{pinecone_drn,pinecone_query_api,milvus_ivf_flat,milvus_hnsw,qdrant_search,qdrant_quantization}. These documents provide useful operational guidance: expanding the search breadth can improve recall but increases latency, and quantization can reduce cost with possible accuracy trade-offs. However, this guidance is necessarily knob-level. It does not answer a workload-level question that arises in cross-modal retrieval: before tuning the knobs, what retrieval depth should the system evaluate, and does the index family that is best at \(K=10\) or \(K=100\) remain best at the depth required by the task?\looseness=-1

Cross-modal candidate generation breaks this assumption because retrieval depth is a workload requirement, not a benchmark constant. In a two-stage image--text retrieval pipeline~\cite{sun2021lightningdot, li2021align, li2022blip, geigle2022retrieve, li2022mplug, li2023blip}, the first-stage ANNS index is not merely asked to return the exact geometric nearest neighbors of an embedding. It must return a candidate pool deep enough to contain task-relevant positives so that a downstream reranker can identify the final answer. Because text and image embeddings are aligned only imperfectly \cite{liang2022mind, cai2026value}, task positives may appear far below the top \(10\) or top \(100\) embedding neighbors. Thus, the relevant operating point is determined by how deep the candidate pool must be to achieve semantic coverage and by how far deeper retrieval remains useful to the reranker. The same two-stage structure underlies text--video~\cite{miech2021thinking, tian2024eercf}, text--audio~\cite{chen2023vast, yee2026voicetrace}, and spoken-query document retrieval~\cite{lin2024speechdpr}. We use image--text workloads because they provide large public corpora with relevance annotations and single-vector encoders compatible with the evaluated indexes. We also measure coverage depth on a text-to-video workload (Supplementary Section~\ref{sec:appendix_video}).\looseness=-1

This depth question has become more important because modern ANNS systems no longer fit a simple graph-versus-cluster taxonomy. 
Recent systems combine routing choices, such as graph traversal, out-of-distribution (OOD)-aware graph construction, partition routing, and scan-like candidate generation, with scoring choices, such as full-precision distance computation, quantized scoring, implicit index-internal rescoring, and optimized memory layouts~\cite{malkov2018efficient,jayaram2019diskann,jaiswal2022ood,chen2024roargraph,yue2026efficient,gou2025symphonyqg,gao2025extendedrabitq,li2026saq,zhong2025vsag,guo2020accelerating,jaasaari2024lorann,douze2025faiss}. Consequently, the central question is not whether one nominal family universally dominates another. The question is how these designs behave at the retrieval depths that cross-modal workloads actually require.\looseness=-1

What remains missing is a workload-calibrated evaluation that connects these practical knobs to the retrieval depths required by cross-modal tasks. Existing OOD-oriented, quantization-oriented, and graph-optimization papers primarily optimize index-level accuracy and throughput under fixed index-centric protocols, typically reporting \(K\)NN recall against exact embedding neighbors~\cite{jaiswal2022ood,chen2024roargraph,yue2026efficient,gou2025symphonyqg,gao2025extendedrabitq}. Commercial system documentation explains how to tune search breadth and quantization once an operating point is chosen~\cite{milvus_ivf_flat,qdrant_search,qdrant_quantization}. These are valuable but complementary forms of guidance. Neither body of literature directly answers the system questions for a cross-modal two-stage pipeline: how deep must the first-stage candidate pool be to cover semantic positives, how much of that depth is useful to the reranker, and which index family is fastest under those workload-implied depths?
Conversely, task-centric retrieval studies show that embedding nearest-neighbor recall may not align perfectly with downstream utility, but they do not systematically re-evaluate ANNS index families at the depths implied by the task~\cite{chen2025reveal}. This paper fills that gap.\looseness=-1

We choose evaluation depths from exact retrieval and measured reranker utility before comparing indexes. \emph{Semantic coverage depth} is the smallest exact-retrieval depth that includes at least one task positive for a target fraction of queries. The \emph{reranker-effective useful-depth region} contains measured depths whose utility is within a specified tolerance of the observed maximum. When saturation is observed, we select representative depths from this region for index evaluation. These are evaluation points, not necessarily depths worth serving: additional candidates may provide little benefit at a much higher cost. The serving depth also depends on the accuracy objective and latency budget. Section~\ref{sec:depth} introduces a rank-inflation model to explain why target ranks can grow, but all evaluation depths are measured rather than predicted from the model.\looseness=-1

Our analysis identifies findings that are not visible from conventional small-\(K\) evaluation or generic knob-level tuning guidance. Across real image--text workloads, the depth needed to cover semantic positives can be orders of magnitude larger than \(K=10\) or \(K=100\). When representative ANNS indexes are re-evaluated at these workload-implied depths, leaderboard rankings become unstable: conclusions drawn from conventional small-\(K\) settings do not reliably transfer. The instability is not merely a matter of returning more results: representative latency breakdowns show that the dominant cost term changes with depth.\looseness=-1

The primary contribution of this paper is therefore a workload-calibrated experimental analysis and practical selection guidance, not another ANNS index. Our contributions are as follows.\looseness=-1

\begin{figure}[t]
\centering
\includegraphics[width=\linewidth]{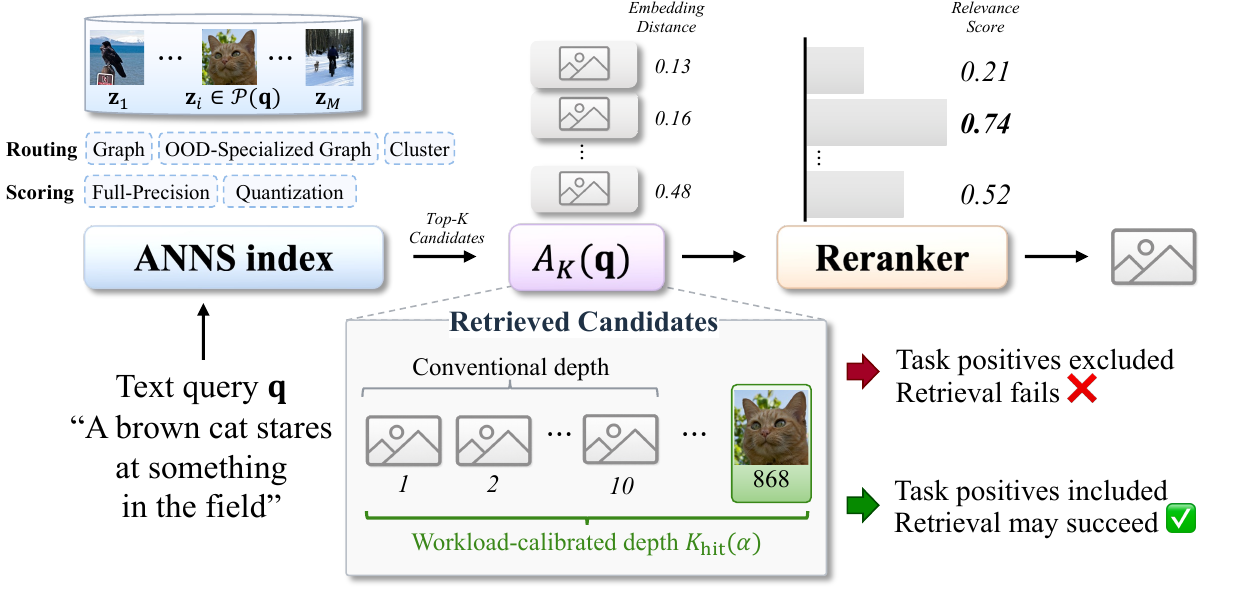}
\caption{Two-stage cross-modal retrieval. The index retrieves candidates by embedding distance, and the reranker orders them by relevance. In this example, the task positive is absent at the conventional depth but included at \(K_{\mathrm{hit}}(\alpha)\).}
\label{fig:motivation}
\vspace{-2em}
\end{figure}

\begin{itemize}[topsep=2pt, itemsep=2pt, parsep=0pt, partopsep=0pt, leftmargin=*, labelsep=0.2em]
\item \textbf{Workload-calibrated depth measurement.}
We measure work\-load-calibrated retrieval depths for cross-modal candidate generation and distinguish \emph{semantic coverage depth} from the \emph{reranker-effective useful-depth region}.\looseness=-1
\item \textbf{Broad comparison under workload-implied depths.}
We re-evaluate representative raw-distance graph, OOD-specialized graph, graph--quantization hybrid, partition-based, and scan-like methods under a common workload-calibrated protocol. The comparison shows that leaderboard rankings are unstable across retrieval depths: conclusions drawn from conventional evaluations at \(K=10\) or \(K=100\) do not reliably transfer to workload-implied retrieval depths.\looseness=-1
\item \textbf{Mechanistic cost diagnosis.}
As \(K\) grows, raw-distance graph search increasingly pays frontier and visited-state management costs; compressed graph--quantization hybrids reduce scoring cost but retain graph-traversal overhead; and partition-based methods can benefit from contiguous scoring over selected partitions.\looseness=-1
\item \textbf{Diagnostic intervention.}
We use frontier/result decoupling as a diagnostic intervention rather than as a new production index. The intervention shows that part of the graph-search penalty is induced by coupling the exploration capacity to the returned-candidate depth (\(L \ge K\)), although the benefit is implementation-dependent and limited when high \(K\)NN recall or extreme \(K\) still requires broad graph traversal.\looseness=-1
\item \textbf{Depth-aware selection guidance.}
We convert workload depth measurements and latency diagnosis into a practical index selection rule. Graph--quantization hybrids can extend graph competitiveness into shallow and moderate candidate depths. At deeper workload-calibrated depths, partition- or cluster-routing methods with compact scoring often become competitive and sometimes dominate, depending on the dataset, depth, and accuracy objective. Thus, index selection should follow workload depth and task objective, rather than defaulting to a fixed small-\(K\) leaderboard or a generic search-breadth knob.\looseness=-1
\end{itemize}

The rest of this paper is organized as follows. Section~\ref{sec:background} reviews cross-modal retrieval pipelines, evaluation vocabulary, and modern ANNS index families. Section~\ref{sec:depth} defines workload-calibrated retrieval depths and presents the rank-inflation model. Section~\ref{sec:experiments} describes the common comparison setting, reports the broad index comparison across depth regimes, and analyzes the cost mechanisms behind the ranking shifts. Section~\ref{sec:discussion} distills the results into depth-aware selection guidance and discusses limitations.\looseness=-1
\vspace{-1em}
\section{Background and Evaluation Scope}
\label{sec:background}

To compare indexes at task-relevant depths, we first distinguish candidate coverage from nearest-neighbor recall and describe the routing and scoring designs evaluated in this study.\looseness=-1

\vspace{-1em}
\subsection{Cross-Modal Retrieval as Candidate Generation}
\label{sec:background-crossmodal}
We define cross-modal retrieval as follows.\looseness=-1
\vspace{-0.5em}
\begin{problem}[Cross-modal retrieval]
\label{prob:cross-modal-retrieval}
Given a database \(\mathcal{X}\) of \(M\) objects from one modality, a query \(q\) from another modality with a task-specified set \(\mathcal{R}(q)\subseteq\mathcal{X}\) of objects relevant to \(q\), and an output size \(1\le k\le M\), return an ordered list of \(k\) distinct objects from \(\mathcal{X}\) that ranks the objects in \(\mathcal{R}(q)\) as highly as possible.\looseness=-1
\end{problem}
\vspace{-0.5em}

We study a two-stage implementation of Problem~\ref{prob:cross-modal-retrieval}~\cite{sun2021lightningdot, li2021align, li2022blip, geigle2022retrieve, li2022mplug, li2023blip}. A dual encoder maps \(q\) and each object \(x_i\in\mathcal{X}\) to a shared embedding space, producing \(\mathbf{q}\) and \(\mathbf{z}_i\), respectively. We denote the database embeddings by \(\mathcal{D}=\{\mathbf{z}_1,\ldots,\mathbf{z}_M\}\), and the embeddings of the objects in \(\mathcal{R}(q)\), which we call \emph{task positives} and take from benchmark annotations, by \(\mathcal{P}(\mathbf{q})\subseteq\mathcal{D}\). The first stage, \emph{candidate generation}, uses an ANNS index to return a candidate set \(A_K(\mathbf{q})\subseteq\mathcal{D}\), with \(|A_K(\mathbf{q})|=K\), by approximately retrieving the nearest neighbors under the embedding distance. The second stage, \emph{reranking}, applies a downstream reranker that scores the original query against the objects represented by these candidates and returns the top \(k\) objects. Here \(k\le K\le M\): \(k\) is the final output size, whereas \(K\) is the first-stage candidate depth studied in this paper.\looseness=-1

The candidate pool must contain task positives for the reranker to recover them, and task positives need not coincide with the closest embedding neighbors. Thus, a first-stage index may have high \(K\)NN recall while excluding every task positive, or include at least one task positive despite imperfect overlap with the exact top-\(K\) neighbors. Figure~\ref{fig:motivation} illustrates this, and Section~\ref{sec:background-metrics} formalizes candidate coverage as Target-Hit@\(K\).\looseness=-1

We therefore treat \(K\) as a workload-calibrated quantity determined by semantic coverage and downstream reranker behavior, and compare index families only after measuring these depths.\looseness=-1

\begin{table*}[t]
\centering
\footnotesize
\caption{Modern ANNS methods should be organized by both routing path and scoring representation. This two-axis taxonomy avoids a misleading graph-versus-cluster dichotomy and explains why graph--quanti\-zation hybrids, optimized graph frameworks, and modern quantizers matter for large-\(K\) evaluation.}
\label{tab:design-space}
\vspace{-1.5em}
\begin{tabular}{p{0.18\textwidth}p{0.20\textwidth}p{0.25\textwidth}p{0.30\textwidth}}
\toprule
\textbf{Routing/access path} &
\textbf{Representative methods} &
\textbf{Scoring/compression choices} &
\textbf{Role in this paper} \\
\midrule
Raw-distance graph &
HNSW, Vamana &
Full-precision distance &
Exposes frontier/result management, visited-state maintenance, and random-access traversal costs. \\
\addlinespace
OOD-specialized graph &
RobustVamana, RoarGraph, CDMG &
Full-precision distance &
Tests whether small-\(K\) OOD graph advantages transfer to workload-calibrated depths. \\
\addlinespace
Graph--quantization hybrid &
SymphonyQG, HNSW+Ext-RaBitQ, VSAG &
Ext-RaBitQ quantization, FastScan-style scoring, scalar quantization, implicit index-internal rescoring &
Separates reductions in distance-computation cost from residual graph traversal and candidate-management costs. \\
\addlinespace
Partition/cluster routing &
IVF variants, ScaNN, LoRANN &
PQ, anisotropic quantization, reduced-rank regression, RaBitQ/Ext-RaBitQ/SAQ scoring &
Tests when selected-list scoring and compact representations become favorable at deeper \(K\). \\
\addlinespace
Scan-like candidate generation &
Flat search, compressed scan, batched scan &
Exact or quantized scoring &
Checks whether broad contiguous scoring becomes competitive when useful \(K\) is very deep. \\
\bottomrule
\end{tabular}

\vspace{-1em}
\end{table*}

\begin{table}[tbp]
\centering
\footnotesize
\caption{Objective-to-metric map for cross-modal ANNS evaluation. Each metric answers a different systems question, so leaderboard conclusions should always state both the metric and the retrieval depth.}
\label{tab:objective_metric_map}
\vspace{-1.5em}
\begin{tabular}{p{0.30\linewidth}p{0.28\linewidth}p{0.32\linewidth}}
\toprule
\textbf{Question} & \textbf{Metric/depth} & \textbf{Interpretation} \\
\midrule
Can the index approximate exact embedding search? &
\(K\)NN-Recall@\(K\) &
Index-level fidelity to exact nearest neighbors. \\
\addlinespace
Does the candidate pool include a task positive? &
Target-Hit@\(K\) &
Task-level candidate coverage for the reranker. \\
\addlinespace
How deep must exact embedding search go? &
\(K_{\mathrm{hit}}(\alpha)\) &
Workload-required depth, independent of index quality. \\
\addlinespace
Which near-optimal depths are selected for evaluation? &
\(\mathcal{K}_{\mathrm{util}}\) &
Representative measured depths with near-optimal reranking utility. \\
\addlinespace
Which index should serve this workload? &
QPS at \(K\in\mathcal{K}_{\mathrm{eval}}\) under an accuracy target &
Depth- and objective-specific index choice. \\
\bottomrule
\end{tabular}

\vspace{-2em}
\end{table}

\vspace{-1em}
\subsection{Retrieval Objectives and Depth Notions}
\label{sec:background-metrics}
We separate index-level accuracy from task-level candidate coverage because they answer different systems questions. Index-level accuracy asks whether an approximate search method reproduces the exact embedding nearest neighbors. Task-level coverage asks whether the candidate pool contains at least one semantic positive for the reranker. Both views are useful, but using one metric name for both would make later leaderboard comparisons ambiguous.\looseness=-1

Let \(E_K(\mathbf{q})\) be the exact top-\(K\) embedding-neighbor set of query \(\mathbf{q}\). Using the candidate sets \(A_K(\mathbf{q})\) from Section~\ref{sec:background-crossmodal}, we define \emph{\(K\)NN-Recall@\(K\)} as the standard index-level overlap.
\vspace{-0.2em}
\begin{equation}
K\mathrm{NN\text{-}Recall@}K=
\frac{1}{|\mathcal{Q}|}
\sum_{\mathbf{q}\in\mathcal{Q}}
\frac{|A_K(\mathbf{q})\cap E_K(\mathbf{q})|}{K}.
\label{eq:knn-recall}
\end{equation}
\vspace{-0.2em}
This metric measures fidelity to exact embedding search. It is not, by itself, a task-level measure of whether the downstream reranker receives a useful candidate pool.\looseness=-1

Using the same candidate and task-positive sets, we define \emph{Target-Hit@\(K\)} as the fraction of queries whose candidate pool contains at least one task positive:
\vspace{-0.2em}
\begin{equation}
\mathrm{Target\text{-}Hit@}K=
\frac{1}{|\mathcal{Q}|}
\sum_{\mathbf{q}\in\mathcal{Q}}
\mathbf{1}\{A_K(\mathbf{q})\cap \mathcal{P}(\mathbf{q})\neq \emptyset\}.
\label{eq:target-hit}
\end{equation}
\vspace{-0.2em}
We deliberately use the term \emph{hit} rather than \emph{recall}. In the ANNS literature, recall commonly refers to overlap with exact geometric neighbors; using the same word for task-positive inclusion would obscure whether a result reflects index fidelity or task coverage.\looseness=-1

Semantic coverage depth measures the workload's required candidate depth independently of any approximate index. For a target coverage level \(\alpha\), the semantic coverage depth is
\vspace{-0.2em}
\begin{equation}
K_{\mathrm{hit}}(\alpha)
=
\min\left\{
K:
\frac{1}{|\mathcal{Q}|}
\sum_{\mathbf{q}\in\mathcal{Q}}
\mathbf{1}\{E_K(\mathbf{q})\cap \mathcal{P}(\mathbf{q})\neq \emptyset\}
\ge \alpha
\right\}.
\label{eq:k-hit}
\end{equation}
\vspace{-0.2em}
This definition asks how deep exact embedding search must go before task positives are usually present. It is therefore a property of the embedding model, dataset, and query distribution, not of HNSW, Vamana, IVF, or any other index.\looseness=-1

We use reranker-effective depths to select evaluation points with near-optimal downstream utility. Let \(U(K)\) be the utility, such as reranked Recall@1 or nDCG, obtained from exact top-\(K\) candidates. When saturation is observed on the measured grid, \(\mathcal{K}_{\mathrm{util}}\) contains representative depths from the near-optimal region. Otherwise, we use coverage depths. Section~\ref{sec:depth-eval} gives the selection rule. These quantities select evaluation points; they do not by themselves select a serving depth.\looseness=-1

We use \(\mathcal{K}_{\mathrm{eval}}\) for the retrieval depths at which index families are compared. This set includes conventional depths such as \(K=10\) and \(K=100\), semantic coverage depths \(K_{\mathrm{hit}}(\alpha)\), and reranker-effective depths when reranker saturation is observed. As summarized in Table~\ref{tab:objective_metric_map}, \(K_{\mathrm{hit}}\) and \(\mathcal{K}_{\mathrm{util}}\) specify \emph{where} to evaluate, while \(K\)NN-Recall\-@\(K\), Target-Hit@\(K\), and throughput in queries per second (QPS) specify \emph{how an index behaves} at that chosen depth.\looseness=-1

\vspace{-1em}
\subsection{Modern ANNS Design Space}
\label{sec:background-designspace}
Modern ANNS systems differ along two largely orthogonal axes: how they route a query to candidates and how they score those candidates. The routing axis determines which database objects are considered, whereas the scoring axis determines how distances or similarities are computed. This separation is important because recent methods combine graph traversal, OOD-aware construction, quantized scoring, partition routing, and implicit index-internal rescoring in ways that do not fit a simple graph-versus-cluster taxonomy.\looseness=-1

Raw-distance graph indexes route queries by best-first traversal over a proximity graph. HNSW and Vamana are representative examples~\cite{malkov2018efficient,jayaram2019diskann}. They are effective at small \(K\) and high \(K\)NN recall, but their search procedures maintain candidate pools, visited sets, and graph-neighbor expansions whose costs can grow with the requested result depth. Many graph implementations also impose a search-list or exploration-capacity parameter that must be at least as large as the requested result size, often abstracted as \(L\ge K\). This abstraction does not claim that all graph systems have identical internals; it identifies the capacity-coupling behavior later tested in Section~\ref{sec:mechanism}.\looseness=-1

OOD-specialized graph indexes modify graph construction or edge selection to better serve cross-modal queries. RobustVamana, RoarGraph, and CDMG incorporate query-distribution information or cross-distribution structure to reduce the navigability and clusterability problems caused by modality shift~\cite{jaiswal2022ood,chen2024roargraph,yue2026efficient}. These methods address an important small-\(K\) OOD failure mode: cross-modal nearest neighbors can be dispersed, making greedy graph traversal less efficient. Our evaluation asks the complementary question of whether these advantages persist when \(K\) is calibrated to semantic coverage and reranker utility.\looseness=-1

Graph--quanti\-zation hybrids reduce scoring and rescoring costs while still relying on graph traversal. SymphonyQG, for example, combines graph-based candidate exploration with compressed distance estimation and implicit index-internal rescoring, which avoids an explicit rescoring pass~\cite{gou2025symphonyqg}. This class matters because large-\(K\) graph overhead can arise from multiple sources: exact-distance computation, frontier/result management, visited-set maintenance, and random-access traversal. A hybrid method may reduce one component without eliminating the others.\looseness=-1

Partition-based and cluster-based indexes route queries to a subset of partitions and then score candidates within those partitions. IVF variants, ScaNN, and LoRANN are representative examples~\cite{douze2025faiss,guo2020accelerating,jaasaari2024lorann}. Their large-\(K\) advantage is not that they avoid all work, but that much of the work can be organized as contiguous scoring over selected lists or compact representations. This memory-access pattern can become attractive when the requested candidate depth grows beyond the regime where graph traversal remains efficient.\looseness=-1

Quantization methods are scoring layers, not standalone routing families. Product quantization, anisotropic quantization, reduced-rank regression, RaBitQ, Extended-RaBitQ (Ext-RaBitQ), and SAQ estimate distances or similarities using compressed rep\-re\-sen\-ta\-tions~\cite{jegou2010product,guo2020accelerating,jaasaari2024lorann,gao2025extendedrabitq,li2026saq}. Such methods can be paired with different routing structures, including IVF or HNSW. We therefore treat quantization as part of the scoring axis rather than as a mutually exclusive alternative to graph or partition routing.\looseness=-1

Scan-like methods become relevant when the workload-implied candidate depth is very large. Exact flat search, compressed scans, and batched contiguous scoring are not asymptotically sublinear in the same sense as graph search, but they can be competitive when \(K\) is deep, memory access is sequential, and top-\(K\) maintenance is efficient. We include this category to make the design space explicit; Section~\ref{sec:experiments} specifies which scan-like baselines are evaluated.\looseness=-1

\vspace{-1em}
\subsection{Benchmarking Conventions and Scope}
\label{sec:background-benchmarks}
Existing ANNS benchmarks and task-centric retrieval studies answer important but different questions from ours. General-purpose benchmarks such as ANN-Benchmarks and the Big-ANN competitions standardize recall--through\-put comparisons over fixed query sets and fixed retrieval depths~\cite{aumuller2020ann,simhadri2022results,aumuller2026results}. In particular, the Big-ANN OOD track, which uses the Yandex Text-to-Image dataset~\cite{babenko2021texttoimage}, focuses on improving search when the query distribution differs from the database distribution~\cite{jaiswal2022ood,chen2024roargraph,yue2026efficient}. Task-centric evaluations ask whether embedding-neighbor recall is sufficient for downstream utility~\cite{chen2025reveal}. These directions are complementary, but none directly answers our systems question: once the workload-implied candidate depth is known, how do representative ANNS families behave at that depth?\looseness=-1

Our scope is direct candidate generation over fixed embeddings, not joint optimization of the embedding model, reranker, or query semantics. We hold query and database embeddings fixed, compute workload-calibrated depths from exact embedding rankings, and compare index families at those depths. This scope isolates the vector-search layer while still respecting the downstream requirement that the candidate pool contain semantic positives.\looseness=-1

Our baseline selection follows the taxonomy in Table~\ref{tab:design-space}, but the taxonomy is broader than any single experimental suite. The main comparison includes methods for which we can run a fair implementation under the same embeddings, output depths, and accuracy definitions. Methods or variants that require incompatible hardware, unsupported scoring interfaces, or assumptions outside our setup are treated as related design points rather than silently merged into a nominal family.\looseness=-1

\vspace{-1em}
\subsection{Fairness Principles for the Empirical Comparison}
\label{sec:background-fairness}
A workload-calibrated comparison is fair only if the workload requirement is separated from index approximation. We compute semantic coverage depths using exact embedding rankings before running any approximate index. This prevents a strong or weak index from changing the definition of the workload's required \(K\).\looseness=-1

A fair large-\(K\) comparison must also respect each implementation's search constraints. For graph indexes, search-list or exploration parameters (\(\text{efSearch}\) for HNSW, HNSW+Ext-RaBitQ, and VSAG; \(L_{\mathrm{search}}\) for Vamana, RobustVamana, SymphonyQG, RoarGraph, and CDMG) are swept so that the implementation is not artificially capped below the requested output size. For partition-based indexes, probe counts (\(nprobe\) for IVF variants, \(leaves\_to\allowbreak\_search\) for ScaNN, and \(clusters\_to\allowbreak\_search\) for LoRANN) are swept to expose their recall--through\-put frontier at the same \(\mathcal{K}_{\mathrm{eval}}\). For methods that use quantized scoring, we report results under each method's native scoring representation and do not add full-precision rescoring unless the method itself performs it. Full per-index configurations and parameter search spaces are provided in Supplementary Section~\ref{sec:appendix_index_parameter}.\looseness=-1

\vspace{-1em}
\section{Workload-Calibrated Retrieval Depths}
\label{sec:depth}
\vspace{-0.4em}

The metrics in Section~\ref{sec:background} require a choice of retrieval depth. We derive the evaluation depths from exact task-positive ranks and measured reranker utility.\looseness=-1

\vspace{-1em}
\subsection{Target Rank as a Workload Quantity}
\label{sec:depth-target-rank}
The semantic target rank is the workload quantity that determines how deep candidate generation must search. For a query \(\mathbf{q}\), let \(\mathcal{P}(\mathbf{q})\subseteq \mathcal{D}\) denote the task-positive set and let \(d(\mathbf{q},\mathbf{z})\) denote the embedding distance between \(\mathbf{q}\) and a database object \(\mathbf{z}\). The exact embedding rank of the first task positive is
\vspace{-0.2em}
\begin{equation}
r(\mathbf{q})=
\min_{\mathbf{z}^+\in \mathcal{P}(\mathbf{q})}
\left(
1+
\left|
\{\mathbf{z}\in \mathcal{D}\setminus \mathcal{P}(\mathbf{q}): d(\mathbf{q},\mathbf{z})<d(\mathbf{q},\mathbf{z}^+)\}
\right|
\right).
\label{eq:target-rank}
\end{equation}
\vspace{-0.2em}
This definition intentionally uses the exact embedding ranking rather than any approximate index result. It isolates the workload requirement from index quality: if \(r(\mathbf{q})\) is large, even an exact nearest-neighbor search must retrieve deeply before the candidate pool contains a task positive.\looseness=-1

Semantic coverage depth summarizes the distribution of target ranks over a query workload. For a target coverage level \(\alpha\), we define
\begin{equation}
K_{\mathrm{hit}}(\alpha)=
\min
\left\{
K:
\frac{1}{|\mathcal{Q}|}
\sum_{\mathbf{q}\in\mathcal{Q}}
\mathbf{1}\{r(\mathbf{q})\le K\}
\ge \alpha
\right\}.
\label{eq:coverage-depth}
\end{equation}
This is equivalent to Eq.~\eqref{eq:k-hit}, since \(r(\mathbf{q})\le K\) holds exactly when \(E_K(\mathbf{q})\cap\mathcal{P}(\mathbf{q})\neq\emptyset\). Written this way, \(K_{\mathrm{hit}}(\alpha)\) is simply a quantile of the first-positive rank distribution.\looseness=-1

This target-rank view explains why fixed \(K=10\) or \(K=100\) can be insufficient without implying that large \(K\) is always useful. A workload may have shallow target ranks if the embedding model aligns the modalities well or if benchmark positives coincide with geometric neighbors. Conversely, a workload may require much deeper search if semantic positives are displaced below many geometrically closer negatives. The empirical question is therefore not whether large \(K\) is universally necessary, but whether the measured distribution of \(r(\mathbf{q})\) places the workload outside the conventional small-\(K\) regime.\looseness=-1

\vspace{-1em}
\subsection{A Rank-Inflation Model}
\label{sec:depth-model}
A simple counting model explains why target ranks can grow with both database scale and cross-modal mismatch. For a fixed query \(\mathbf{q}\), let
\vspace{-0.5em}
\begin{equation}
\delta(\mathbf{q})=
\min_{\mathbf{z}^+\in \mathcal{P}(\mathbf{q})} d(\mathbf{q},\mathbf{z}^+)
\label{eq:mismatch-distance}
\end{equation}
\vspace{-0.1em}
be the distance to the closest task positive. The target rank is one plus the number of non-positive objects that lie closer to \(\mathbf{q}\) than this closest positive. Define
\vspace{-0.5em}
\begin{equation}
Y_{\mathbf{z}}(\mathbf{q})=
\mathbf{1}\{d(\mathbf{q},\mathbf{z})<\delta(\mathbf{q})\}.
\label{eq:false-positive-event}
\end{equation}
\vspace{-0.1em}
Then Eq.~\eqref{eq:target-rank} can be written exactly as
\vspace{-0.1em}
\begin{equation}
r(\mathbf{q})=
1+
\sum_{\mathbf{z}\in \mathcal{D}\setminus \mathcal{P}(\mathbf{q})} Y_{\mathbf{z}}(\mathbf{q}).
\label{eq:false-positive-count}
\end{equation}
\vspace{-0.1em}
This identity requires no distributional assumption; it only states that deeply ranked positives are caused by many closer non-positives.\looseness=-1

The model becomes explanatory after approximating the local database mass around the query. Let
\begin{equation}
p_{\mathbf{q}}(\delta)=
\Pr_{\mathbf{z}\sim \mathcal{D}\setminus \mathcal{P}(\mathbf{q})}[d(\mathbf{q},\mathbf{z})<\delta]
\label{eq:false-positive-probability}
\end{equation}
\vspace{-0.1em}
denote the probability that a random non-positive object lies within distance \(\delta\) of \(\mathbf{q}\). Under the exchangeability approximation,
\begin{equation}
\mathbb{E}[r(\mathbf{q})\mid \mathbf{q},\delta(\mathbf{q})]
\approx
1+
(M-|\mathcal{P}(\mathbf{q})|)p_{\mathbf{q}}(\delta(\mathbf{q})).
\label{eq:expected-rank}
\end{equation}
\vspace{-0.1em}
Thus, for any fixed nonzero local mass \(p_{\mathbf{q}}(\delta(\mathbf{q}))\), the expected target rank grows with database size \(M\).\looseness=-1

Cross-modal mismatch can inflate target rank by increasing the radius that must contain the task positive. In well-aligned embeddings, the closest task positive tends to be near the query, making \(\delta(\mathbf{q})\) small and reducing the number of closer non-positives. Under cross-modal misalignment, text and image representations may encode only part of the shared semantic content~\cite{cai2026value}. This can increase \(\delta(\mathbf{q})\), which increases \(p_{\mathbf{q}}(\delta(\mathbf{q}))\) and therefore increases the expected number of closer non-positives.\looseness=-1

A local geometric approximation gives the same qualitative dependence without claiming to model real embeddings exactly. If normalized embeddings lie on an effective local manifold of dimension \(d_{\mathrm{eff}}\), and if the database mass near \(\mathbf{q}\) behaves locally as
\vspace{-0.5em}
\begin{equation}
p_{\mathbf{q}}(\delta)
\approx
c_{\mathbf{q}} \delta^{d_{\mathrm{eff}}},
\label{eq:local-mass}
\end{equation}
then
\begin{equation}
\mathbb{E}[r(\mathbf{q})\mid \mathbf{q},\delta(\mathbf{q})]
\approx
1+
(M-|\mathcal{P}(\mathbf{q})|)c_{\mathbf{q}}\delta(\mathbf{q})^{d_{\mathrm{eff}}}.
\label{eq:rank-scaling}
\end{equation}
\vspace{-0.1em}
The important implication is not the exact exponent, but the sensitivity: target rank increases with database scale, local density around the query, and the distance between the query and its closest task positive.\looseness=-1

This model motivates measurement rather than replacing it. Real embedding distributions are anisotropic, multimodal, and model-dependent; task positives can be incomplete or noisy; and target-rank distributions can be heavy-tailed. For these reasons, the evaluation depths in this paper are measured from exact rankings on each workload rather than predicted solely from Eq.~\eqref{eq:rank-scaling}.\looseness=-1

\begin{table}[tbp]
\centering
\small
\caption{Dataset statistics for each workload and retrieval direction.}
\vspace{-0.5em}
\label{tab:realworld_workloads}
\vspace{-1em}
\resizebox{\linewidth}{!}{%
\begin{tabular}{lcccc}
\toprule
Dataset & Database size & Database modality & Query size & Query modality \\
\midrule
COCO, \(T\to I\) & 123K & Image & 25,014 & Text \\
COCO, \(I\to T\) & 617K & Text & 5,000 & Image \\
VisualNews, \(T\to I\) & 1.3M & Image & 1,000 & Text \\
VisualNews, \(I\to T\) & 1.3M & Text & 1,000 & Image \\
WIT, \(T\to I\) & 6.5M & Image & 1,000 & Text \\
\bottomrule
\end{tabular}%
}
\vspace{-2em}
\end{table}

\vspace{-1em}
\subsection{From Coverage Depth to Evaluation Depth}
\label{sec:depth-eval}
Coverage depth gives the candidate size needed to avoid excluding task positives, but the reranker determines how much of that depth is useful. We therefore choose evaluation depths in two stages. First, we measure a semantic coverage grid from exact embedding ranks. Second, we evaluate downstream utility only on the tractable part of that grid and select representative depths for the index comparison.\looseness=-1

Let \(\mathcal{A}\) be the set of coverage targets used in the study, and define the semantic coverage grid as
\[
\mathcal{G}_{\mathrm{hit}}=
\{K_{\mathrm{hit}}(\alpha): \alpha\in\mathcal{A}\}.
\]
\vspace{-0.1em}
This grid records how deeply exact embedding search must retrieve to cover different fractions of the workload. Lower coverage levels reveal the onset of the large-\(K\) regime, while higher levels expose the cost of covering tail queries whose positives are deeply ranked.\looseness=-1

Reranker utility is measured on a tractable subset of the semantic coverage grid. Let \(U(K)\) be a downstream utility metric computed after reranking the exact top-\(K\) embedding candidates, and let \(\mathcal{G}_{\mathrm{rank}}\subseteq \mathcal{G}_{\mathrm{hit}}\) be the set of coverage depths at which reranking is computationally feasible. This restriction is necessary because some high-coverage depths can reach \(10^5\)--\(10^6\) candidates. We therefore assess useful retrieval depth only on \(\mathcal{G}_{\mathrm{rank}}\), rather than extrapolating beyond measured reranker behavior.
When \(U(K)\) saturates on \(\mathcal{G}_{\mathrm{rank}}\), we summarize the useful depth region by three representative grid points. Let \vspace{-0.5em}
\[
U_{\max}=\max_{K\in\mathcal{G}_{\mathrm{rank}}} U(K)
\]
\vspace{-0.5em}
and define the saturation band\looseness=-1
\[
\mathcal{B}_{\mathrm{util}}=
\{K\in\mathcal{G}_{\mathrm{rank}}: U(K)\ge U_{\max}-\epsilon_{\mathrm{rank}}\}.
\]

Here, \(\epsilon_{\mathrm{rank}}\ge 0\) is an absolute tolerance in downstream utility that determines which evaluated depths are considered near-optimal.
We then define
\[
K_{\mathrm{onset}}=\min \mathcal{B}_{\mathrm{util}},\;
K_{\mathrm{peak}}=\arg\max_{K\in\mathcal{G}_{\mathrm{rank}}} U(K),\;
K_{\mathrm{sat}}=\max \mathcal{B}_{\mathrm{util}},
\]
\vspace{-0.5em}
and use
\vspace{-0.5em}
\begin{equation}
\mathcal{K}_{\mathrm{util}}=\{K_{\mathrm{onset}},K_{\mathrm{peak}},K_{\mathrm{sat}}\}
\label{eq:util-depth-set}
\end{equation}
as the reranker-effective depth set. These three points distinguish the start of the plateau, the best observed utility, and the deepest measured point that remains practically tied with the peak. If the observed maximum occurs at the largest measured depth, \(K_{\mathrm{peak}}=\max\mathcal{G}_{\mathrm{rank}}\), we conservatively treat saturation as not established within the evaluated grid and we set \(\mathcal{K}_{\mathrm{util}}=\emptyset\); this is the case on COCO, where \(K_{\mathrm{peak}}=K_{\mathrm{hit}}(0.99)\).\looseness=-1

\begin{figure}[tbp]
\centering
\begin{minipage}[t]{0.48\linewidth}
\centering
\includegraphics[width=\linewidth]{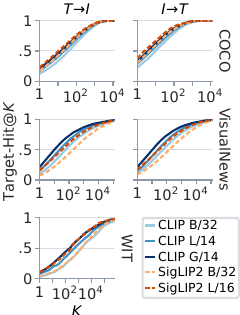}
\subcaption{Target-Hit@\(K\) across workloads and encoders.}
\label{fig:depth-curves-a}
\end{minipage}
\hfill
\begin{minipage}[t]{0.48\linewidth}
\centering
\includegraphics[width=\linewidth]{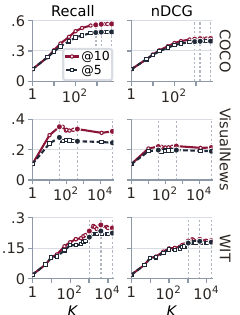}
\subcaption{Downstream reranking quality \(U(K)\) versus candidate depth. Dotted vertical lines mark selected \(\mathcal{K}_{\mathrm{eval}}\).}
\label{fig:depth-curves-b}
\end{minipage}
\vspace{-1em}
\caption{Workload-calibrated retrieval depth. Panel (a) shows how deeply exact embedding search must retrieve before task positives enter the candidate pool. Panel (b) checks whether deeper candidate pools still improve downstream reranking. This prevents large-\(K\) evaluation from becoming an arbitrary stress test.}
\label{fig:depth-curves}
\vspace{-1.75em}
\end{figure}

The final evaluation depths combine conventional reference points with the workload-calibrated depths appropriate for the observed reranker behavior. Let \(\mathcal{A}_{\mathrm{eval}}\subseteq\mathcal{A}\) be a small set of high-coverage targets used when no reranker saturation is observed. We evaluate indexes at
\vspace{-0.5em}
\begin{equation}
\mathcal{K}_{\mathrm{eval}}=
\begin{cases}
\{10,100\}\cup \mathcal{K}_{\mathrm{util}},
& \text{saturation observed}\\
\{10,100\}\cup \{K_{\mathrm{hit}}(\alpha): \alpha\in\mathcal{A}_{\mathrm{eval}}\},
& \text{otherwise}.
\end{cases}
\label{eq:eval-depths}
\end{equation}\looseness=-1

Including \(K=10\) and \(K=100\) preserves comparability with standard ANNS practice. The workload-calibrated branch then tests whether conclusions drawn at those conventional depths transfer to the depths that matter for the two-stage retrieval pipeline.\looseness=-1

\vspace{-1em}
\subsection{Interpretation and Scope}
\label{sec:depth-scope}

The depth-calibration procedure defines an operating regime, not a new accuracy metric. \(K\)NN-Recall@\(K\) remains the metric for measuring overlap with exact embedding neighbors, and Target-Hit@\(K\) remains the metric for measuring whether task positives enter the candidate pool. The contribution of \(K_{\mathrm{hit}}\) and \(\mathcal{K}_{\mathrm{util}}\) is to select the \(K\) at which these metrics should be evaluated for cross-modal candidate generation.
The procedure deliberately separates embedding quality from index quality. Poor alignment between modalities may make \(K_{\mathrm{hit}}\) large, but that is not an index failure; it is a property of the embedding workload. The index question begins only after the depth is fixed: which routing and scoring design can reach that depth with the desired \(K\)NN-Recall@\(K\), Target-Hit@\(K\), and throughput?\looseness=-1

The procedure also explains when large-\(K\) evaluation should not be overinterpreted. If reranking utility saturates early, retrieving far beyond the saturation band may not improve the end-to-end system even if semantic coverage continues to increase. If the embedding model places many task positives deeply, improving the embedding model or the first-stage query representation may be more effective than optimizing the index alone. The serving depth also depends on the latency budget and reranking cost. Supplementary Section~\ref{app:sla} examines this choice using measured reranking times and exact-candidate utility as a reference. We therefore report both semantic coverage depth and reranker-effective depth before comparing index families in Section~\ref{sec:experiments}.\looseness=-1

\noindent\textit{When to recalibrate.} Coverage depths should be re-estimated when corpus composition, the query distribution, task-positive annotations, or the embedding model changes. Under approximately exchangeable append-only growth with fixed embeddings, positives, and queries, proportional rescaling provides a provisional estimate; a held-out query sample should be used to check this estimate. Replacing the downstream reranker requires re-estimating \(U(K)\) and \(\mathcal{K}_{\mathrm{util}}\), but does not by itself change \(K_{\mathrm{hit}}\). Supplementary Section~\ref{sec:recalibration-growth} reports the controlled append experiments supporting this guideline.

\vspace{-1em}
\section{Empirical Study and Broad Comparison}
\label{sec:experiments}

This section re-evaluates representative ANNS methods at the depths defined in Section~\ref{sec:depth} under a common experimental setting.\looseness=-1

\begin{table*}[t]
\centering
\footnotesize
\caption{Semantic coverage depths \(K_{\mathrm{hit}}(\alpha)\) for real cross-modal workloads, reported as exact embedding-rank quantiles independent of approximate index quality. The selected \(\mathcal{K}_{\mathrm{eval}}\setminus\{10,100\}\) column lists the workload-calibrated depths used for index evaluation.}
\vspace{-0.5em}
\label{tab:required-k-real}
\vspace{-1em}
\resizebox{\linewidth}{!}{%
\begin{tabular}{llrrrrrrrrrr}
\toprule
\textbf{Dataset} & \textbf{Encoder} &
\(K_{\mathrm{hit}}(0.45)\) &
\(K_{\mathrm{hit}}(0.50)\) &
\(K_{\mathrm{hit}}(0.55)\) &
\(K_{\mathrm{hit}}(0.60)\) &
\(K_{\mathrm{hit}}(0.65)\) &
\(K_{\mathrm{hit}}(0.70)\) &
\(K_{\mathrm{hit}}(0.90)\) &
\(K_{\mathrm{hit}}(0.95)\) &
\(K_{\mathrm{hit}}(0.99)\) &
\textbf{Selected \(\mathcal{K}_{\mathrm{eval}}\setminus\{10,100\}\)} \\
\midrule
COCO & CLIP ViT-B/32 & 28 & 40 & 57 & 80 & 114 & 166 & 868 & 1,560 & 4,710 & \(868;\ 1{,}560;\ 4{,}710\) \\
VisualNews & CLIP ViT-B/32 & 38 & 59 & 93 & 149 & 246 & 430 & 11,269 & 48,341 & -- & \(38;\ 430;\ 48{,}341\) \\
WIT & CLIP ViT-B/32 & 1,032 & 1,673 & 2,527 & 4,193 & 8,657 & 17,054 & 191,661 & 545,908 & -- & \(1{,}032;\ 4{,}193;\ 17{,}054\) \\
\bottomrule
\multicolumn{12}{l}{\scriptsize \textit{Note:} -- indicates required depths exceeding 10\% of the database scale.} \\
\end{tabular}%
}
\vspace{-1em}
\end{table*}

\begin{table*}[tbp]
\centering
\footnotesize
\caption{Fastest feasible methods at conventional and workload-calibrated depths under the two accuracy objectives. Full accuracy--QPS frontiers appear in Figures~\ref{fig:broad-comparison-knn} and~\ref{fig:broad-comparison-targethit}.}
\label{tab:winners-by-k}
\vspace{-1.5em}
\begin{tabular}{llcccc}
\toprule
\textbf{Dataset} & \textbf{Metric} &
\(K=10\) &
\(K=100\) &
\(\text{moderate }\mathcal{K}_{\mathrm{eval}}\setminus \{10,100\}\) &
\(\text{deep }\mathcal{K}_{\mathrm{eval}}\setminus \{10,100\}\) \\
\midrule
COCO & \(K\)NN-Recall@\(K\) & SymphonyQG & SymphonyQG & IVF+SQ & IVF+SQ \\
COCO & Target-Hit@\(K\) & SymphonyQG & ScaNN & LoRANN & LoRANN \\
\midrule
VisualNews & \(K\)NN-Recall@\(K\) & SymphonyQG & SymphonyQG & SymphonyQG & IVF+SQ \\
VisualNews & Target-Hit@\(K\) & SymphonyQG & SymphonyQG & SymphonyQG & ScaNN \\
\midrule
WIT & \(K\)NN-Recall@\(K\) & SymphonyQG & SymphonyQG & IVF+Ext-RaBitQ & IVF+SQ \\
WIT & Target-Hit@\(K\) & SymphonyQG & SymphonyQG & SymphonyQG/ScaNN & IVF+PQFastScan \\
\bottomrule
\end{tabular}

\vspace{-1em}
\end{table*}

\vspace{-1em}
\subsection{Common Comparison Setting}
\label{sec:exp-setting}

A workload-calibrated comparison is meaningful only if all indexes are evaluated at the same candidate depths and under the same embeddings. We therefore separate depth calibration from index execution: first, we compute \(K_{\mathrm{hit}}\) and \(\mathcal{K}_{\mathrm{util}}\) from exact embedding rankings and reranker utility; then, we run each approximate index at the same \(\mathcal{K}_{\mathrm{eval}}\). This separation prevents an index implementation from changing the definition of the workload. In our experiments, the coverage grid is measured at \(\mathcal{A}=\{0.45,\allowbreak 0.50,\ldots,\allowbreak 0.95,\allowbreak 0.99\}\); for non-saturating workloads, we use \(\mathcal{A}_{\mathrm{eval}}=\{0.90,0.95,\allowbreak0.99\}\); and the reranker-utility tolerance is \(\epsilon_{\mathrm{rank}}=0.01\).\looseness=-1

\textit{Workloads and retrieval directions.}
We evaluate cross-modal retrieval workloads whose task positives are supplied by benchmark annotations rather than by exact nearest-neighbor labels. Our main workloads are COCO~\cite{lin2014microsoft}, VisualNews~\cite{liu2021visual}, and WIT~\cite{srinivasan2021wit}, summarized in Table~\ref{tab:realworld_workloads}. COCO represents relatively curated caption--image correspondence, VisualNews introduces news-domain image--caption alignment, and WIT provides a larger and noisier Wikipedia-based image--text setting. We report both \(T\to I\) and \(I\to T\) retrieval when the dataset supports both directions, since the two directions can have different target-rank distributions. COCO and VisualNews support both; WIT is evaluated as \(T\to I\) only because its multilingual captions leave too few text targets for a comparable \(I\to T\) setup at scale. The main text presents \(T\to I\), with \(I\to T\) results in Supplementary Section~\ref{app:full-broad}.\looseness=-1

\textit{Embedding models.}
We use five single-vector vision--language encoders to examine how coverage depth varies with the encoder. They differ in training objective, pretraining data, and model capacity. The five encoders are loaded through OpenCLIP~\cite{ilharco_gabriel_2021_5143773}: CLIP ViT-B/32, ViT-L/14, and ViT-G/14~\cite{radford2021learning} pretrained on LAION-2B~\cite{schuhmann2022laionb}, and SigLIP2 ViT-B/32 and ViT-L/16~\cite{tschannen2025siglip} pretrained on WebLI~\cite{chen2022pali}. All experiments in Sections~\ref{sec:exp-broad}, \ref{sec:mechanism}, and~\ref{subsec:ood-difficulty} use CLIP ViT-B/32 embeddings for both queries and database objects. We use Qwen3-VL-Reranker-8B~\cite{li2026qwen3}, a multimodal reranker widely used in prior retrieval studies~\cite{lu2026beyond, tanaka2026cmdr, yao2026strive, yang2026unirank, li2026genstate}, as the downstream reranker for \(U(K)\); its configuration is reported in Supplementary Section~\ref{app:reranker-config}.\looseness=-1

\begin{figure*}[tbp]
\centering
\includegraphics[width=0.96\textwidth]{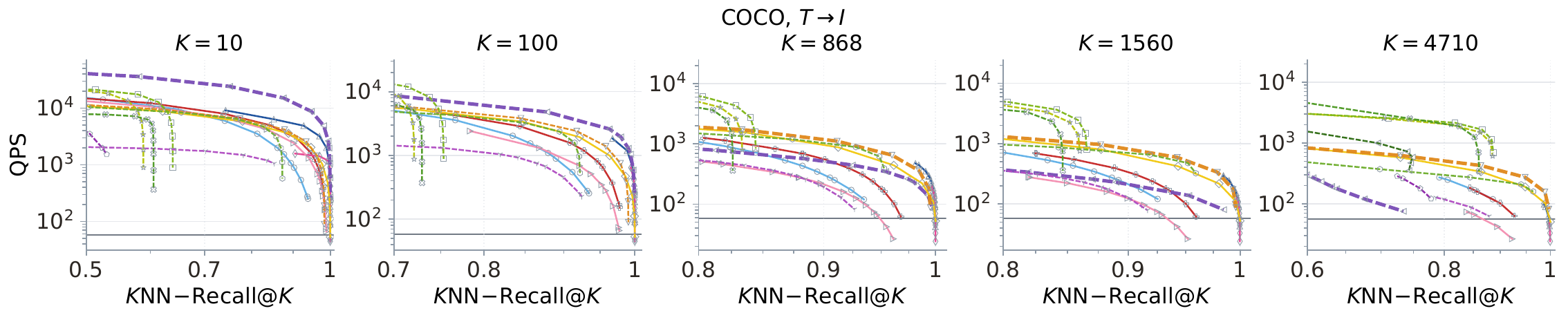}\\[-0.6em]
\includegraphics[width=0.96\textwidth]{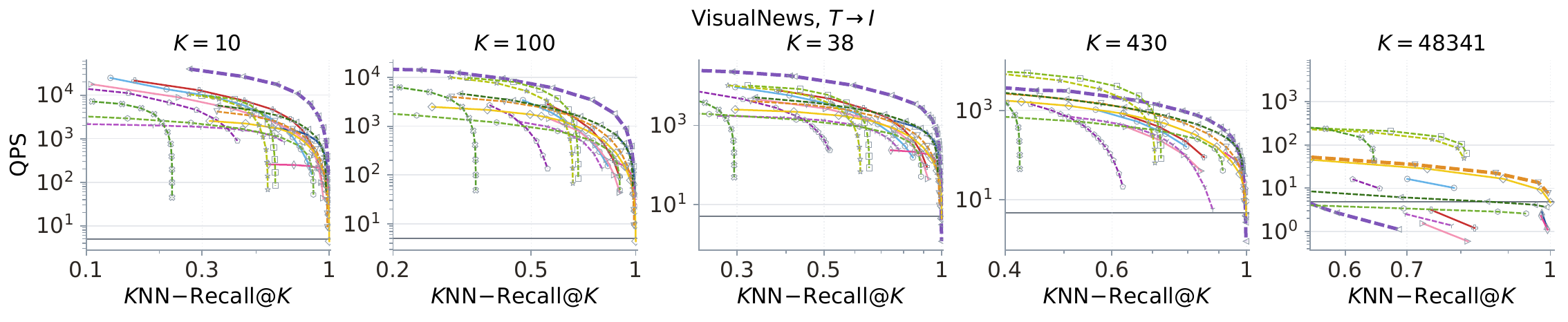}\\[-0.6em]
\includegraphics[width=0.96\textwidth]{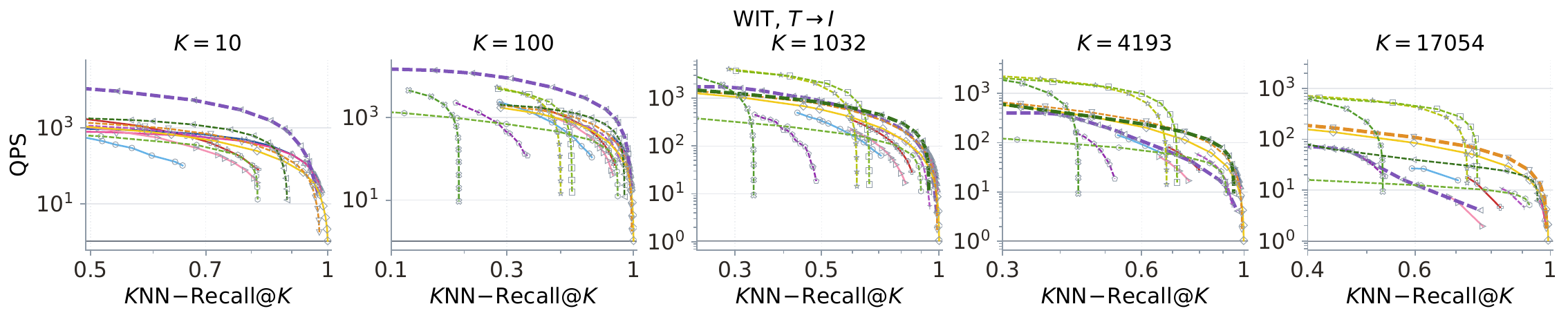}\\[-0.6em]
\includegraphics[width=\textwidth]{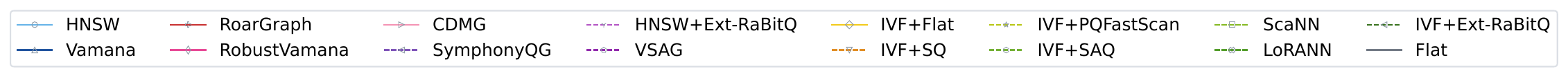}
\vspace{-2em}
\caption{Depth changes the relevant index family: \(K\)NN-Recall@\(K\)--QPS curves on COCO, VisualNews, and WIT. Each panel compares methods at a fixed retrieval depth and accuracy objective. SymphonyQG is consistently strong at conventional small \(K\), but workload-calibrated depths expose different winners depending on whether the objective is \(K\)NN-Recall@\(K\) or Target-Hit@\(K\) (Figure~\ref{fig:broad-comparison-targethit}). These results motivate the mechanism analysis in Section~\ref{sec:mechanism}: the ranking shift follows from which cost component becomes dominant at that depth.}
\Description{}
\label{fig:broad-comparison-knn}
\vspace{-1em}
\end{figure*}

\begin{figure*}[tbp]
\centering
\includegraphics[width=0.96\textwidth]{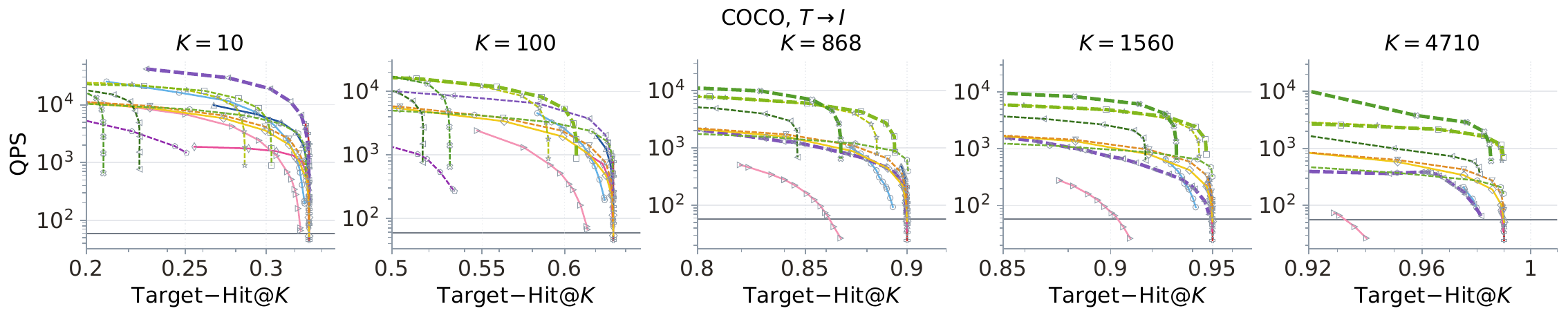}\\[-0.5em]
\includegraphics[width=0.96\textwidth]{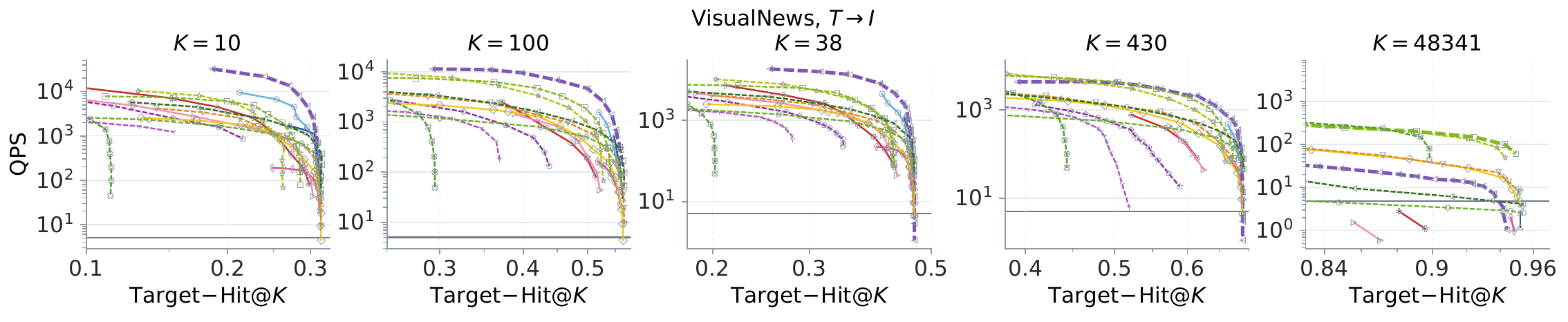}\\[-0.5em]
\includegraphics[width=0.96\textwidth]{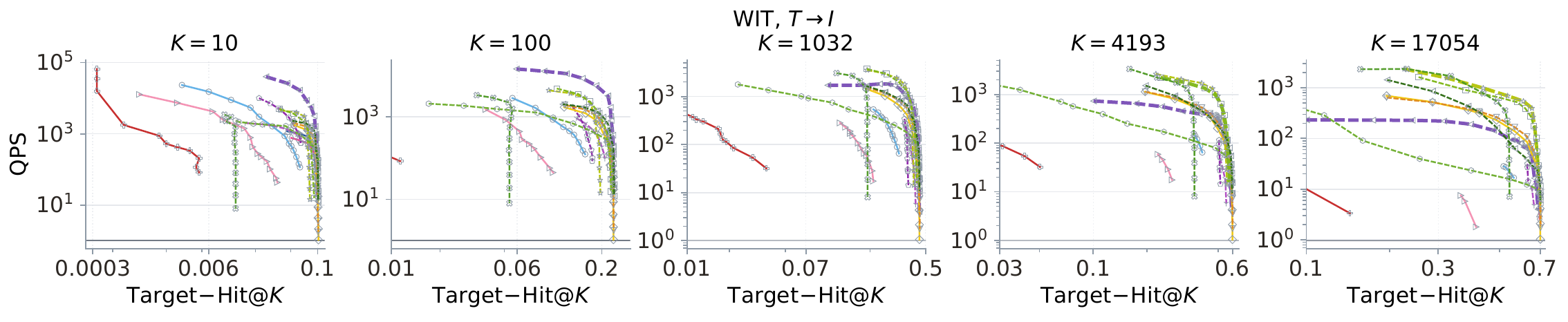}\\[-0.5em]
\includegraphics[width=\textwidth]{figure/frontier_legend.pdf}
\vspace{-2em}
\caption{Target-Hit@\(K\)--QPS curves on COCO, VisualNews, and WIT at the same retrieval depths as Figure~\ref{fig:broad-comparison-knn}.}
\Description{}
\label{fig:broad-comparison-targethit}
\vspace{-1em}
\end{figure*}

\textit{Index families.}
Following the selection criteria in Section~\ref{sec:background-benchmarks}, we compare 16 representative ANNS methods spanning the routing and scoring taxonomy of Table~\ref{tab:design-space}. The raw-distance graph family includes HNSW~\cite{malkov2018efficient} and Vamana/DiskANN-style search~\cite{jayaram2019diskann}. The OOD-specialized graph family includes RobustVamana~\cite{jaiswal2022ood}, RoarGraph~\cite{chen2024roargraph}, and CDMG~\cite{yue2026efficient}. The partition/cluster family includes IVF+Flat (IVF routing with full-precision scoring) from Faiss~\cite{douze2025faiss}, ScaNN~\cite{guo2020accelerating}, and LoRANN~\cite{jaasaari2024lorann}. We pair IVF routing with quantized scoring, evaluating IVF+SQ (8-bit scalar quantization) and IVF+PQFast\-Scan from Faiss~\cite{douze2025faiss}, IVF+Ext-RaBitQ~\cite{gao2025extendedrabitq}, and IVF+SAQ~\cite{li2026saq}. The graph--quanti\-zation hybrid family includes SymphonyQG~\cite{gou2025symphonyqg}, HNSW+Ext-Ra\-BitQ~\cite{gao2025extendedrabitq}, and VSAG~\cite{zhong2025vsag}. The scan-like family includes exact flat search from Faiss~\cite{douze2025faiss}.\looseness=-1

\textit{Metrics and tuning.}
We report both index-level and task-level accuracy because they diagnose different failure modes. \(K\)NN-Recall@\(K\) measures overlap with exact embedding nearest neighbors, as defined in Eq.~\eqref{eq:knn-recall}. Target-Hit@\(K\) measures whether the returned candidate pool contains at least one task positive, as defined in Eq.~\eqref{eq:target-hit}. Throughput is reported as QPS at a fixed \(K\in\mathcal{K}_{\mathrm{eval}}\). Average distance computations per query are reported in Supplementary Section~\ref{app:distance-computations}. For each method, we sweep search-time parameters and report recall--QPS frontiers using a single build-time configuration selected by grid search following prior ANNS evaluation practice~\cite{azizi2025graph,aumuller2026results}. The full build- and search-time parameter spaces are reported in Supplementary Section~\ref{sec:appendix_index_parameter}.\looseness=-1

\textit{Execution environment.}
We isolate algorithmic effects using a controlled single-node environment. All methods are evaluated on the same Intel\textsuperscript{\tiny\textregistered} Xeon\textsuperscript{\tiny\textregistered} Gold 6130 CPU @ 2.10{\,}GHz machine with 512{\,}GB RAM and the same query and database embeddings. \allowbreak 
When implementations support different levels of SIMD or hardware acceleration, we standardize the instruction set to avoid conflating an index-family conclusion with an implementation-specific acceleration advantage. Throughput is measured with a single search thread; Supplementary Section~\ref{app:multithread} repeats every operating point behind Table~\ref{tab:winners-by-k} with up to 32 search threads. The depth-dependent ranking pattern remains under 1--32-thread inter-query execution: 45 of 50 operating-point cells retain the same fastest method, including all workload-calibrated cells under the \(K\)NN-Recall objective.\looseness=-1

\vspace{-1em}
\subsection{Measuring Workload-Calibrated Depths}
\label{sec:exp-depths}

Cross-modal workloads often operate far beyond conventional \(K=10/100\) depths. Table~\ref{tab:required-k-real} reports empirical semantic coverage depths \(K_{\mathrm{hit}}(\alpha)\) on COCO, VisualNews, and WIT. For CLIP ViT-B/32 text-to-image retrieval, \(K_{\mathrm{hit}}(0.95)\) reaches 1,560 on COCO, 48,341 on VisualNews, and 545,908 on WIT. These depths are about 16\(\times\), 480\(\times\), and 5,500\(\times\) larger than \(K=100\), respectively. This establishes that fixed small-\(K\) evaluation can exclude the operating region required by cross-modal candidate generation.
The text-to-video experiment also has a long tail: on MultiVENT~2.0, the median first-positive rank is 4, but 95\% coverage requires 823 candidates (Supplementary Section~\ref{sec:appendix_video}).\looseness=-1

The measured depths vary across datasets and encoders, so large-\(K\) should be treated as a workload regime rather than a fixed constant. More aligned embedding models reduce \(K_{\mathrm{hit}}\), while larger or noisier datasets shift the target-rank distribution deeper. Neither the late-interaction encoders ColPali v1.3 and Ops-ColQwen3-4B nor the Matryoshka-trained encoder Qwen3-VL-Embedding-2B brings \(K_{\mathrm{hit}}(0.95)\) to 100 or below on the evaluated workloads, although the required depths vary by model (Supplementary Section~\ref{app:embedding-families}). This variation creates shallow, moderate, and deep operating regimes within the same evaluation framework, and it prevents the misleading claim that all cross-modal retrieval workloads require the same large \(K\). Full semantic coverage depth measurements across encoders and retrieval directions are provided in Supplementary Section~\ref{sec:appendix_coverage_depth}.\looseness=-1

\textit{Reality check: coverage depth should be useful to the reranker.}
Semantic coverage depth alone may overstate the value of deeper retrieval if the downstream reranker cannot exploit the additional candidates. 
We therefore validate depth against the reranker utility \(U(K)\). 
Figure~\ref{fig:depth-curves} shows two complementary signals: Target-Hit@\(K\) measures when task positives enter the exact candidate pool, while \(U(K)\) measures whether the reranker benefits from the larger pool. When reranking saturates, we use the observed useful-depth region; when it does not, we fall back to high semantic coverage quantiles.\looseness=-1

Using this check, COCO is treated as non-saturating, while VisualNews and WIT are treated as saturating over the measured grid. COCO continues to improve over the measured range, so we evaluate at high-coverage quantiles \(\{868,1{,}560,4{,}710\}\). VisualNews exhibits a saturation band covering selected grid depths from \(38\) to \(48{,}341\), so we evaluate \(\{38,430,48{,}341\}\). WIT has very deep high-coverage quantiles, with \(K_{\mathrm{hit}}(\alpha)>1.9\times10^5\) for \(\alpha\ge0.90\); within the tractable reranking grid, the observed saturation band covers \(\{1{,}032,4{,}193,17{,}054\}\), which we use for index evaluation. All selected depths are drawn from the coverage grid in Table~\ref{tab:required-k-real}.\looseness=-1

\vspace{-1em}
\subsection{Broad Comparison Across Index Families}
\label{sec:exp-broad}
We next compare ANNS methods at both conventional and workload-calibrated depths. The central result is that leaderboards are not stable across \(K\): a method that is fastest at \(K=10\) or \(K=100\) need not remain fastest when the candidate depth is calibrated to semantic coverage or reranker utility.\looseness=-1

Table~\ref{tab:winners-by-k} is a compact transfer check, not a replacement for the full recall--QPS frontiers. We use \(K\)NN-Recall@\(K\ge0.90\) for the index-level objective and Target-Hit@\(K\ge90\%\) of the exact top-\(K\) Target-Hit for the task-level objective. The two targets are defined differently because the two metrics have different reference values: \(K\)NN-Recall@\(K\) compares against exact nearest-neighbor overlap, whereas Target-Hit@\(K\) compares against the task-positive inclusion of exact top-\(K\) embedding retrieval. Supplementary Section~\ref{app:threshold-sensitivity} repeats the winner summary across multiple thresholds and shows that the qualitative depth-dependent shift is not an artifact of choosing \(0.90\).\looseness=-1

At conventional small depths, SymphonyQG is the most consistently competitive method across datasets and metrics. This reflects the strength of graph routing combined with quantized scoring: the graph quickly reaches a small set of promising neighbors, while quantized scoring reduces distance-evaluation cost. Under the conventional evaluation regime, this design point is often the fastest feasible choice, but it is not uniformly dominant across every metric and dataset.\looseness=-1

At workload-calibrated depths, the fastest feasible method becomes both metric-dependent and depth-dependent. On COCO, winners shift from SymphonyQG at conventional depths to IVF+SQ under \(K\)NN-Recall, and to LoRANN under Target-Hit. On VisualNews, SymphonyQG remains strong through shallow and moderate calibrated depths, but the deepest point shifts to IVF+SQ under \(K\)NN-Recall and ScaNN under Target-Hit. On WIT, IVF+Ext-RaBitQ and IVF+SQ become strongest under \(K\)NN-Recall at calibrated depths, while SymphonyQG/ScaNN and IVF+PQFastScan appear under Target-Hit.\looseness=-1

Within partition routing, the fastest quantized scoring variant is also workload-dependent. The calibrated regime alternates among IVF+SQ, IVF+Ext-RaBitQ, IVF+PQFastScan, ScaNN, and LoRANN depending on dataset, depth, and accuracy objective. We interpret this as a scoring-layer effect rather than as a universal ordering among quantizers. These methods share the same high-level access pattern---routing to selected partitions followed by compact scoring---but differ in distance estimates, code representations, and top-\(K\) ordering behavior. These variants change index performance at a given depth, but do not change the depth itself, because \(K_{\mathrm{hit}}\) is computed from exact full-precision embedding rankings.\looseness=-1

\textit{Observation 1.}
Small-\(K\) leaderboards do not reliably transfer to workload-calibrated depths. SymphonyQG is consistently strong at conventional depths, but the fastest method at calibrated depths depends on the dataset, depth, and accuracy objective.\looseness=-1

\textit{Observation 2.}
The accuracy objective changes the interpretation of the winner. \(K\)NN-Recall@\(K\) rewards overlap with exact embedding neighbors, while Target-Hit@\(K\) rewards inclusion of task positives. A method can therefore be strong under one objective and weaker under the other.\looseness=-1

\begin{figure}[tbp]
\centering
\begin{subfigure}[t]{\linewidth}
\centering
\includegraphics[width=\linewidth]{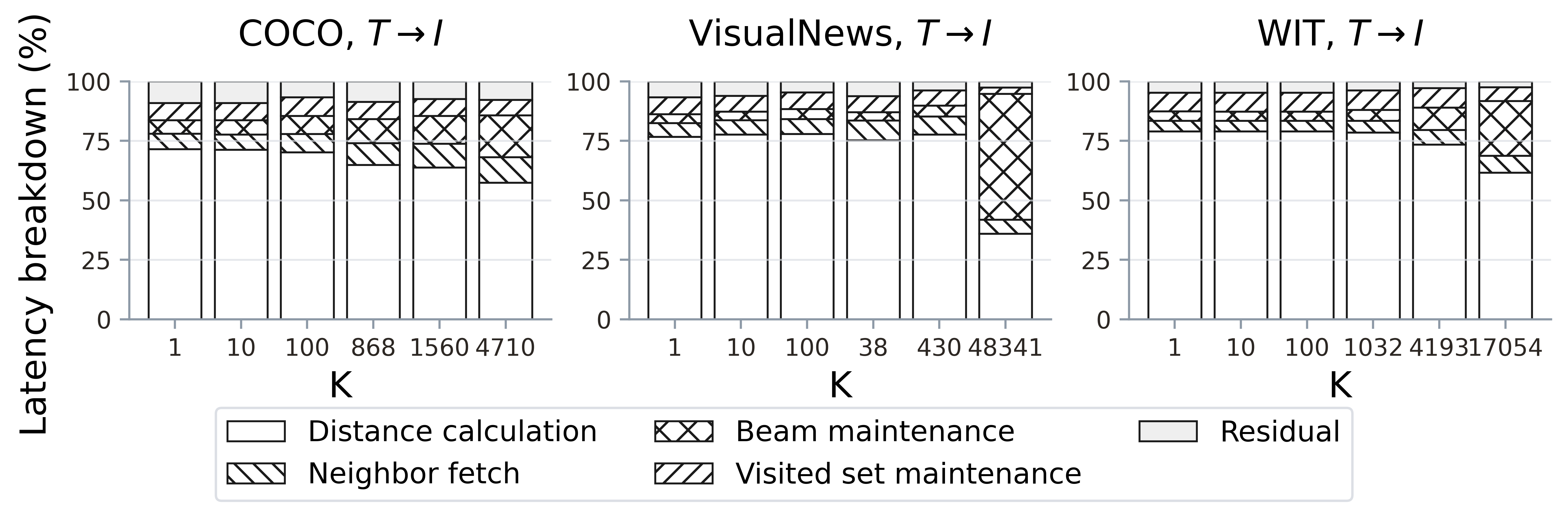}
\caption{Vamana latency breakdown.}
\Description{}
\label{fig:latency_breakdown_vamana}
\end{subfigure}
\begin{subfigure}[t]{\linewidth}
    \centering
    \includegraphics[width=\linewidth]{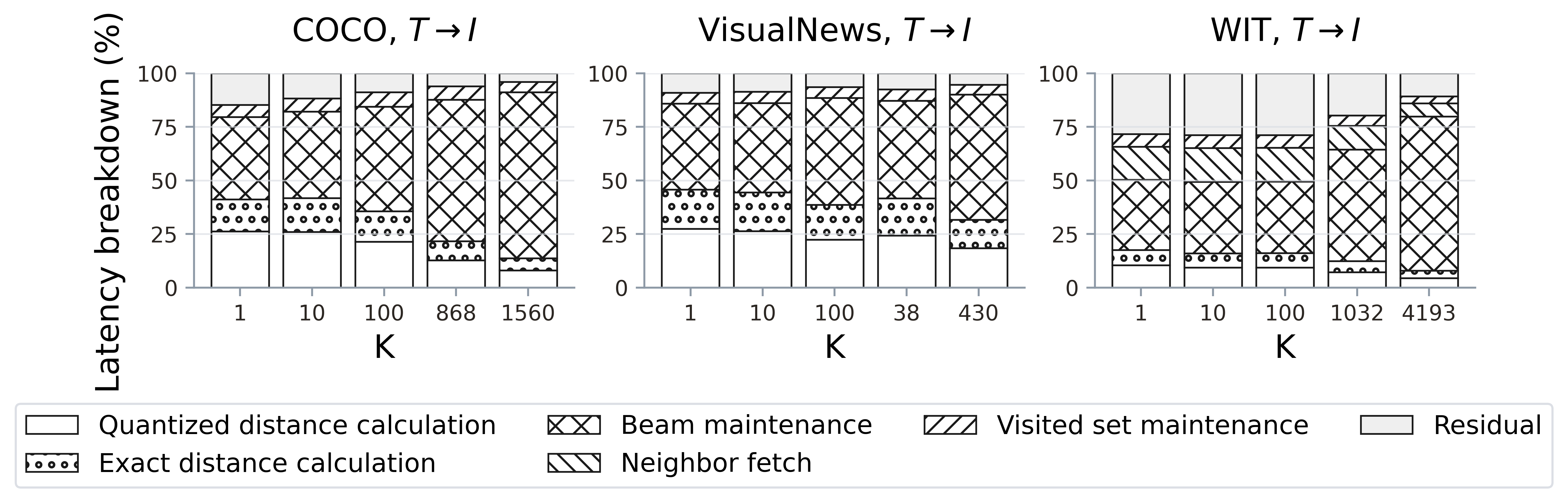}
    \caption{SymphonyQG latency breakdown.}
    \Description{}
    \label{fig:latency_breakdown_symphonyqg}
\end{subfigure}
\begin{subfigure}[t]{\linewidth}
    \centering
    \includegraphics[width=\linewidth]{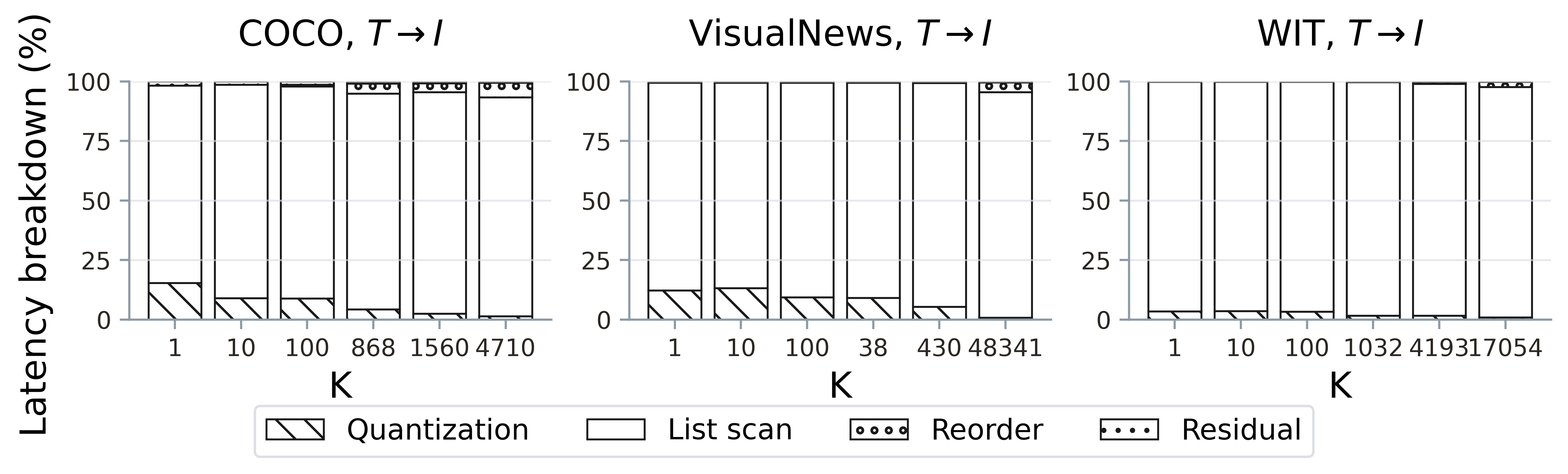}
    \caption{IVF+Flat latency breakdown.}
    \Description{}
    \label{fig:latency_breakdown_ivf}
\end{subfigure}

\vspace{-1em}
\caption{Latency breakdown explains why the leaderboard shifts. Vamana represents raw graph routing, SymphonyQG represents graph routing with quantized scoring, and IVF+Flat represents partition routing with contiguous list scanning. The comparison shows that large \(K\) exposes graph traversal-state overhead even when scoring is compressed, while partition routing concentrates work into selected-list scanning.}
\label{fig:latency_breakdown_comparison}
\vspace{-2.75em}
\end{figure}

\begin{figure}[tbp]
\centering
\begin{subfigure}[t]{0.49\linewidth}
\centering
\includegraphics[width=\linewidth]{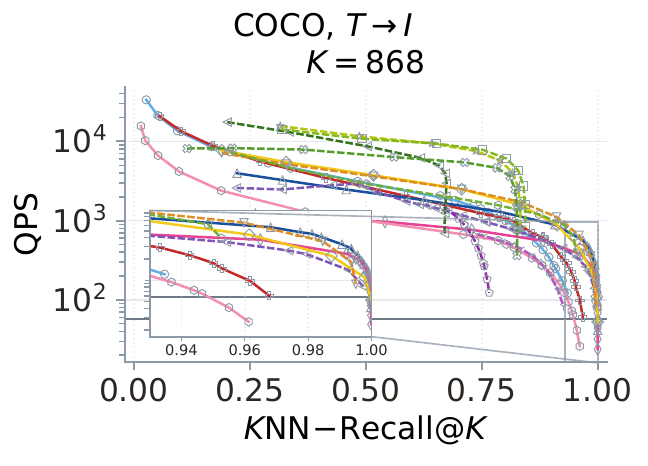}
\caption{Recall--QPS frontier at \(K=868\).}
\label{fig:decoupling-zoomed}
\end{subfigure}
\hfill
\begin{subfigure}[t]{0.49\linewidth}
\centering
\includegraphics[width=\linewidth]{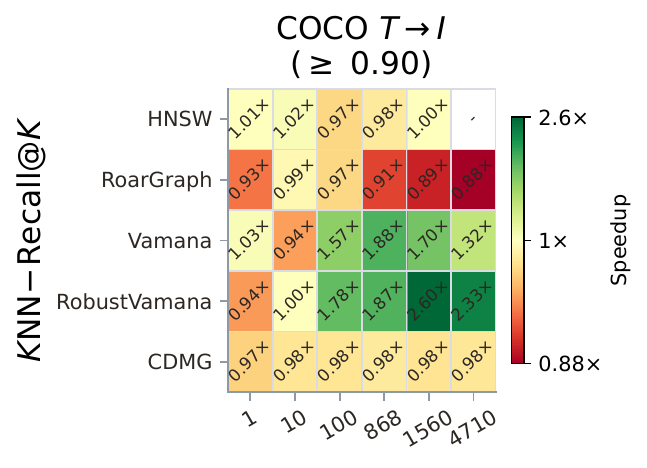}
\caption{Speedup across graph indexes.}
\label{fig:decoupling-speedup-heatmap}
\end{subfigure}
\includegraphics[width=\linewidth]{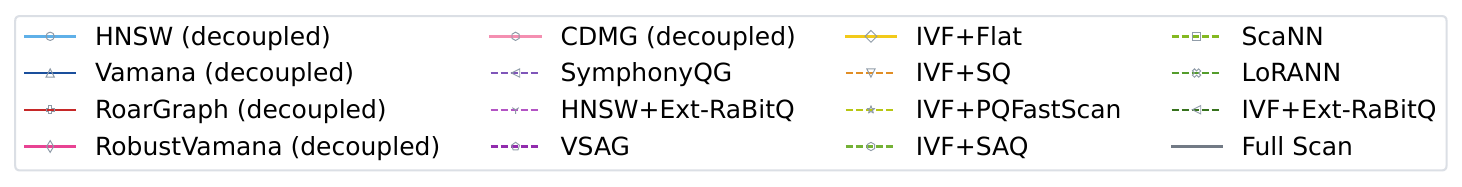}
\vspace{-1.5em}
\caption{Impact of frontier--result decoupling. (a) Vamana with decoupled graph traversal temporarily achieves top throughput at COCO \(K=868\). (b) Heatmap showing throughput speedups (\(K\)NN-Recall@\(K\ge0.90\)) vary heavily by raw-distance graph variant and depth.}
\Description{}
\label{fig:decoupling-speedup}
\vspace{-1em}
\end{figure}

\vspace{-1em}
\subsection{Mechanism-Level Explanation}
\label{sec:mechanism}
The broad comparison shows that rankings shift with \(K\); this subsection explains the shift through representative latency breakdowns. The goal is not exhaustive implementation profiling, but mechanism diagnosis across the main access patterns in Table~\ref{tab:design-space}. Vamana represents graph routing with full-precision scoring, SymphonyQG represents graph routing with quantized scoring, and IVF+Flat represents partition routing with contiguous list scanning. These representatives expose the three mechanisms most relevant to the leaderboard shifts: graph traversal and candidate-manage\-ment overhead, reduced scoring cost from quantization, and contiguous scoring over selected partitions.\looseness=-1

In Vamana, beam maintenance accounts for a larger fraction of search time at deeper \(K\) (Figure~\ref{fig:latency_breakdown_comparison}a). The increase is most pronounced at the deepest VisualNews setting. Distance computation nevertheless remains the largest component at the deepest measured COCO and WIT settings. The balance between distance computation and search management therefore changes with depth, but the dominant component is workload-dependent.\looseness=-1

Graph--quantization hybrids reduce scoring cost but still inherit graph traversal overhead. Figure~\ref{fig:latency_breakdown_comparison}b shows that SymphonyQG lowers the cost of raw-vector scoring through compressed distance estimation, and its implicit rescoring avoids an explicit rescoring pass. However, SymphonyQG still maintains a graph frontier, candidate buffers, and neighbor accesses, so its cost also becomes more traversal- and candidate-management-heavy as \(K\) grows.\looseness=-1

Partition routing exposes a different large-\(K\) cost structure. In Figure~\ref{fig:latency_breakdown_comparison}c, IVF+Flat concentrates work into selected lists, where candidates can be scored with a contiguous memory-access pattern. IVF+Flat does not avoid scanning; the advantage of partition routing at deeper \(K\) comes from organizing the work differently from graph traversal with a large frontier. The \(I\!\to\!T\) breakdowns are provided in Supplementary Section~\ref{app:latency-breakdown-i2t}.\looseness=-1

\textit{Observation 3.}
The balance between scoring and search-manage\-ment costs changes with retrieval depth. At small \(K\), graph traversal and quantized scoring are highly effective. At workload-calibrated depths, graph-routing representatives show rising candidate-manage\-ment and traversal-state costs, while the partition-routing representative benefits from a more contiguous scoring pattern.

\textit{Observation 4.}
Compressed graph search extends, but does not remove, the graph regime. SymphonyQG reduces raw-vector scoring cost and is therefore strong at shallow and moderate depths, but it still relies on graph traversal and candidate management. This explains why its advantage can fade at the deepest calibrated depths.\looseness=-1

\textit{Observation 5.}
Partition routing becomes attractive when useful \(K\) is deep enough for contiguous scoring to dominate. IVF-style methods still scan candidates, but they score them over selected lists rather than through a growing graph frontier. This helps explain why partition-based methods become competitive in the deep \(\mathcal{K}_{\mathrm{eval}}\) columns of Table~\ref{tab:winners-by-k}.\looseness=-1

\textit{Diagnostic intervention: frontier--result decoupling.}
The latency breakdown suggests that beam maintenance is one source of graph overhead at workload-calibrated depths. To test whether this overhead comes from coupling exploration capacity with output size, we evaluate frontier--result decoupling. The intervention separates the search frontier from the returned result buffer, allowing a large output candidate set without forcing the exploration state to scale linearly with \(K\).
The benefit of decoupling is substantial but not universal. As Figure~\ref{fig:decoupling-speedup} shows, decoupling accelerates Vamana-style graphs at selected moderate and large depths, but provides little benefit or even slowdowns for HNSW, RoarGraph, and CDMG. \(L\ge K\) coupling contributes to some large-\(K\) graph overhead, but it is not the only reason graph routing becomes depth-dependent. Full decoupling results across workloads and retrieval directions are provided in Supplementary Section~\ref{sec:appendix_decoupling}.\looseness=-1

\textit{Observation 6.}
Frontier--result decoupling isolates capacity-coup\-ling overhead, but its effectiveness depends on the base graph implementation. It is useful as a diagnostic intervention, not as a universal fix for graph search in the large-\(K\) regime.\looseness=-1

\begin{figure}[tbp]
\centering
\includegraphics[width=0.9\linewidth]{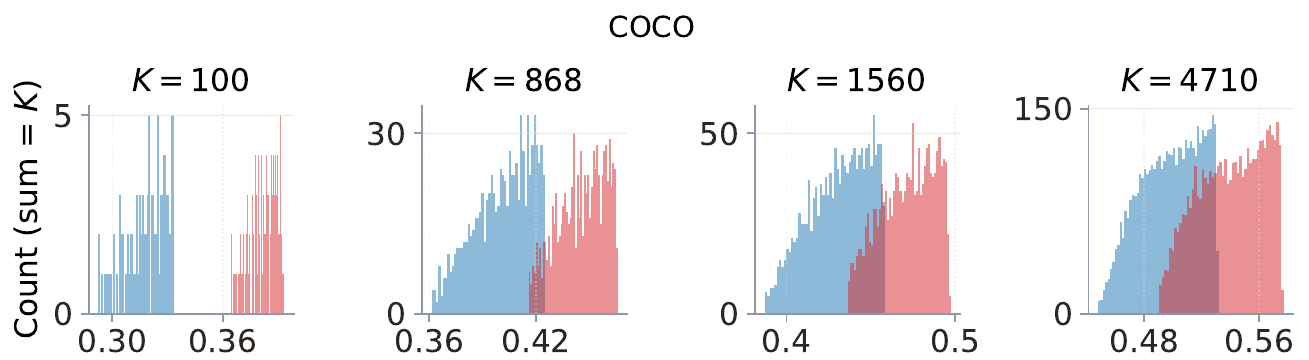}\\[-0.3em]
\includegraphics[width=0.9\linewidth]{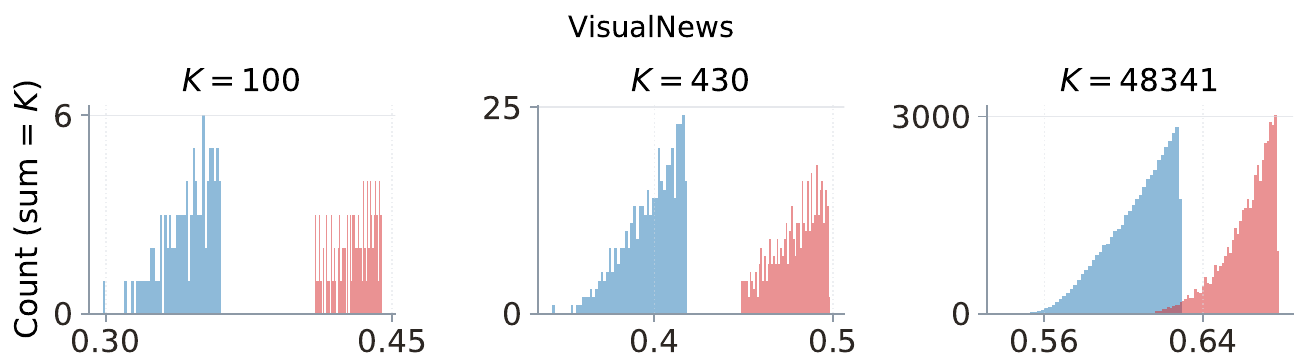}\\[-0.3em]
\includegraphics[width=0.9\linewidth]{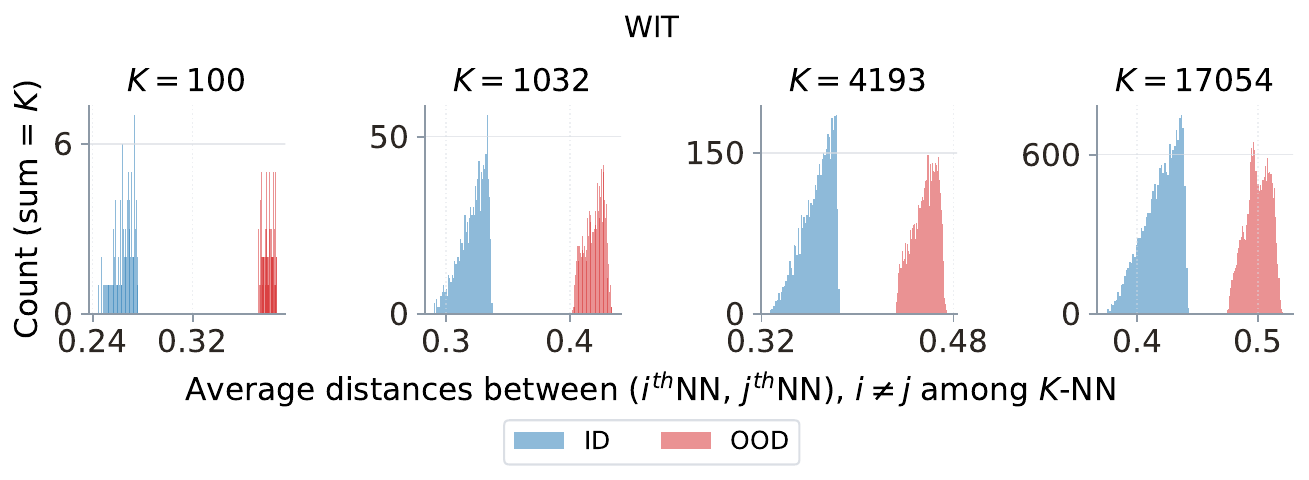}
\vspace{-1.5em}
\caption{Distribution of average pairwise distances among \(K\)NN for ID \((I \rightarrow I)\) and OOD \((T \rightarrow I)\) queries. The disparity in mutual proximity is pronounced at small \(K\), but becomes less critical as the requested candidate pool expands to broader regions at large \(K\).}
\Description{}
\label{fig:ood-nndist}
\vspace{-1em}
\end{figure}

\begin{figure}[tbp]
\centering
\begin{subfigure}[t]{0.32\linewidth}
\centering
\includegraphics[width=\linewidth]{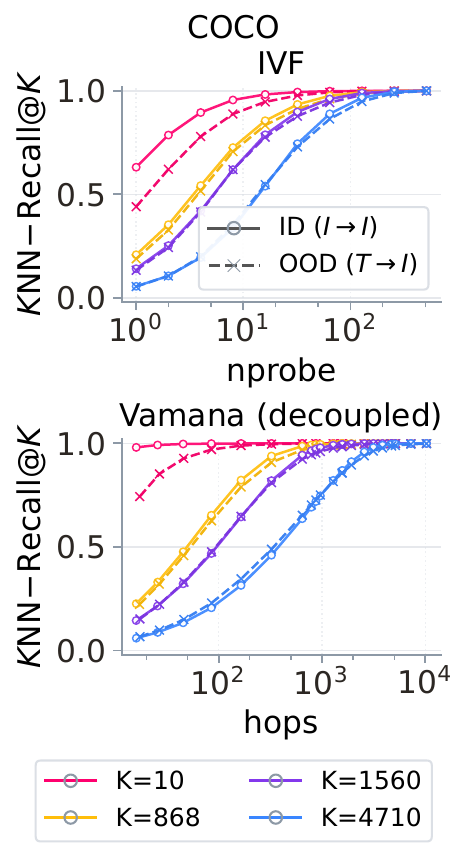}
\end{subfigure}
\hfill
\begin{subfigure}[t]{0.32\linewidth}
\centering
\includegraphics[width=\linewidth]{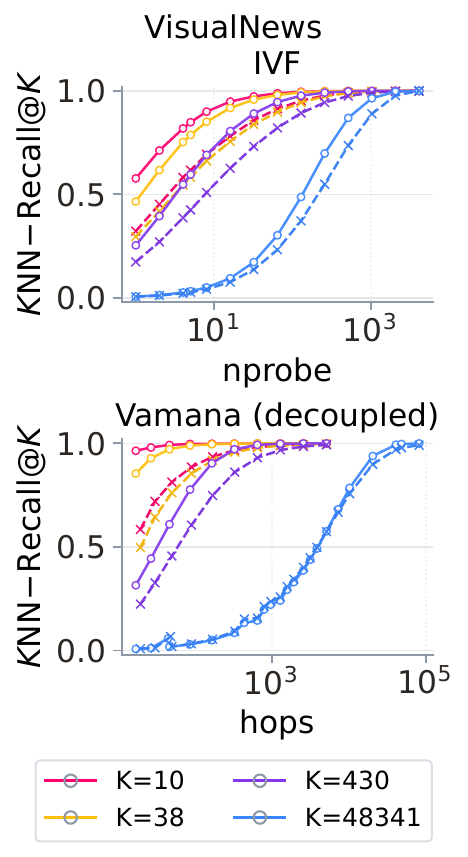}
\end{subfigure}
\hfill
\begin{subfigure}[t]{0.32\linewidth}
\centering
\includegraphics[width=\linewidth]{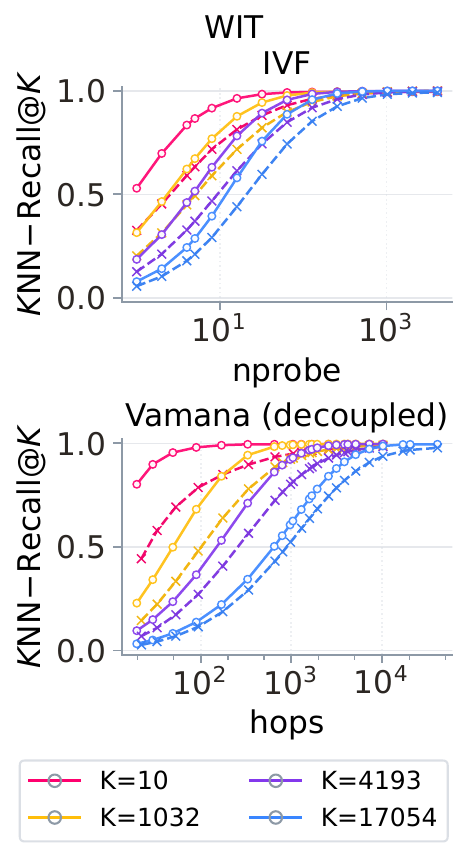}
\end{subfigure}
\vspace{-1em}
\caption{\(K\)NN-Recall@\(K\) versus routing effort for ID and OOD queries. The operational gap is severe at small \(K\), but narrows at workload-calibrated depths as broad candidate management and scoring costs become more prominent.}
\label{fig:ood-routing}
\vspace{-1em}
\end{figure}

\vspace{-1em}
\subsection{Cross-Modal OOD Difficulty Across Retrieval Depths}
\label{subsec:ood-difficulty}

Prior cross-modal ANNS studies~\cite{jaiswal2022ood,chen2024roargraph,yue2026efficient} correctly identify OOD navigability as a major source of small-\(K\) search difficulty. We refine this view by showing that the relative OOD penalty changes with retrieval depth.\looseness=-1

At conventional small depths, OOD queries are substantially harder to route than in-distribution (ID) queries due to weaker mutual proximity among cross-modal neighbors. As Figure~\ref{fig:ood-nndist} shows, the pairwise distances among \(K\)-nearest neighbors for OOD queries are highly dispersed at small \(K\). As \(K\) grows, the requested candidate pool covers a broader region, and the weak mutual proximity that drives shallow OOD navigability becomes less decisive. The \(I\!\to\!T\) distributions are provided in Supplementary Section~\ref{app:nn-distance-i2t}.\looseness=-1

This geometric shift is reflected in the operational search profiles. Figure~\ref{fig:ood-routing} compares \(K\)NN-Recall as a function of routing effort, using \(nprobe\) for IVF+Flat and hops for graph search. At shallow depths, OOD queries require substantially more routing effort and incur a severe throughput penalty compared with ID queries. The \(I\!\to\!T\) routing-effort results are provided in Supplementary Section~\ref{app:ood-routing-i2t}.\looseness=-1

\textit{Observation 7.}
The OOD penalty is strongest at small \(K\) and attenuates at workload-calibrated depths. The gap between ID and OOD query behavior narrows as the candidate pool grows, indicating that OOD navigability is a dominant bottleneck for shallow candidate generation, while broad candidate management and scoring costs become increasingly important at large \(K\).

\vspace{-1em}
\section{Discussion}
\label{sec:discussion}

\textit{Lesson 1: Choose the evaluation depth from the workload, not from benchmark convention.}
The first decision in cross-modal ANNS evaluation should be the candidate depth \(\mathcal{K}_{\mathrm{eval}}\). Conventional depths such as \(K=10\) and \(K=100\) remain useful reference points, but they do not necessarily reflect the candidate pool required by a two-stage retrieval pipeline. Semantic coverage depth characterizes how deeply exact embedding search must retrieve to meet a coverage target, whereas reranker-effective depths summarize near-optimal utility on the measured grid. Both inform index evaluation; the serving depth additionally depends on the accuracy objective and latency budget.\looseness=-1

\textit{Lesson 2: Choose the accuracy objective before interpreting a winner.} 
\(K\)NN-Recall@\(K\) and Target-Hit@\(K\) answer different questions. \(K\)NN-Recall@\(K\) measures how well an index approximates the exact embedding top-\(K\) set, while Target-Hit@\(K\) measures whether the candidate pool contains a task positive. A method can be strong under one objective and weaker under the other. Therefore, a leaderboard cell should not be interpreted without specifying both the retrieval depth and the accuracy objective.\looseness=-1

\textit{Lesson 3: Partition-based methods with compact scoring become attractive when useful \(K\) is deep.}
As the candidate depth grows, the dominant cost can shift from quickly locating a few neighbors to scoring and organizing a large candidate pool. The IVF+Flat breakdown illustrates why partition routing can benefit in this regime: selected lists enable more contiguous scoring than graph traversal with a large frontier. This does not imply that partition-based methods universally dominate graph-based methods; rather, it identifies the regime in which sequential access can outweigh graph traversal advantages. Within this regime, the fastest partition-based method is still workload-dependent rather than universal, as different quantized scoring variants trade places across datasets, depths, and accuracy objectives.\looseness=-1

\textit{Lesson 4: OOD specialization should be interpreted as depth-de\-pen\-dent.}
OOD-specialized indexes address real cross-modal search failures, especially when OOD queries produce dispersed nearest neighbors at small \(K\). Our results suggest that the payoff of this specialization depends on the operating depth: the weak mutual proximity it is designed to overcome subsides as \(K\) grows, so the small-\(K\) navigability gap that motivates OOD-aware routing narrows at workload-calibrated depths. This does not invalidate the OOD-specialized routing design; it clarifies when its benefits should be expected.\looseness=-1

\textit{Lesson 5: Quantization is a scoring-layer improvement, not a replacement for workload calibration.}
As Section~\ref{sec:exp-broad} shows, the fastest quantized scoring variant depends on the workload and retrieval depth, while \(K_{\mathrm{hit}}\), defined on exact full-precision embedding rankings, does not depend on the scoring layer. Workload calibration and scoring-layer optimization are therefore complementary: calibration determines where to evaluate, while quantization improves how efficiently an index operates at that depth.\looseness=-1

\begin{table}[tbp]
\centering
\footnotesize
\caption{Depth-aware selection map. The table summarizes what changes as the workload moves from conventional small \(K\) to workload-calibrated large \(K\). It is guidance, not a universal ranking.}
\label{tab:selection_map}
\vspace{-2em}
\begin{tabular}  {p{0.2\linewidth}p{0.26\linewidth}p{0.42\linewidth}}
\toprule
\textbf{Regime} & \textbf{Often effective} & \textbf{Reason} \\
\midrule
Shallow \(K\) &
Graph--quantization hybrids, optimized graph search &
Graph routing quickly reaches nearby embedding neighbors; quantized scoring reduces raw-vector cost. \\
\addlinespace
Moderate \(K\) &
Graph--quantization hybrids or partition routing with compact scoring &
Winner depends on whether traversal overhead or scoring cost dominates. \\
\addlinespace
Deep \(K\) &
Partition routing with compact scoring &
Large candidate pools expose graph frontier and visited-state overhead; list scanning benefits from contiguous access. \\
\addlinespace
Task-positive coverage objective &
Methods strong on Target-Hit@\(K\), not necessarily \(K\)NN-Recall@\(K\) &
Semantic positives may not coincide with exact embedding top-\(K\). \\
\bottomrule
\end{tabular}

\vspace{-1.5em}
\end{table}

\textit{Who can use these results?}
System builders can use the depth-calibration procedure to decide whether a cross-modal workload should be evaluated at \(K=100\), at semantic coverage depths, or at a reranker-effective plateau. Benchmark designers can use Target-Hit@\(K\) and \(K_{\mathrm{hit}}\) to report task-level candidate coverage in addition to \(K\)NN recall. Index designers can use the mechanism results to decide whether to optimize graph traversal state, quantized scoring, or partition-level scanning for the depth regime they target (Table~\ref{tab:selection_map}).\looseness=-1

\noindent\textbf{Limitations.}
Our evaluation focuses on fixed embeddings, a finite set of cross-modal workloads, and single-node algorithmic behavior. The results should therefore be read as a controlled E\&A study rather than a production deployment benchmark.\looseness=-1

\noindent\textbf{Future direction.} Range search offers another candidate-generation interface. However, the distance to the \(K\)-th neighbor varies across queries, so a single global radius does not reproduce a fixed top-\(K\) pool. Selecting a radius that provides adequate task-positive coverage is a question for future work; our experiments do not compare top-\(K\) and range search.
\section{Conclusion}
\label{sec:conclu}

This paper presented a workload-calibrated evaluation of ANNS indexes for cross-modal candidate generation. Instead of inheriting fixed small retrieval depths such as \(K=10\) or \(K=100\), we measured semantic coverage depths and reranking utility on a workload-calibrated grid, selecting representative near-optimal depths when saturation was observed. These measurements show that cross-modal retrieval can operate far outside the regime captured by conventional small-\(K\) benchmarks.\looseness=-1

Our broad comparison shows that ANNS leaderboard rankings are depth-dependent. Raw-distance graph indexes, OOD-specialized graph indexes, graph--quantization hybrids, and partition-based methods each expose different strengths as \(K\) grows. SymphonyQG, which combines graph routing with RaBitQ scoring, demonstrates that compressed graph search can reduce raw-vector scoring cost and remain strong at shallow or moderate depths. At deeper workload-calibrated depths, however, traversal state, candidate management, neighbor fetching, and memory-access pattern become increasingly important, and partition-style contiguous scoring can become more attractive.\looseness=-1

The main implication is that cross-modal ANNS evaluation should report the operating depth implied by the workload before declaring an index winner. \(K\)NN-Recall@\(K\), Target-Hit@\(K\), throughput, and latency breakdowns should be interpreted at that depth, not only at conventional small \(K\). This shift from fixed-\(K\) leaderboards to workload-calibrated evaluation provides a more reliable basis for choosing among raw graph search, OOD-specialized graph construction, graph--quantization hybrids, and partition-based methods in modern cross-modal retrieval systems. 
In practice, a cross-modal retrieval system should first measure the semantic coverage grid and the reranker-effective useful-depth region, then choose the accuracy objective, and only then select an index family: graph--quanti\-zation hybrids are strong candidates for shallow-to-moderate depths, partition routing with compact scoring becomes attractive as useful \(K\) grows, and OOD-specialized graph construction is most relevant when shallow-\(K\) OOD navigability is the bottleneck.\looseness=-1

\newpage
{
\small
\bibliographystyle{ACM-Reference-Format}
\bibliography{refs}
}

\appendix
\onecolumn
\raggedbottom
\renewcommand{\thesection}{S\arabic{section}}
\renewcommand{\theHsection}{S\arabic{section}}

\renewcommand{\thetable}{S\arabic{table}}
\renewcommand{\theHtable}{S\arabic{table}}

\renewcommand{\thefigure}{S\arabic{figure}}
\renewcommand{\theHfigure}{S\arabic{figure}}

\renewcommand{\theequation}{S\arabic{equation}}
\renewcommand{\theHequation}{S\arabic{equation}}

\setcounter{section}{0}

\setcounter{table}{0}

\setcounter{figure}{0}

\setcounter{equation}{0}

\section{Index and Reranker Configuration}
\label{sec:appendix_index_parameter}

\subsection{Parameter Search Spaces}
\label{app:parameter-spaces}

\begin{table}[H]
\centering
\caption{Build parameter search space. We sweep each method's primary accuracy--efficiency knobs and fix the remaining structural parameters to the defaults of its original publication or official implementation (e.g., LoRANN's \(r=32\), \(s=128\)~\cite{jaasaari2024lorann}), so that no baseline is weakened by values its authors did not intend to be tuned. For HNSW+Ext-RaBitQ, \(n_{\text{list}}=4096\) fixes only the IVF clustering layer of the quantizer; the graph parameters are swept. For RoarGraph, \(N_q=100\) follows~\cite{chen2024roargraph} and is the number of nearest neighbors precomputed per sampled training query.}
\footnotesize
\label{tab:exp_build_params}
\vspace{-1em}
\begin{tabular}{p{0.22\columnwidth} p{0.72\columnwidth}}
\toprule
Index & Build parameter search space \\
\midrule
IVF+Flat & $n_{\text{list}} \in \{16,64,256,512,1024,2048,4096\}$ \\
\addlinespace
IVF+SQ & $n_{\text{list}} \in \{16,64,256,512,1024,2048,4096\},\; \text{8-bit scalar quantization}$ \\
\addlinespace
ScaNN & $n_{\text{leaves}} \in \{16,64,256,512,1024,2048,4096\}$ \\
\addlinespace
IVF+PQFastScan & $n_{\text{list}} \in \{16,64,256,512,1024,2048,4096\},\; m=d/2,\; nbits=4$ \\
\addlinespace
IVF+Ext-RaBitQ & $n_{\text{list}} \in \{16,64,256,512,1024,2048,4096\},\; b \in \{1,3,5,7\}$ \\
\addlinespace
IVF+SAQ & $n_{\text{list}} \in \{16,64,256,512,1024,2048,4096\},\; b \in \{2,4,8\}$ \\
\addlinespace
LoRANN & $n_{\text{clusters}} \in \{256,512,1024,2048,4096\}$ (with additional targets for COCO and VisualNews: $16, 64$) \\
 & $r=32,\; s=128$ \\
 \addlinespace
HNSW & $M \in \{4,8,16,32,64,128\},\; \text{efConstruction} \in \{2M,4M,8M\}$ \\
\addlinespace
HNSW+Ext-RaBitQ & $n_{\text{list}}=4096,\; M \in \{4,8,16,32,64,128\},\; \text{efConstruction} \in \{2M,4M,8M\},\; b \in \{1,3,5,7\}$ \\
\addlinespace
Vamana, RobustVamana & $R \in \{32,64,128\},\; L_{\text{build}} \in \{2R,4R,8R\},\; \alpha \in \{1.0,1.05,1.1,1.2,1.4\}$ \\
\addlinespace
SymphonyQG & $R \in \{32,64,128\},\; L_{\text{build}} \in \{2R,4R,8R\},\; num\_iter=3$ \\
\addlinespace
VSAG & HGraph, $M_{\text{max}} \in \{8,16,32,64\},\; \text{efConstruction} \in \{2M_{\text{max}},4M_{\text{max}},8M_{\text{max}}\},\; \alpha \in \{1.0,1.2,1.4,1.6,1.8,2.0\}$ \\
\addlinespace
RoarGraph, CDMG & $M \in \{4, 8, 16, 32,64,128\},\; L_{\text{build}} \in \{2M,4M,8M\},\; N_q=100$ \\
\bottomrule
\end{tabular}

\vspace{-1em}
\end{table}

\begingroup
\newcolumntype{L}[1]{>{\raggedright\arraybackslash}p{#1}}

\begin{table}[H]
\centering
\caption{Search parameter ranges used to trace recall--QPS frontiers. For graph indexes, the exploration parameter is swept well above the requested \(K\), so that no graph index is capped by the \(L \ge K\) constraint.}
\label{tab:search_params}
\footnotesize
\vspace{-1em}
\begin{tabular}{L{0.13\columnwidth} L{0.25\columnwidth} L{0.52\columnwidth}}
\toprule
$K$ & Index & Search Parameters \\
\midrule

\multirow{7}{*}{$10,100$}

& IVF+Flat, IVF+SQ, IVF+PQFastScan, IVF+SAQ, IVF+Ext-RaBitQ
& $nprobe \in \{1,\dots,n_{\text{list}}\}$ \\
\addlinespace
& ScaNN
& $leaves\_to\_search \in \{1,\dots,n_{\text{leaves}}\}$ \\
\addlinespace
& LoRANN
& $clusters\_to\_search \in \{1,\dots,n_{\text{clusters}}\}$ \\
\addlinespace
& Flat
& no search parameter sweep \\
\addlinespace
& HNSW, HNSW+Ext-RaBitQ, VSAG
& $\text{efSearch} \in \{10,\dots,5120\}$, with additional dataset-specific target-$K$ values \\
\addlinespace
& Vamana, RobustVamana, SymphonyQG
& $L_{\text{search}} \in \{10,\dots,5120\}$, with additional dataset-specific target-$K$ values \\
\addlinespace
& RoarGraph, CDMG
& $L_{\text{search}} \in \{10,\dots,5120\}$, with additional dataset-specific target-$K$ values \\

\midrule

\multirow{7}{0.13\columnwidth}{%
$\mathcal{K}_{\mathrm{eval}}$\\
$\setminus\{10,100\}$%
}

& IVF+Flat, IVF+SQ, IVF+PQFastScan, IVF+SAQ, IVF+Ext-RaBitQ
& $nprobe \in \{1,\dots,n_{\text{list}}\}$ \\
\addlinespace
& ScaNN
& $leaves\_to\_search \in \{1,\dots,n_{\text{leaves}}\}$ \\
\addlinespace
& LoRANN
& $clusters\_to\_search \in \{1,\dots,n_{\text{clusters}}\}$ \\
\addlinespace
& Flat
& no search parameter sweep \\
\addlinespace
& HNSW, HNSW+Ext-RaBitQ, VSAG
& $\text{efSearch} \in \{10,\dots,10240\}$ for COCO,
$\{10,\dots,81920\}$ for VisualNews,
and $\{10,\dots,40960\}$ for WIT, with additional dataset-specific target-$K$ values \\
\addlinespace
& Vamana, RobustVamana, SymphonyQG
& $L_{\text{search}} \in \{10,\dots,10240\}$ for COCO,
$\{10,\dots,81920\}$ for VisualNews,
and $\{10,\dots,40960\}$ for WIT, with additional dataset-specific target-$K$ values \\
\addlinespace
& RoarGraph, CDMG
& $L_{\text{search}} \in \{10,\dots,10240\}$ for COCO,
$\{10,\dots,81920\}$ for VisualNews,
and $\{10,\dots,40960\}$ for WIT, with additional dataset-specific target-$K$ values \\

\bottomrule
\end{tabular}

\end{table}

\endgroup

\subsection{Scoring and Index-Internal Rescoring Configuration}
\label{app:scoring-config}

\begin{table}[H]
\centering
\footnotesize
\setlength{\tabcolsep}{4pt}
\renewcommand{\arraystretch}{1.15}
\caption{Scoring and index-internal rescoring configuration of evaluated methods. The Rescore column indicates whether a method recomputes full-precision embedding distances after quantized distance estimates; it does not apply to full-precision methods (---). SymphonyQG rescores implicitly, avoiding an explicit rescoring pass~\cite{gou2025symphonyqg}.}
\label{tab:scoring-config}
\vspace{-1em}
\begin{tabular}{@{}llll@{}}
\toprule
Method & Routing & Scoring & Rescore \\
\midrule
HNSW & Graph & Full precision & --- \\
Vamana & Graph & Full precision & --- \\
RobustVamana & Graph & Full precision & --- \\
RoarGraph & Graph & Full precision & --- \\
CDMG & Graph & Full precision & --- \\
IVF+Flat & IVF & Full precision & --- \\
Flat & Scan & Full precision & --- \\
\midrule
SymphonyQG & Graph & RaBitQ & Yes (implicit) \\
HNSW+Ext-RaBitQ & Graph & Ext-RaBitQ & No \\
VSAG & Graph & Scalar-quant.\ & No \\
IVF+SQ & IVF & Scalar quant.\ (8-bit) & No \\
IVF+PQFastScan & IVF & PQ (FastScan) & No \\
IVF+Ext-RaBitQ & IVF & Ext-RaBitQ & No \\
IVF+SAQ & IVF & SAQ & No \\
ScaNN & IVF & Anisotropic quant. & No \\
LoRANN & IVF & Reduced-rank regression & No \\
\bottomrule
\end{tabular}

\end{table}

\subsection{Reranker Configuration}
\label{app:reranker-config}

We use the public Qwen3-VL-Reranker-8B checkpoint as released, in bf16, with the official preprocessing (\texttt{qwen-vl-utils}) and the checkpoint's default image-processor setting, under which an image is resized at its original aspect ratio to at most 1,280 visual tokens. The reranker is pointwise: each candidate is paired with the query in a single user turn using the prompt below, and its relevance score is the sigmoid of the difference between the ``yes'' and ``no'' logits at the final prompt position~\cite{li2026qwen3}, obtained from one forward pass without generation. Candidates are ordered by this score.
\begin{tcolorbox}[colback=gray!5, colframe=gray!55, colbacktitle=gray!15, coltitle=black,
  boxrule=0.4pt, arc=1.5pt, left=5pt, right=5pt, top=3pt, bottom=3pt, toptitle=1.5pt, bottomtitle=1.5pt,
  fonttitle=\small\bfseries, title={Reranker Prompt}]
\ttfamily\small
\textless instruction\textgreater Retrieve images relevant to the user's query.\textless/instruction\textgreater\\
\textless query\textgreater\textcolor{blue!60!black}{\{query\}}\textless/query\textgreater\\
\textless document\textgreater\textless image\textgreater\textless/document\textgreater
\end{tcolorbox}
\noindent\texttt{\{query\}} is the query text; the image is attached to the same user turn and follows this text as visual tokens.

\section{Workload-Calibrated Depths}
\label{app:depths}

\subsection{Semantic Coverage Depths Across Encoders and Directions}
\label{sec:appendix_coverage_depth}

\begin{table}[H]
\centering
\footnotesize
\definecolor{entrycol}{RGB}{255, 250, 225}
\definecolor{peakcol}{RGB}{255, 238, 170}
\definecolor{ceilcol}{RGB}{245, 210, 90}
\caption{Full semantic coverage depths \(K_{\mathrm{hit}}(\alpha)\) across all vision--language encoders and available retrieval directions. The table reports exact embedding-rank quantiles, independent of approximate index quality. The selected \(\mathcal{K}_{\mathrm{eval}}\setminus\{10,100\}\) column lists the workload-calibrated depths used for index evaluation. The CLIP checkpoints are \nolinkurl{laion/CLIP-ViT-B-32-laion2B-s34B-b79K}, \nolinkurl{laion/CLIP-ViT-L-14-laion2B-s32B-b82K}, and \nolinkurl{laion/CLIP-ViT-bigG-14-laion2B-39B-b160k}, respectively. The SigLIP2 models use the OpenCLIP identifiers \nolinkurl{ViT-B-32-SigLIP2-256} and \nolinkurl{ViT-L-16-SigLIP2-256}, both with \texttt{pretrained="webli"}. For \(I\!\to\!T\), the selected depths follow the coverage quantiles chosen for \(T\!\to\!I\) on the same dataset.}
\label{tab:required-k-full}
\vspace{-1em}
\resizebox{\linewidth}{!}{%
\begin{tabular}{lllrrrrrrrrrr}
\toprule
\textbf{Dataset} & \textbf{Direction} & \textbf{Encoder} &
\(K_{\mathrm{hit}}(0.45)\) &
\(K_{\mathrm{hit}}(0.50)\) &
\(K_{\mathrm{hit}}(0.55)\) &
\(K_{\mathrm{hit}}(0.60)\) &
\(K_{\mathrm{hit}}(0.65)\) &
\(K_{\mathrm{hit}}(0.70)\) &
\(K_{\mathrm{hit}}(0.90)\) &
\(K_{\mathrm{hit}}(0.95)\) &
\(K_{\mathrm{hit}}(0.99)\) &
\textbf{Selected \(\mathcal{K}_{\mathrm{eval}}\setminus\{10,100\} \)} \\
\midrule

COCO & $T\!\to\!I$ & CLIP ViT-B/32 & 28 & 40 & 57 & 80 & 114 & 166 & 868 & 1,560 & 4,710 & \(868;\ 1{,}560;\ 4{,}710\) \\
COCO & $T\!\to\!I$ & CLIP ViT-L/14 & 15 & 23 & 34 & 50 & 74 & 108 & 679 & 1,271 & 3,505 &  \\
COCO & $T\!\to\!I$ & CLIP ViT-G/14 & 10 & 15 & 23 & 34 & 51 & 77 & 545 & 1,072 & 3,012 &  \\
COCO & $T\!\to\!I$ & SigLIP2 ViT-B/32 & 13 & 19 & 28 & 41 & 59 & 88 & 568 & 1,117 & 3,015 &  \\
COCO & $T\!\to\!I$ & SigLIP2 ViT-L/16 & 8 & 11 & 17 & 26 & 39 & 60 & 463 & 955 & 2,739 &  \\

COCO & $I\!\to\!T$ & CLIP ViT-B/32 & 7 & 10 & 15 & 22 & 32 & 47 & 299 & 645 & 2,055 & \(299;\ 645;\ 2{,}055\) \\
COCO & $I\!\to\!T$ & CLIP ViT-L/14 & 4 & 6 & 9 & 13 & 20 & 29 & 202 & 431 & 1,692 &  \\
COCO & $I\!\to\!T$ & CLIP ViT-G/14 & 3 & 4 & 6 & 9 & 13 & 20 & 148 & 363 & 1,200 &  \\
COCO & $I\!\to\!T$ & SigLIP2 ViT-B/32 & 4 & 5 & 7 & 11 & 16 & 23 & 172 & 398 & 1,530 &  \\
COCO & $I\!\to\!T$ & SigLIP2 ViT-L/16 & 2 & 3 & 4 & 6 & 9 & 14 & 97 & 274 & 1,129 &  \\

\midrule

VisualNews & $T\!\to\!I$ & CLIP ViT-B/32 & 38 & 59 & 93 & 149 & 246 & 430 & 11,269 & 48,341 & -- & \(38;\ 430;\ 48{,}341\) \\
VisualNews & $T\!\to\!I$ & CLIP ViT-L/14 & 15 & 23 & 36 & 57 & 92 & 159 & 4,504 & 24,035 & -- &  \\
VisualNews & $T\!\to\!I$ & CLIP ViT-G/14 & 7 & 11 & 16 & 25 & 40 & 69 & 2,207 & 13,502 & -- &  \\
VisualNews & $T\!\to\!I$ & SigLIP2 ViT-B/32 & 114 & 187 & 304 & 504 & 845 & 1,468 & 24,516 & 77,428 & -- &  \\
VisualNews & $T\!\to\!I$ & SigLIP2 ViT-L/16 & 20 & 32 & 52 & 87 & 151 & 271 & 7,677 & 31,601 & -- &  \\

VisualNews & $I\!\to\!T$ & CLIP ViT-B/32 & 36 & 56 & 88 & 143 & 235 & 407 & 8,668 & 33,277 & -- & \(36;\ 407;\ 33{,}277\) \\
VisualNews & $I\!\to\!T$ & CLIP ViT-L/14 & 17 & 26 & 40 & 62 & 100 & 166 & 3,775 & 16,443 & -- &  \\
VisualNews & $I\!\to\!T$ & CLIP ViT-G/14 & 8 & 11 & 16 & 25 & 40 & 66 & 1,719 & 8,871 & 111,056 &  \\
VisualNews & $I\!\to\!T$ & SigLIP2 ViT-B/32 & 92 & 150 & 246 & 408 & 684 & 1,176 & 17,520 & 48,326 & -- &  \\
VisualNews & $I\!\to\!T$ & SigLIP2 ViT-L/16 & 18 & 28 & 46 & 77 & 131 & 229 & 4,976 & 17,441 & 107,426 &  \\

\midrule

WIT & $T\!\to\!I$ & CLIP ViT-B/32 & 1,032 & 1,673 & 2,527 & 4,193 & 8,657 & 17,054 & 191,661 & 545,908 & -- & \(1{,}032;\ 4{,}193;\ 17{,}054\) \\
WIT & $T\!\to\!I$ & CLIP ViT-L/14 & 282 & 473 & 788 & 1,510 & 2,930 & 5,387 & 85,606 & 330,509 & -- &  \\
WIT & $T\!\to\!I$ & CLIP ViT-G/14 & 116 & 204 & 316 & 560 & 1,052 & 1,918 & 51,206 & 154,464 & -- &  \\
WIT & $T\!\to\!I$ & SigLIP2 ViT-B/32 & 1,088 & 1,647 & 2,609 & 3,840 & 6,600 & 11,624 & 123,476 & 351,608 & -- &  \\
WIT & $T\!\to\!I$ & SigLIP2 ViT-L/16 & 169 & 261 & 352 & 614 & 991 & 1,904 & 32,566 & 117,258 & -- &  \\

\bottomrule
\multicolumn{13}{l}{\scriptsize \textit{Note:} -- indicates required depths exceeding 10\% of the database scale.} \\
\end{tabular}%
} %
\end{table}

\begin{table}[H]
\centering
\footnotesize
\caption{Normalized area under the Target-Hit@\(K\) curves of Figure~\ref{fig:depth-curves-a} over \(\log_{10}K\) (higher = task positives at smaller \(K\)).}
\label{tab:encoder-auc}
\begin{tabular}{lrrrrr}
\toprule
\textbf{Encoder} & COCO \(T\!\to\!I\) & COCO \(I\!\to\!T\) & VisualNews \(T\!\to\!I\) & VisualNews \(I\!\to\!T\) & WIT \(T\!\to\!I\) \\
\midrule
CLIP ViT-B/32 & 0.620 & 0.769 & 0.620 & 0.629 & 0.453 \\
CLIP ViT-L/14 & 0.665 & 0.802 & 0.686 & 0.684 & 0.535 \\
CLIP ViT-G/14 & 0.695 & 0.826 & 0.737 & 0.741 & 0.595 \\
SigLIP2 ViT-B/32 & 0.679 & 0.815 & 0.546 & 0.566 & 0.465 \\
SigLIP2 ViT-L/16 & 0.715 & 0.848 & 0.662 & 0.677 & 0.592 \\
\bottomrule
\end{tabular}

\end{table}

\subsection{Late-Interaction and Matryoshka Embeddings}
\label{app:embedding-families}

We measure \(K_{\mathrm{hit}}(\alpha)\) from exact rankings on all five workloads using ColPali v1.3~\cite{faysse2025colpali}, Ops-ColQwen3-4B~\cite{ops_colqwen3_4b}, and Qwen3-VL-Embedding-2B~\cite{li2026qwen3}. The late-interaction models score a pair with MaxSim, the sum over the query-side embeddings of each embedding's maximum similarity to the document-side embeddings. For \(T\!\to\!I\), the query side is the caption's token embeddings; for \(I\!\to\!T\), we treat the image's patch embeddings as the query side, so a candidate caption is scored by summing, over patches, each patch's maximum similarity to the caption's token embeddings. For Qwen3-VL-Embedding-2B, we evaluate the full 2048-dimensional vectors and prefixes of 1024, 512, 256, 128, and 64 dimensions, with each truncated embedding re-normalized to unit L2 norm.

\begin{figure}[H]
\centering
\begin{subfigure}{\linewidth}
\centering
\includegraphics[width=0.8\linewidth]{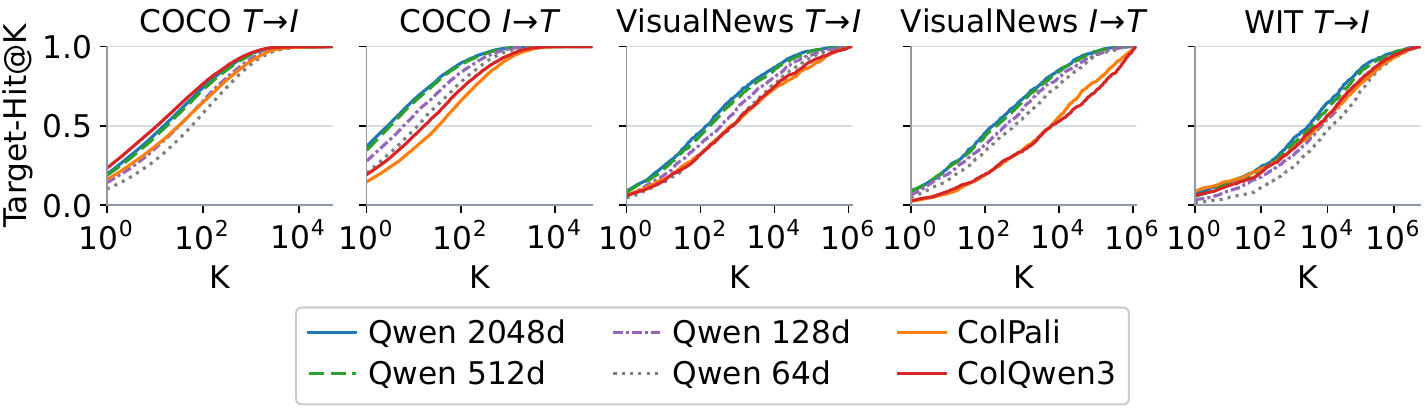}
\caption{Target-Hit@\(K\) under exact retrieval.}
\end{subfigure}
\par\medskip
\begin{subfigure}{\linewidth}
\centering
\includegraphics[width=0.8\linewidth]{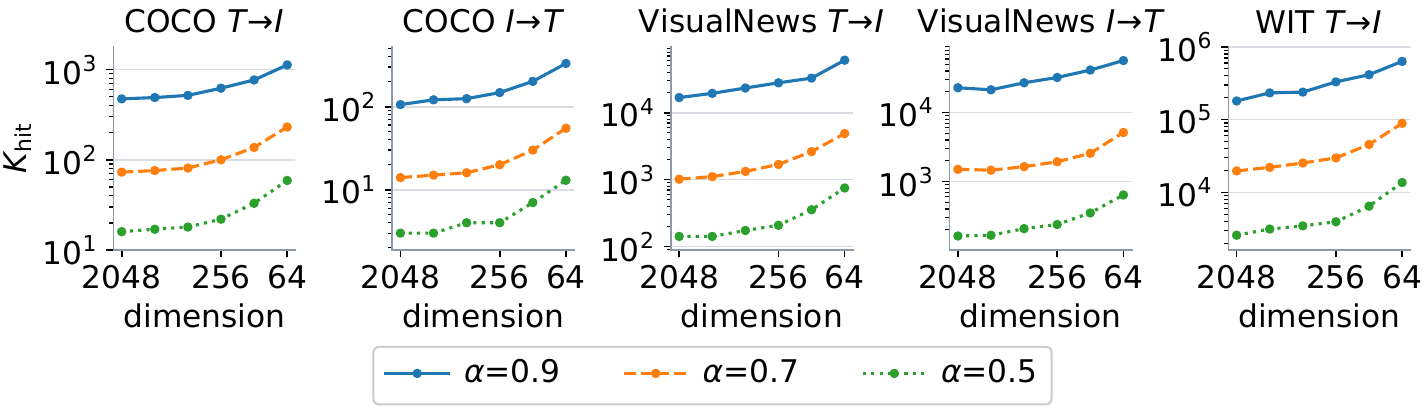}
\caption{\(K_{\mathrm{hit}}(\alpha)\) versus Matryoshka dimension.}
\end{subfigure}
\caption{Semantic coverage depths for ColPali v1.3, Ops-ColQwen3-4B, and Qwen3-VL-Embedding-2B across five workloads.}
\label{fig:app-embedding-families}
\end{figure}

\begin{table}[H]
\centering\footnotesize
\caption{\(K_{\mathrm{hit}}(\alpha)\) for CLIP ViT-B/32, late-interaction models, and full-dimensional and truncated Qwen3-VL-Embedding-2B embeddings.}
\label{tab:app-embedding-families}
\begin{tabular}{lllrrrr}
\toprule
\textbf{Dataset} & \textbf{Dir.} & \textbf{Encoder} & \(K_{\mathrm{hit}}(0.50)\) & \(K_{\mathrm{hit}}(0.70)\) & \(K_{\mathrm{hit}}(0.90)\) & \(K_{\mathrm{hit}}(0.95)\) \\
\midrule
COCO & \(T\!\to\!I\) & CLIP ViT-B/32 & 40 & 166 & 868 & 1{,}560 \\
 & & Qwen3-VL-Emb-2B (d=2048) & 16 & 73 & 473 & 907 \\
 & & Qwen3-VL-Emb-2B (d=64) & 59 & 231 & 1{,}124 & 2{,}064 \\
 & & ColPali v1.3 & 32 & 154 & 910 & 1{,}749 \\
 & & Ops-ColQwen3-4B & 11 & 58 & 408 & 844 \\
\midrule
COCO & \(I\!\to\!T\) & CLIP ViT-B/32 & 10 & 47 & 299 & 645 \\
 & & Qwen3-VL-Emb-2B (d=2048) & 3 & 14 & 106 & 268 \\
 & & Qwen3-VL-Emb-2B (d=64) & 13 & 55 & 332 & 669 \\
 & & ColPali v1.3 & 33 & 137 & 772 & 1{,}529 \\
 & & Ops-ColQwen3-4B & 17 & 78 & 537 & 1{,}157 \\
\midrule
VisualNews & \(T\!\to\!I\) & CLIP ViT-B/32 & 59 & 430 & 11{,}269 & 48{,}341 \\
 & & Qwen3-VL-Emb-2B (d=2048) & 142 & 1{,}015 & 16{,}818 & 45{,}777 \\
 & & Qwen3-VL-Emb-2B (d=64) & 751 & 4{,}875 & 60{,}817 & 145{,}428 \\
 & & ColPali v1.3 & 669 & 6{,}532 & 141{,}087 & 315{,}661 \\
 & & Ops-ColQwen3-4B & 712 & 5{,}788 & 86{,}291 & 280{,}815 \\
\midrule
VisualNews & \(I\!\to\!T\) & CLIP ViT-B/32 & 56 & 407 & 8{,}668 & 33{,}277 \\
 & & Qwen3-VL-Emb-2B (d=2048) & 162 & 1{,}500 & 22{,}882 & 55{,}600 \\
 & & Qwen3-VL-Emb-2B (d=64) & 638 & 5{,}143 & 56{,}725 & 118{,}015 \\
 & & ColPali v1.3 & 6{,}238 & 37{,}569 & 362{,}716 & 691{,}342 \\
 & & Ops-ColQwen3-4B & 6{,}228 & 79{,}232 & 556{,}994 & 806{,}192 \\
\midrule
WIT & \(T\!\to\!I\) & CLIP ViT-B/32 & 1{,}673 & 17{,}054 & 191{,}661 & 545{,}908 \\
 & & Qwen3-VL-Emb-2B (d=2048) & 2{,}583 & 19{,}731 & 180{,}511 & 616{,}526 \\
 & & Qwen3-VL-Emb-2B (d=64) & 13{,}676 & 88{,}941 & 631{,}624 & 1{,}494{,}056 \\
 & & ColPali v1.3 & 5{,}373 & 49{,}722 & 585{,}699 & 1{,}519{,}810 \\
 & & Ops-ColQwen3-4B & 4{,}887 & 36{,}782 & 423{,}290 & 1{,}216{,}400 \\
\bottomrule
\end{tabular}

\end{table}

\subsection{Text-to-Video Workload}
\label{sec:appendix_video}

Table~\ref{tab:required-k-video} reports \(K_{\mathrm{hit}}(\alpha)\) for text-to-video retrieval on MultiVENT 2.0~\cite{kriz2025multivent}: 2,546 English event-centric queries against 218K news videos, with the benchmark's relevance judgments as task positives. We use MultiVENT 2.0 because it combines a large corpus with human relevance judgments: its corpus falls within the size range of the image databases in our evaluation (123K--6.5M), whereas widely used benchmarks such as MSR-VTT~\cite{xu2016msr} and VATEX~\cite{wang2019vatex} contain only 10K clips and 41K videos, respectively. Queries and videos are embedded with Qwen3-VL-Embedding-2B~\cite{li2026qwen3}, a single-vector encoder that accepts video input, at its full 2048 dimensions and at Matryoshka-truncated prefixes re-normalized to unit L2 norm.

\begin{table}[H]
\centering
\footnotesize
\caption{Semantic coverage depths \(K_{\mathrm{hit}}(\alpha)\) on MultiVENT 2.0 text-to-video retrieval. At the full 2048 dimensions, \(K=100\) covers 84\% of the queries.}
\label{tab:required-k-video}
\vspace{-1em}
\begin{tabular}{lrrrrrrrrr}
\toprule
\textbf{Encoder} & \(K_{\mathrm{hit}}(0.45)\) & \(K_{\mathrm{hit}}(0.50)\) & \(K_{\mathrm{hit}}(0.55)\) & \(K_{\mathrm{hit}}(0.60)\) & \(K_{\mathrm{hit}}(0.65)\) & \(K_{\mathrm{hit}}(0.70)\) & \(K_{\mathrm{hit}}(0.90)\) & \(K_{\mathrm{hit}}(0.95)\) & \(K_{\mathrm{hit}}(0.99)\) \\
\midrule
Qwen3-VL-Emb-2B (d=2048) & 3 & 4 & 6 & 9 & 14 & 22 & 251 & 823 & 7{,}398 \\
Qwen3-VL-Emb-2B (d=1024) & 3 & 4 & 6 & 9 & 15 & 24 & 260 & 889 & 8{,}039 \\
Qwen3-VL-Emb-2B (d=512) & 3 & 5 & 7 & 11 & 17 & 28 & 323 & 1{,}152 & 7{,}666 \\
Qwen3-VL-Emb-2B (d=256) & 4 & 6 & 10 & 15 & 23 & 35 & 422 & 1{,}525 & 11{,}933 \\
Qwen3-VL-Emb-2B (d=128) & 6 & 10 & 16 & 25 & 39 & 59 & 699 & 2{,}466 & 13{,}367 \\
Qwen3-VL-Emb-2B (d=64) & 17 & 26 & 42 & 61 & 98 & 151 & 1{,}498 & 4{,}067 & 21{,}851 \\
\bottomrule
\end{tabular}

\end{table}

\subsection{SLA-Constrained Depth Selection}
\label{app:sla}

A near-optimal reranking depth may still exceed the latency budget. We therefore select the serving depth and index configuration jointly, using exact-candidate utility as a reference. Given a budget \(B\) on the latency of the two-stage retrieval pipeline,
\begin{equation}
\begin{aligned}
(I^{\star},\theta^{\star},K^{\star}) =\ & \arg\max_{I,\,\theta,\,K\in\mathcal{K}_{\mathrm{eval}}} U_{\mathrm{ref}}(K)\\
\text{s.t.}\quad & \mathrm{Acc}_m(I,\theta,K)\ge\tau_m(K),\\
& L_{\mathrm{search}}(I,\theta,K)+L_{\mathrm{rerank}}(K)\le B,
\end{aligned}
\label{eq:sla-selection}
\end{equation}
where \(U_{\mathrm{ref}}(K)\) is the reference utility, the downstream utility of reranking the exact embedding top-\(K\) candidates (\(U(K)\) of Section~\ref{sec:depth-eval}), \(I\) is an index, \(\theta\) its search-time parameter (Table~\ref{tab:search_params}), \(\mathrm{Acc}_m\) is \(K\)NN-Recall@\(K\) or Target-Hit@\(K\) with the accuracy target \(\tau_m(K)\) of Table~\ref{tab:winners-by-k}, \(L_{\mathrm{search}}(I,\theta,K)\) is the per-query latency of the first-stage search at that operating point, and \(L_{\mathrm{rerank}}(K)\) is the per-query latency of reranking \(K\) candidates. Eq.~\eqref{eq:sla-selection} maximizes the utility of the exact top-\(K\) candidates, not the utility of the candidates that \(I\) returns at \((\theta, K)\). Since \(U_{\mathrm{ref}}(K)\) depends on \(K\) alone, the rule separates into two steps: for each depth, the accuracy constraint admits the operating points behind Table~\ref{tab:winners-by-k} and the fastest of them leaves the most room under the budget; across depths, the budget selects the \(K\) with the highest \(U_{\mathrm{ref}}(K)\) whose total latency fits. Every term except \(L_{\mathrm{rerank}}(K)\) is measured by the main experiments; this section supplies \(L_{\mathrm{rerank}}(K)\) and tabulates the selection frontier for every workload, so that Eq.~\eqref{eq:sla-selection} can be evaluated for any budget.

\noindent\textbf{Protocol.}
\(L_{\mathrm{rerank}}(K)\) is the wall-clock time to score the exact top-\(K\) embedding candidates of one query with the reranker of Section~\ref{sec:exp-setting} (Qwen3-VL-Reranker-8B, bf16; the same prompt and scoring rule as \(U_{\mathrm{ref}}(K)\)) and to sort the scores. The reranker is served with vLLM~0.30 with its default serving optimizations (continuous batching, prefix caching, CUDA graphs) on four NVIDIA RTX A6000 GPUs, with the \(K\) candidates of one query spread over the four GPUs, so the numbers describe one query occupying the whole replica. Candidate images reside on the serving host, so no image bytes cross the network during timing. We time a 10\% sample of the evaluation queries of each workload at \(\mathcal{K}_{\mathrm{eval}}\) and at the \(K_{\mathrm{hit}}(\alpha)\) grid of Table~\ref{tab:required-k-real} for \(\alpha\in[0.45,0.70]\), and report the median and the 95th percentile over queries in Table~\ref{tab:app-sla-rerank}. Using the reranking P95 instead of the median raises the budget required to admit each depth and may change the selected depth at a fixed budget. \(L_{\mathrm{search}}\) needs no new measurement: the frontiers behind Table~\ref{tab:winners-by-k} are measured with one query at a time, so the per-query search latency of an operating point is the inverse of its throughput, and we take it for the fastest feasible index at each depth. We use mean search latency and median reranking latency to construct a reference latency estimate. This sum is not a measurement of the end-to-end latency distribution and does not establish a tail-latency SLA guarantee. \(U_{\mathrm{ref}}(K)\) is the reranked nDCG@10 of the exact top-\(K\) candidates (Figure~\ref{fig:depth-curves}).

\noindent\textbf{Results.}
Reranking dominates the estimated latency at the calibrated depths on this setup. The fastest feasible index searches in milliseconds, whereas median reranking time reaches 259.1~s on VisualNews at \(K=48{,}341\) (Tables~\ref{tab:app-sla-rerank}--\ref{tab:app-sla-frontier}). Under the reference estimate, a budget below one second can admit \(K=10\) on all three text-to-image workloads and \(K=100\) on VisualNews and WIT. Except for VisualNews at \(K=38\), the calibrated evaluation depths require more than one second.

\noindent Not every evaluation depth is selected for serving. VisualNews at \(K=48{,}341\) and WIT at \(K=17{,}054\) have lower reference utility and higher estimated latency than shallower evaluated points, so Eq.~\eqref{eq:sla-selection} does not select them. These depths remain useful for studying candidate-generation costs, not as serving recommendations for this reranker.

\noindent For the same reranker and quality settings, a deployment can substitute its own reranking-latency measurements. A different reranker requires new utility measurements and depth calibration. The index results remain specific to the evaluated depths, embeddings, hardware, and execution settings.

\begin{table}[H]
\centering
\scriptsize
\setlength{\tabcolsep}{4pt}
\renewcommand{\arraystretch}{1.05}
\caption{Reranking latency \(L_{\mathrm{rerank}}(K)\) per query (Qwen3-VL-Reranker-8B on four RTX A6000 GPUs, candidates of one query spread over the GPUs). Median and 95th percentile over a 10\% query sample at \(\mathcal{K}_{\mathrm{eval}}\) and at the \(K_{\mathrm{hit}}(\alpha)\) grid of Table~\ref{tab:required-k-real}.}
\label{tab:app-sla-rerank}
\vspace{-1em}
\begin{tabular}{lrrrrr}
\toprule
\textbf{Workload} & \(\boldsymbol{K}\) & \(\boldsymbol{\alpha}\) & \textbf{Tokens/pair} & \textbf{Median (s)} & \textbf{P95 (s)} \\
\midrule
COCO \(T\!\to\!I\) & 10 & -- & 311 & 0.33 & 0.37 \\
COCO \(T\!\to\!I\) & 28 & 0.45 & 311 & 0.59 & 0.63 \\
COCO \(T\!\to\!I\) & 40 & 0.50 & 311 & 0.77 & 0.83 \\
COCO \(T\!\to\!I\) & 57 & 0.55 & 311 & 1.03 & 1.10 \\
COCO \(T\!\to\!I\) & 80 & 0.60 & 311 & 1.36 & 1.45 \\
COCO \(T\!\to\!I\) & 100 & -- & 311 & 1.63 & 1.72 \\
COCO \(T\!\to\!I\) & 114 & 0.65 & 311 & 1.85 & 1.94 \\
COCO \(T\!\to\!I\) & 166 & 0.70 & 312 & 2.58 & 2.70 \\
COCO \(T\!\to\!I\) & 868 & 0.90 & 311 & 11.6 & 12.1 \\
COCO \(T\!\to\!I\) & 1,560 & 0.95 & 311 & 20.5 & 21.4 \\
COCO \(T\!\to\!I\) & 4,710 & 0.99 & 311 & 61.0 & 63.2 \\
\midrule
VisualNews \(T\!\to\!I\) & 10 & -- & 157 & 0.22 & 0.23 \\
VisualNews \(T\!\to\!I\) & 38 & 0.45 & 157 & 0.39 & 0.41 \\
VisualNews \(T\!\to\!I\) & 59 & 0.50 & 157 & 0.58 & 0.61 \\
VisualNews \(T\!\to\!I\) & 93 & 0.55 & 157 & 0.80 & 0.83 \\
VisualNews \(T\!\to\!I\) & 100 & -- & 157 & 0.81 & 0.87 \\
VisualNews \(T\!\to\!I\) & 149 & 0.60 & 157 & 1.13 & 1.18 \\
VisualNews \(T\!\to\!I\) & 246 & 0.65 & 157 & 1.68 & 1.76 \\
VisualNews \(T\!\to\!I\) & 430 & 0.70 & 157 & 2.64 & 2.78 \\
VisualNews \(T\!\to\!I\) & 48,341 & 0.95 & 157 & 259.1 & 270.2 \\
\midrule
WIT \(T\!\to\!I\) & 10 & -- & 122 & 0.19 & 0.22 \\
WIT \(T\!\to\!I\) & 100 & -- & 124 & 0.74 & 0.91 \\
WIT \(T\!\to\!I\) & 1,032 & 0.45 & 124 & 4.52 & 6.38 \\
WIT \(T\!\to\!I\) & 1,673 & 0.50 & 124 & 7.11 & 10.3 \\
WIT \(T\!\to\!I\) & 2,527 & 0.55 & 125 & 10.4 & 15.3 \\
WIT \(T\!\to\!I\) & 4,193 & 0.60 & 125 & 17.1 & 24.8 \\
WIT \(T\!\to\!I\) & 8,657 & 0.65 & 125 & 34.9 & 49.7 \\
WIT \(T\!\to\!I\) & 17,054 & 0.70 & 125 & 69.3 & 96.9 \\
\bottomrule
\end{tabular}

\end{table}

\begin{table}[H]
\centering
\scriptsize
\setlength{\tabcolsep}{4pt}
\renewcommand{\arraystretch}{1.05}
\caption{Reference latency--utility operating points for Eq.~\eqref{eq:sla-selection}: for each workload, objective and \(K\in\mathcal{K}_{\mathrm{eval}}\), the reference utility \(U_{\mathrm{ref}}(K)\) (reranked nDCG@10 of the exact top-\(K\) candidates), the fastest feasible index of Table~\ref{tab:winners-by-k}, its search latency, the median reranking latency and their sum. For a budget \(B\), the selected depth is the row with the largest \(U_{\mathrm{ref}}(K)\) among those with total latency at most \(B\).}
\label{tab:app-sla-frontier}
\vspace{-1em}
\begin{tabular}{llrrlrrr}
\toprule
\textbf{Workload} & \textbf{Objective} & \(\boldsymbol{K}\) & \(\boldsymbol{U_{\mathrm{ref}}(K)}\) & \textbf{Fastest feasible index} & \textbf{Search (ms)} & \textbf{Rerank (s)} & \textbf{Total (s)} \\
\midrule
COCO \(T\!\to\!I\) & \(K\)NN-Recall@\(K\) & 10 & 0.265 & SymphonyQG & 0.11 & 0.33 & 0.33 \\
COCO \(T\!\to\!I\) & \(K\)NN-Recall@\(K\) & 100 & 0.377 & SymphonyQG & 0.39 & 1.63 & 1.63 \\
COCO \(T\!\to\!I\) & \(K\)NN-Recall@\(K\) & 868 & 0.416 & IVF+SQ & 0.90 & 11.6 & 11.6 \\
COCO \(T\!\to\!I\) & \(K\)NN-Recall@\(K\) & 1,560 & 0.421 & IVF+SQ & 1.7 & 20.5 & 20.5 \\
COCO \(T\!\to\!I\) & \(K\)NN-Recall@\(K\) & 4,710 & 0.422 & IVF+SQ & 3.7 & 61.0 & 61.0 \\
\midrule
COCO \(T\!\to\!I\) & Target-Hit@\(K\) & 10 & 0.265 & SymphonyQG & 0.05 & 0.33 & 0.33 \\
COCO \(T\!\to\!I\) & Target-Hit@\(K\) & 100 & 0.377 & ScaNN & 0.12 & 1.63 & 1.63 \\
COCO \(T\!\to\!I\) & Target-Hit@\(K\) & 868 & 0.416 & LoRANN & 0.10 & 11.6 & 11.6 \\
COCO \(T\!\to\!I\) & Target-Hit@\(K\) & 1,560 & 0.421 & LoRANN & 0.12 & 20.5 & 20.5 \\
COCO \(T\!\to\!I\) & Target-Hit@\(K\) & 4,710 & 0.422 & LoRANN & 0.09 & 61.0 & 61.0 \\
\midrule
VisualNews \(T\!\to\!I\) & \(K\)NN-Recall@\(K\) & 10 & 0.207 & SymphonyQG & 0.30 & 0.22 & 0.22 \\
VisualNews \(T\!\to\!I\) & \(K\)NN-Recall@\(K\) & 38 & 0.220 & SymphonyQG & 0.54 & 0.39 & 0.39 \\
VisualNews \(T\!\to\!I\) & \(K\)NN-Recall@\(K\) & 100 & 0.213 & SymphonyQG & 1.1 & 0.81 & 0.81 \\
VisualNews \(T\!\to\!I\) & \(K\)NN-Recall@\(K\) & 430 & 0.223 & SymphonyQG & 2.4 & 2.64 & 2.65 \\
VisualNews \(T\!\to\!I\) & \(K\)NN-Recall@\(K\) & 48,341 & 0.214 & IVF+SQ & 74.0 & 259.1 & 259.2 \\
\midrule
VisualNews \(T\!\to\!I\) & Target-Hit@\(K\) & 10 & 0.207 & SymphonyQG & 0.12 & 0.22 & 0.22 \\
VisualNews \(T\!\to\!I\) & Target-Hit@\(K\) & 38 & 0.220 & SymphonyQG & 0.21 & 0.39 & 0.39 \\
VisualNews \(T\!\to\!I\) & Target-Hit@\(K\) & 100 & 0.213 & SymphonyQG & 0.38 & 0.81 & 0.81 \\
VisualNews \(T\!\to\!I\) & Target-Hit@\(K\) & 430 & 0.223 & SymphonyQG & 0.48 & 2.64 & 2.64 \\
VisualNews \(T\!\to\!I\) & Target-Hit@\(K\) & 48,341 & 0.214 & ScaNN & 3.9 & 259.1 & 259.1 \\
\midrule
WIT \(T\!\to\!I\) & \(K\)NN-Recall@\(K\) & 10 & 0.102 & SymphonyQG & 1.3 & 0.19 & 0.20 \\
WIT \(T\!\to\!I\) & \(K\)NN-Recall@\(K\) & 100 & 0.150 & SymphonyQG & 2.9 & 0.74 & 0.74 \\
WIT \(T\!\to\!I\) & \(K\)NN-Recall@\(K\) & 1,032 & 0.186 & IVF+Ext-RaBitQ & 7.7 & 4.52 & 4.53 \\
WIT \(T\!\to\!I\) & \(K\)NN-Recall@\(K\) & 4,193 & 0.194 & IVF+Ext-RaBitQ & 12.5 & 17.1 & 17.1 \\
WIT \(T\!\to\!I\) & \(K\)NN-Recall@\(K\) & 17,054 & 0.188 & IVF+SQ & 41.0 & 69.3 & 69.3 \\
\midrule
WIT \(T\!\to\!I\) & Target-Hit@\(K\) & 10 & 0.102 & SymphonyQG & 0.32 & 0.19 & 0.19 \\
WIT \(T\!\to\!I\) & Target-Hit@\(K\) & 100 & 0.150 & SymphonyQG & 0.31 & 0.74 & 0.74 \\
WIT \(T\!\to\!I\) & Target-Hit@\(K\) & 1,032 & 0.186 & SymphonyQG & 1.6 & 4.52 & 4.53 \\
WIT \(T\!\to\!I\) & Target-Hit@\(K\) & 4,193 & 0.194 & ScaNN & 2.6 & 17.1 & 17.1 \\
WIT \(T\!\to\!I\) & Target-Hit@\(K\) & 17,054 & 0.188 & IVF+PQFastScan & 2.5 & 69.3 & 69.3 \\
\bottomrule
\end{tabular}

\end{table}

\subsection{Recalibration under Corpus Growth}
\label{sec:recalibration-growth}

To check when corpus growth requires recalibration, we compare measured coverage depths with estimates obtained by rescaling for database size. We test additions from the same dataset and from another dataset while holding embeddings, task positives, and queries fixed.

\noindent\textbf{Protocol.}
Using CLIP ViT-B/32 embeddings and query sets of our main experiments (Section~\ref{sec:exp-setting}), we started each workload from a database of \(M_0\) items holding 50\% of the full database, including every task positive of the query set, and appended the remaining items in random order in steps of 10\% of the full database until the database size \(M\) reached \(2M_0\). At every step we measured \(K_{\mathrm{hit}}(\alpha)\) by exact search, with three random append orders, and compared it with the value rescaled from \(M_0\) by the \(M\)-dependence of Section~\ref{sec:depth-model}, \(K_{\mathrm{hit}}(M)\approx K_{\mathrm{hit}}(M_0)\,M/M_0\). To test growth from a different distribution, we appended VisualNews images, embedded with the same encoder, to the COCO image database at the same rates.

\noindent\textbf{Results.}
Table~\ref{tab:app-rescale} reports the measured and rescaled values.
\squishlist
\item \textit{Same-distribution growth.} On all five workloads, \(K_{\mathrm{hit}}\) grew in proportion to the database size. Up to \(2M_0\), the rescaled value was within 2\% of the measurement wherever \(K_{\mathrm{hit}}\ge 100\), and within 4.5\% at the shallow \(\alpha\) where \(K_{\mathrm{hit}}\) is in the tens. On COCO \(T\!\to\!I\), for example, \(K_{\mathrm{hit}}(0.90)\) was 435 at \(M_0\) and 868 at \(2M_0\), against a rescaled value of 869, and the three append orders differed by at most 3.
\item \textit{Growth from a different distribution.} Doubling the COCO image database with VisualNews images raised \(K_{\mathrm{hit}}(0.90)\) only from 868 to 968, 44\% below the rescaled value of 1,736.
\squishlistend

\noindent These experiments support proportional rescaling as a provisional estimate under the tested same-distribution conditions. They do not justify applying the same rule after a distribution change. The embeddings and task positives are fixed in both experiments, so \(\delta(\mathbf{q})\) does not change. What changes is the fraction of added non-positive objects closer than the nearest positive. We therefore recommend checking the rescaled estimate on a held-out query sample and remeasuring coverage depths when the estimate no longer matches the observed ranks.

\begin{table}[H]
\centering
\scriptsize
\setlength{\tabcolsep}{4pt}
\renewcommand{\arraystretch}{1.05}
\caption{\(K_{\mathrm{hit}}(\alpha)\) measured while the database size \(M\) grows from \(M_0\) to \(2M_0\), and the value rescaled from \(M_0\) by \(M/M_0\). Last row: COCO image database doubled with VisualNews images. Entries are means over the three append orders, rounded to the nearest integer.}
\label{tab:app-rescale}
\vspace{-1em}
\begin{tabular}{llrrrrr}
\toprule
Workload & \(\alpha\) & \(M_0\) & \multicolumn{2}{c}{\(1.2M_0\)} & \multicolumn{2}{c}{\(2M_0\)} \\
 & & & meas. & resc. & meas. & resc. \\
\midrule
COCO \(T\!\to\!I\) & 0.70 & 83 & 100 & 100 & 166 & 166 \\
 & 0.90 & 435 & 521 & 522 & 868 & 869 \\
 & 0.95 & 781 & 936 & 937 & 1,560 & 1,562 \\
COCO \(I\!\to\!T\) & 0.70 & 24 & 29 & 29 & 47 & 49 \\
 & 0.90 & 150 & 179 & 180 & 299 & 299 \\
 & 0.95 & 323 & 384 & 387 & 645 & 645 \\
VisualNews \(T\!\to\!I\) & 0.70 & 215 & 258 & 258 & 430 & 431 \\
 & 0.90 & 5,619 & 6,748 & 6,743 & 11,269 & 11,239 \\
 & 0.95 & 24,164 & 29,006 & 28,997 & 48,341 & 48,329 \\
VisualNews \(I\!\to\!T\) & 0.70 & 203 & 244 & 244 & 407 & 407 \\
 & 0.90 & 4,331 & 5,193 & 5,198 & 8,668 & 8,663 \\
 & 0.95 & 16,674 & 19,981 & 20,009 & 33,277 & 33,348 \\
WIT \(T\!\to\!I\) & 0.70 & 8,467 & 10,162 & 10,161 & 17,054 & 16,935 \\
 & 0.90 & 95,947 & 115,132 & 115,136 & 191,661 & 191,893 \\
 & 0.95 & 273,089 & 327,581 & 327,707 & 545,908 & 546,178 \\
\midrule
COCO + VisualNews images \(T\!\to\!I\) & 0.70 & 166 & 170 & 199 & 184 & 332 \\
 & 0.90 & 868 & 889 & 1,042 & 968 & 1,736 \\
 & 0.95 & 1,560 & 1,596 & 1,872 & 1,737 & 3,120 \\
\bottomrule
\end{tabular}

\end{table}

\section{Broad Comparison}
\label{app:broad}

\subsection{Full Frontiers and Image-to-Text Winners}
\label{app:full-broad}

\begin{figure}[H]
  \centering
  \includegraphics[width=0.95\textwidth]{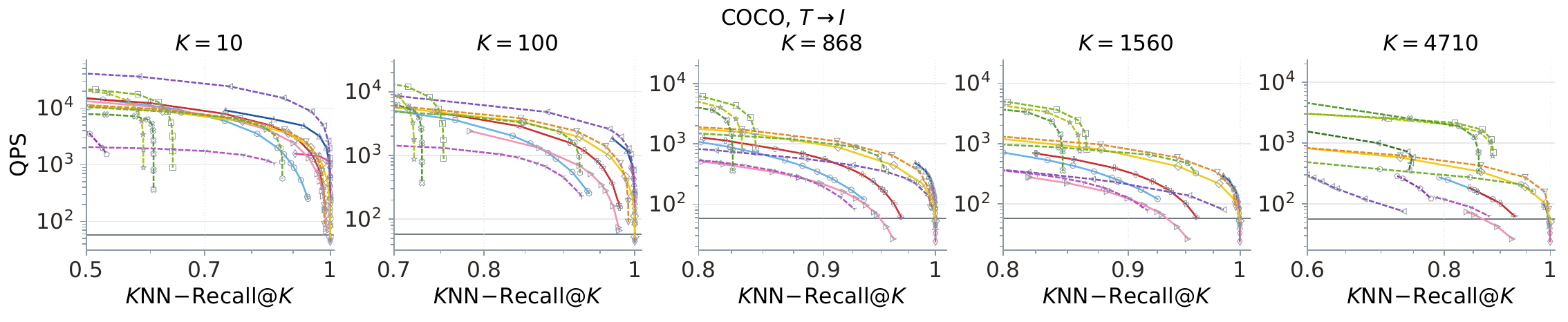}
  \includegraphics[width=0.95\textwidth]{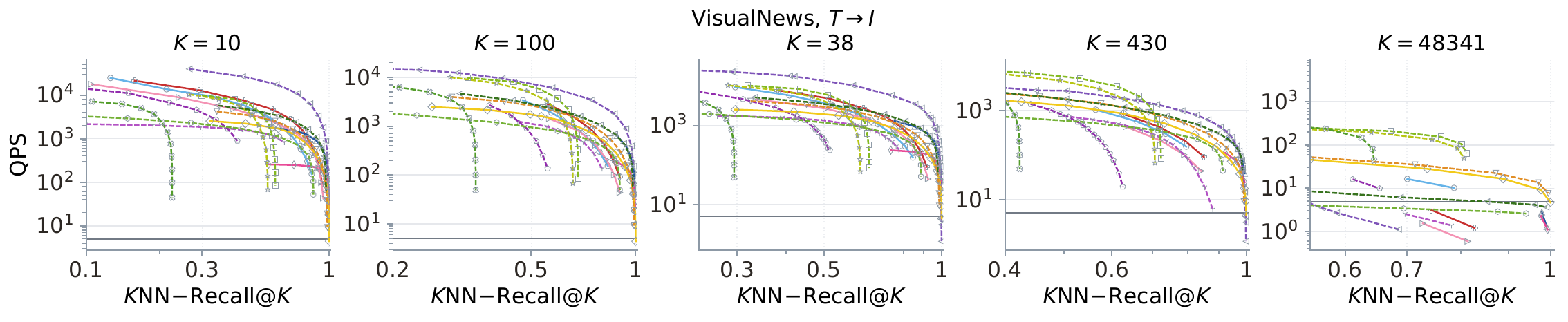}
  \includegraphics[width=0.95\textwidth]{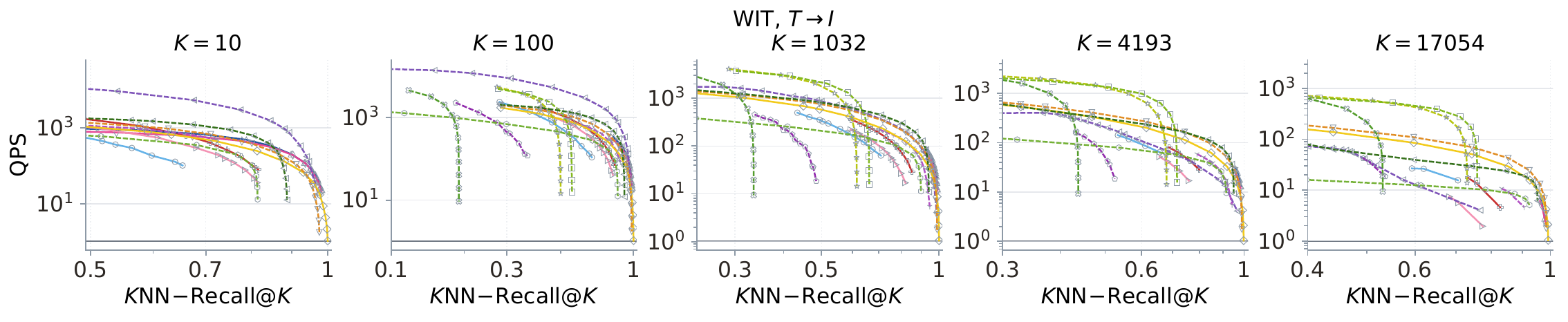}
  \includegraphics[width=0.95\textwidth]{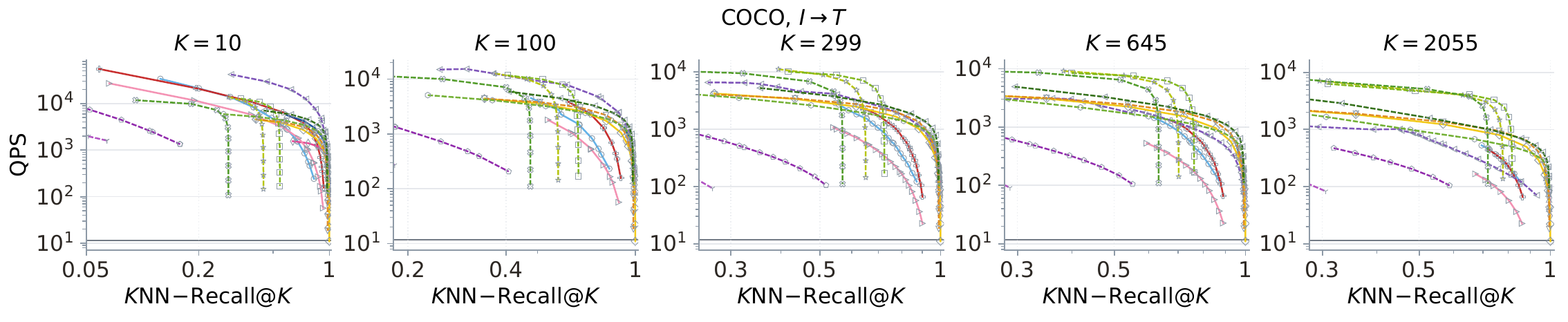}
  \includegraphics[width=0.95\textwidth]{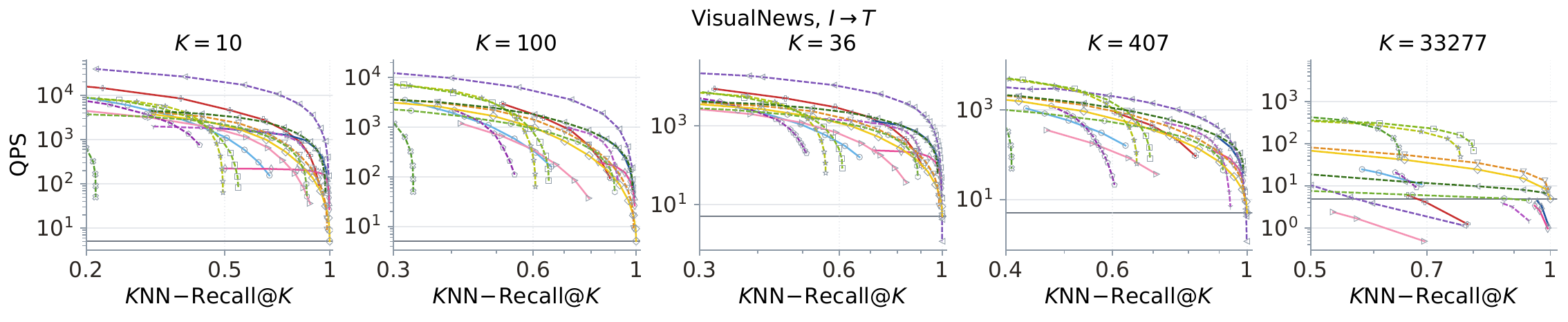}
  \includegraphics[width=0.95\textwidth]{figure/frontier_legend.pdf}
  \caption{\(K\)NN-Recall@\(K\)--QPS frontiers across all datasets and retrieval
  directions, at conventional depths \(K=10,100\) and workload-calibrated
  depths. WIT has no \(I\!\to\!T\) workload.}
  \label{fig:app-full-knn}
\end{figure}
 
\begin{figure}[H]
  \centering
  \includegraphics[width=0.95\textwidth]{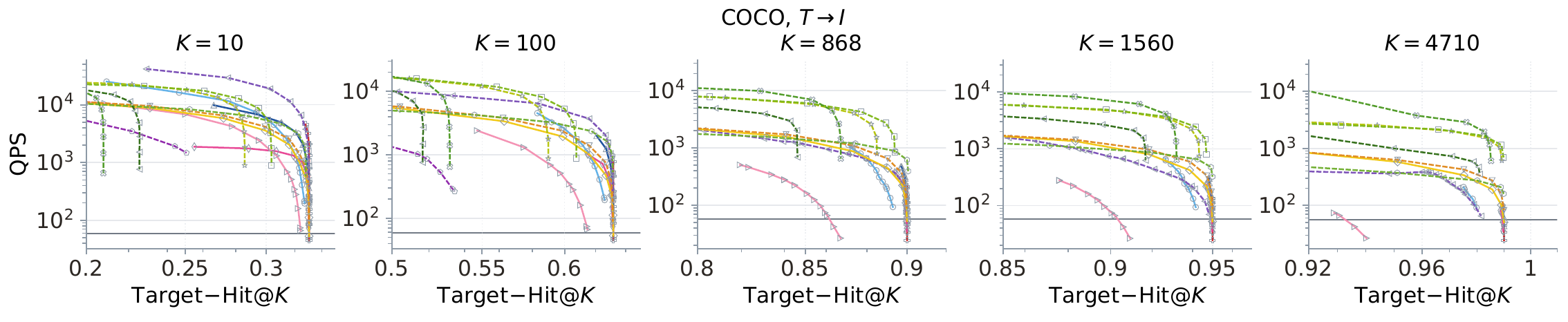}
  \includegraphics[width=0.95\textwidth]{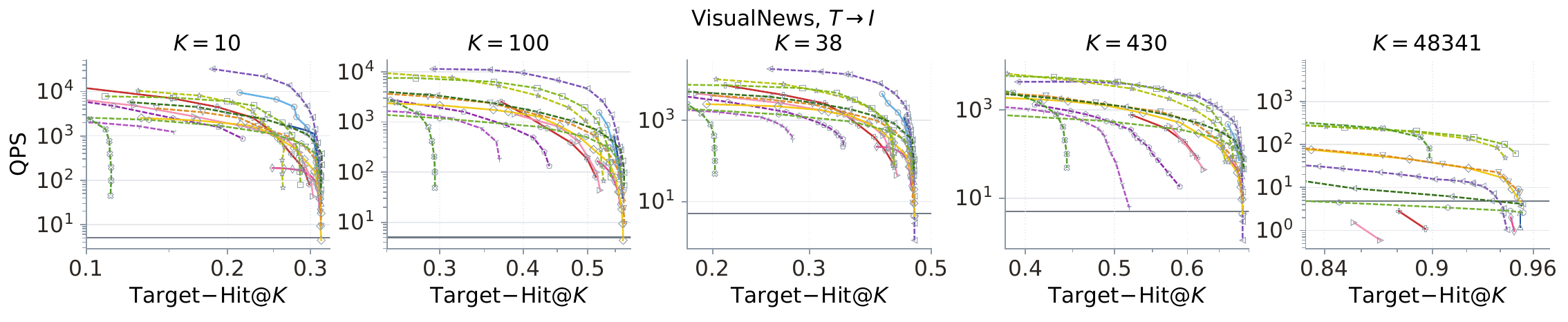}
  \includegraphics[width=0.95\textwidth]{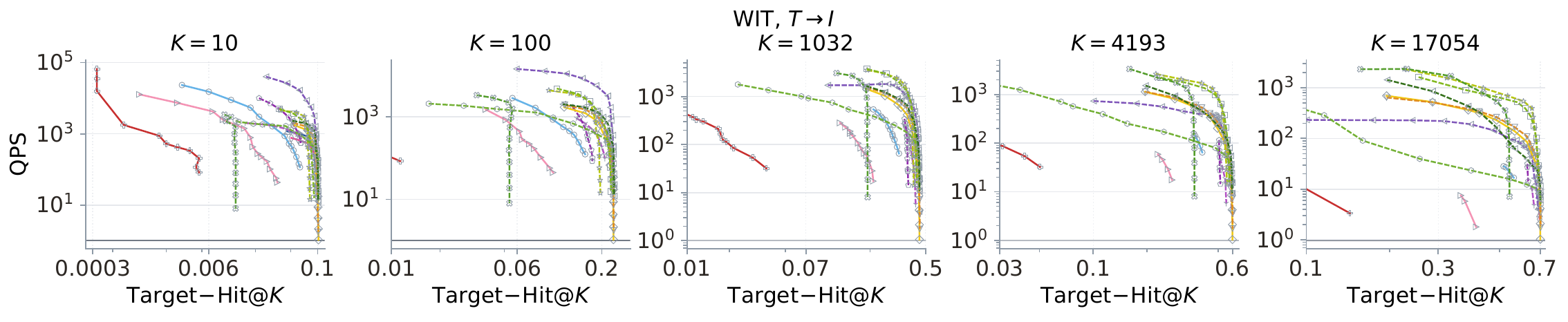}
  \includegraphics[width=0.95\textwidth]{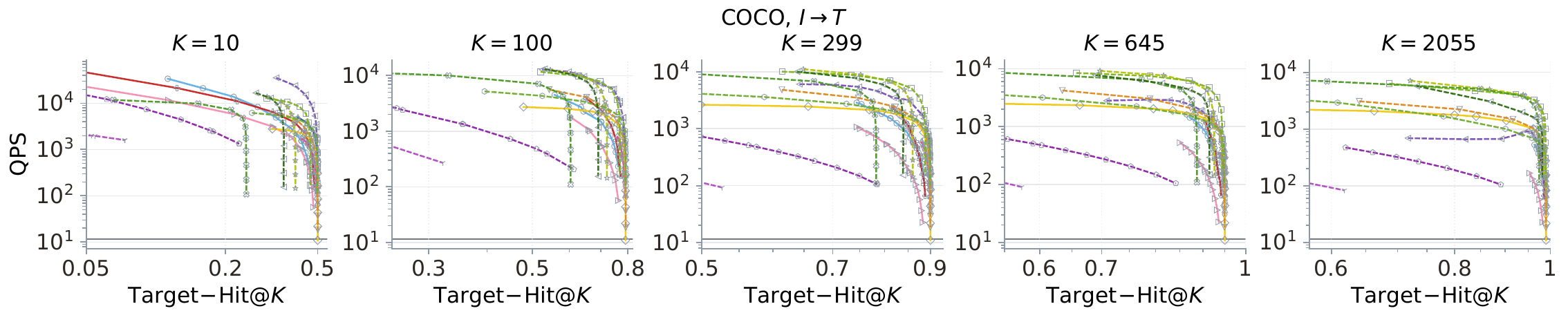}
  \includegraphics[width=0.95\textwidth]{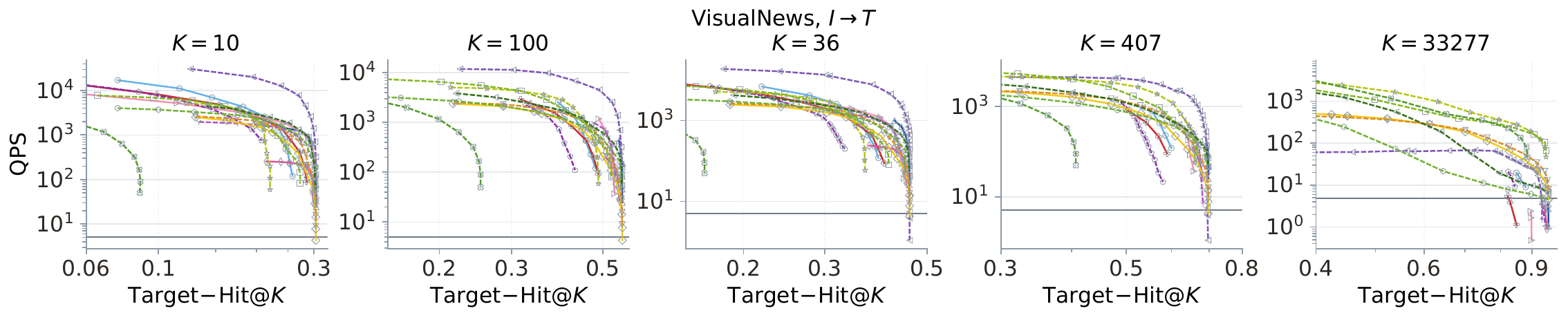}
  \includegraphics[width=0.95\textwidth]{figure/frontier_legend.pdf}
  \caption{Target-Hit@\(K\)--QPS frontiers across all datasets and retrieval
  directions, at conventional depths \(K=10,100\) and workload-calibrated
  depths.}
  \label{fig:app-full-hit}
\end{figure}

\begin{table}[H]
\centering
\footnotesize
\caption{\(I\!\to\!T\) fastest feasible method at each retrieval depth under
metric-specific accuracy targets, complementing Table~\ref{tab:winners-by-k}. The
targets are \(K\)NN-Recall@\(K\) \(\ge 0.90\) and Target-Hit@\(K\) \(\ge 90\%\) of
the exact top-\(K\) Target-Hit@\(K\). Each cell reports a method name, not a
universal family winner.}
\label{tab:winners-by-k-i2t}
\vspace{-1em}
\begin{tabular}{llcccc}
\toprule
\textbf{Dataset} & \textbf{Metric} &
\(K=10\) &
\(K=100\) &
\(\text{moderate }\mathcal{K}_{\mathrm{eval}}\setminus \{10,100\}\) &
\(\text{deep }\mathcal{K}_{\mathrm{eval}}\setminus \{10,100\}\) \\
\midrule
COCO & \(K\)NN-Recall@\(K\) & SymphonyQG & SymphonyQG & IVF+Ext-RaBitQ & IVF+Ext-RaBitQ \\
COCO & Target-Hit@\(K\) & SymphonyQG & SymphonyQG, ScaNN & ScaNN, IVF+PQFastScan & ScaNN, IVF+PQFastScan \\
\midrule
VisualNews & \(K\)NN-Recall@\(K\) & SymphonyQG & SymphonyQG & SymphonyQG & IVF+SQ \\
VisualNews & Target-Hit@\(K\) & SymphonyQG & SymphonyQG & SymphonyQG & IVF+PQFastScan \\
\bottomrule
\end{tabular}

\end{table}

\subsection{Distance Computations}
\label{app:distance-computations}

\paragraph{Counting convention.}
For each query, we count distance computations between the query and database objects during search.
Routing-score evaluations, such as query--centroid computations, are excluded.
Repeated computations for the same database object are counted each time they are performed.
When compressed scoring is followed by full-precision rescoring, both computations are counted.
Each plotted value is the mean count over the evaluated query set. These counts describe measured search effort; they do not normalize the cost of different scoring representations or memory-access patterns.

\begin{figure}[H]
  \centering
  \includegraphics[width=\textwidth]{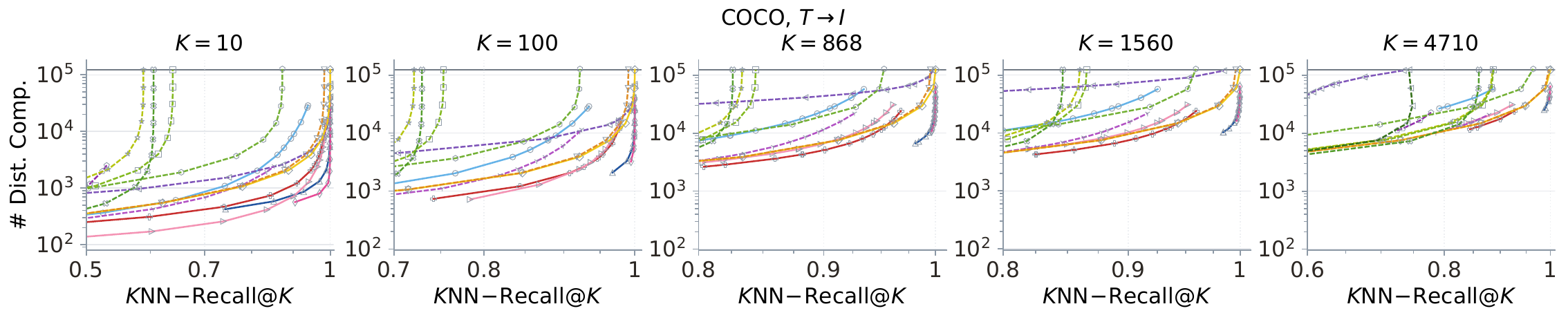}\par
  \includegraphics[width=\textwidth]{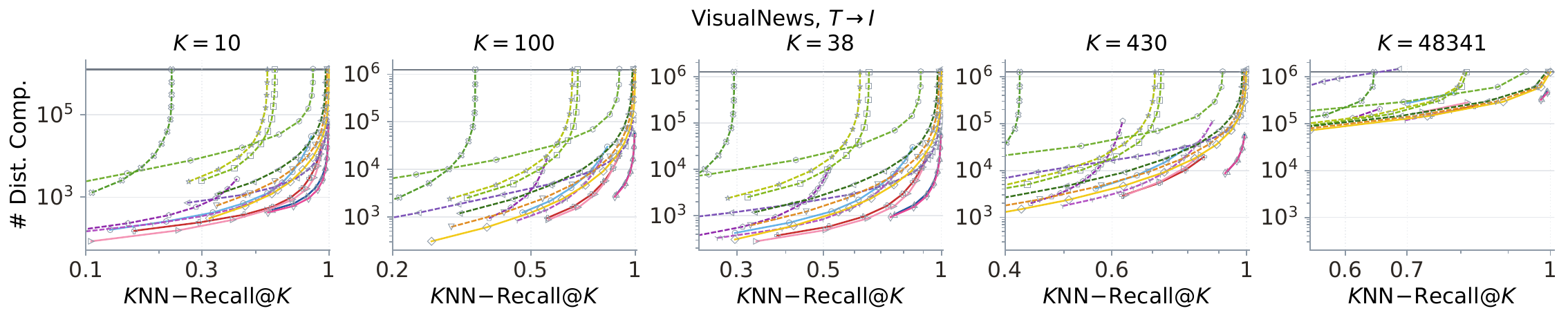}\par
  \includegraphics[width=\textwidth]{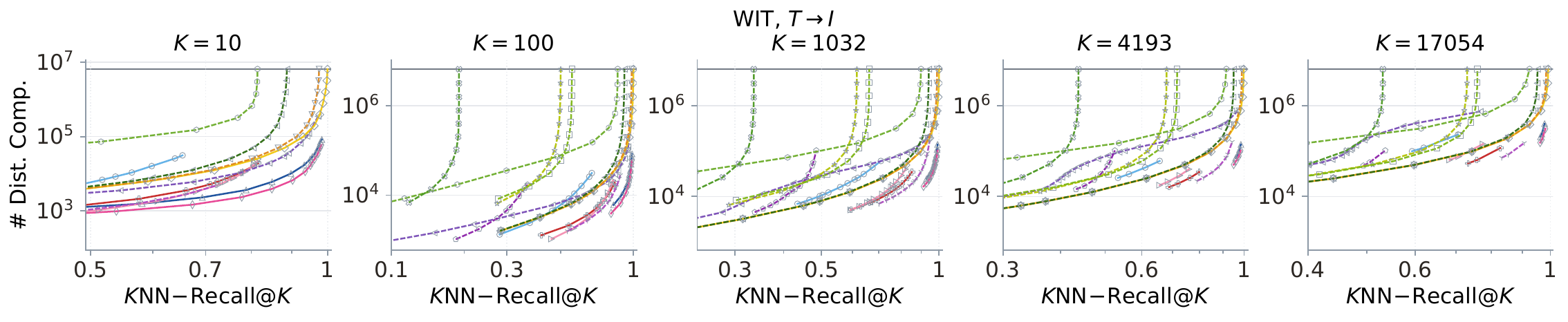}\par
  \includegraphics[width=\textwidth]{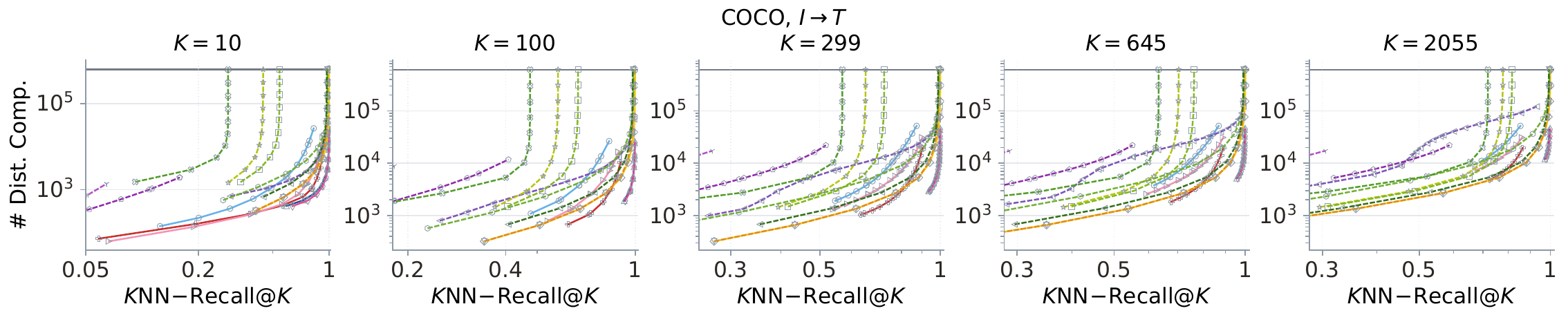}\par
  \includegraphics[width=\textwidth]{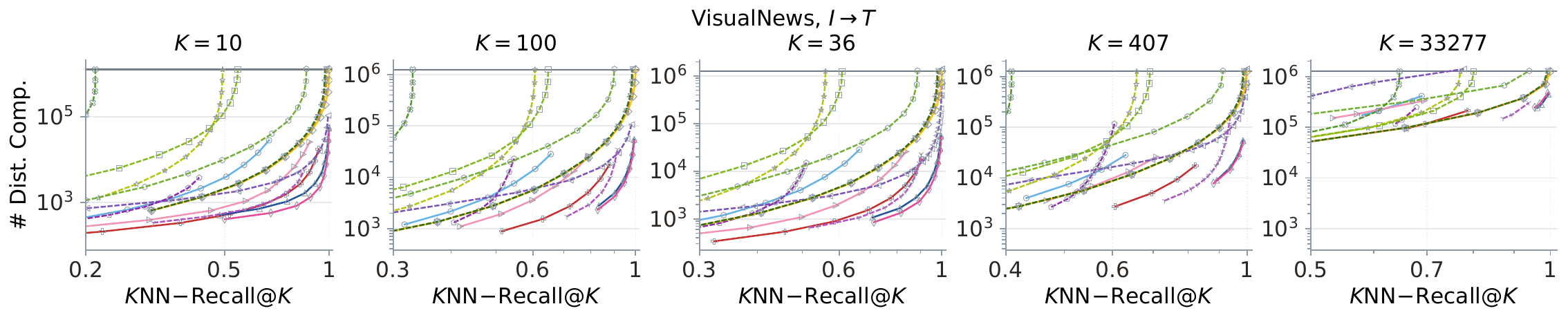}\par
  \includegraphics[width=\textwidth]{figure/frontier_legend.pdf}
  \caption{Average distance computations per query versus \(K\)NN-Recall@\(K\) across five workloads at conventional and workload-calibrated depths, for the index configurations and rows of Figure~\ref{fig:app-full-knn}. The cost per computation depends on the scoring representation and the routing structure, so equal counts need not imply equal execution time.}
  \label{fig:app-num-dist-knn}
\end{figure}

\begin{figure}[H]
  \centering
  \includegraphics[width=\textwidth]{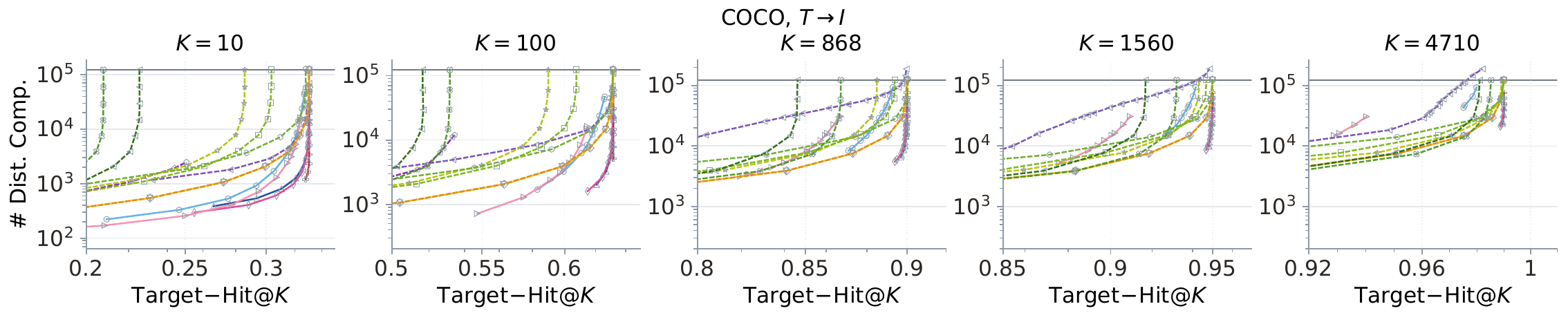}\par
  \includegraphics[width=\textwidth]{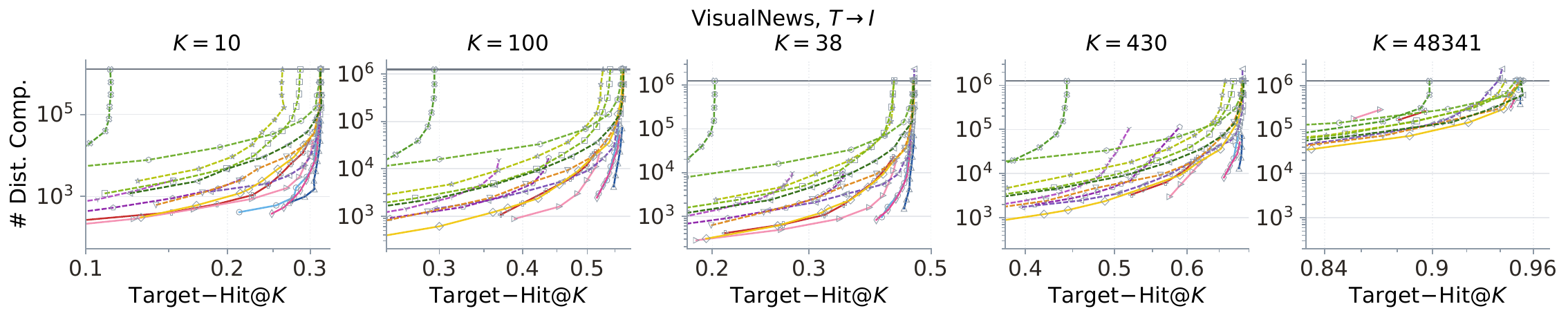}\par
  \includegraphics[width=\textwidth]{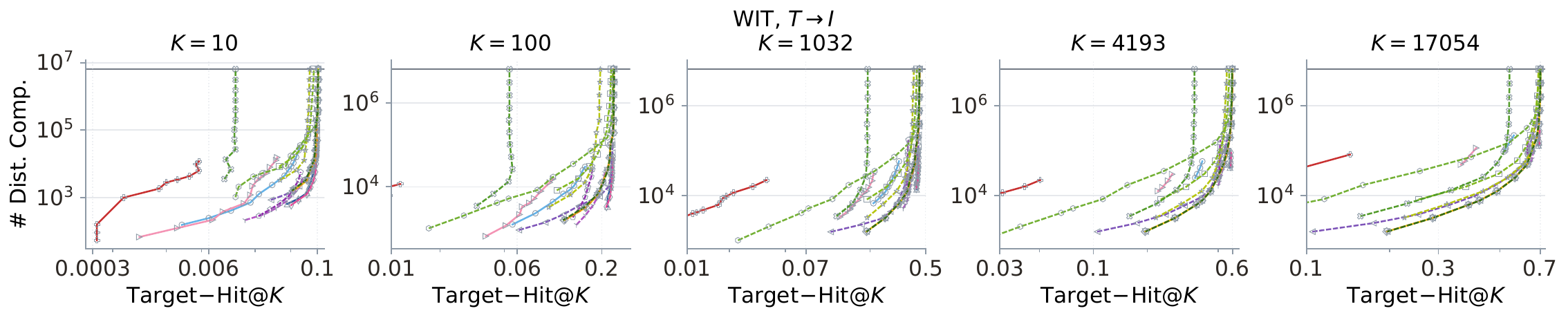}\par
  \includegraphics[width=\textwidth]{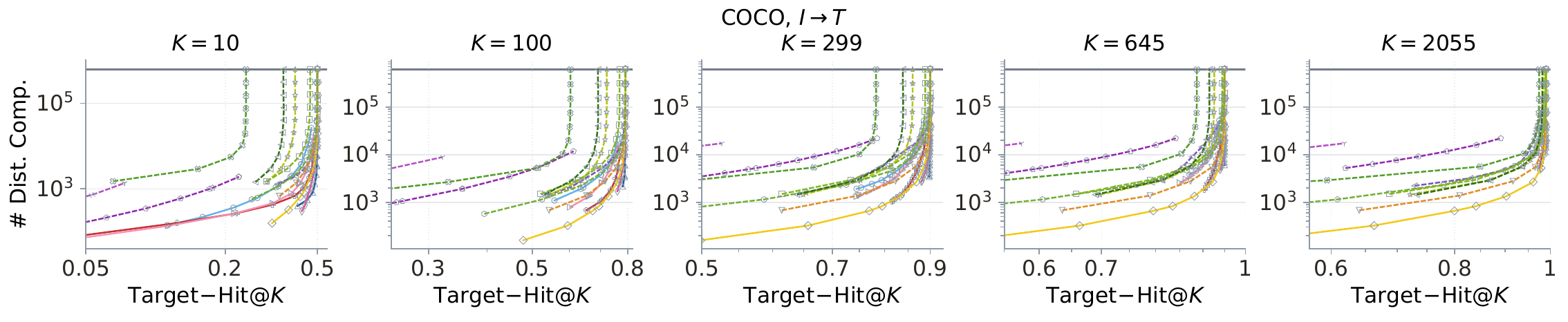}\par
  \includegraphics[width=\textwidth]{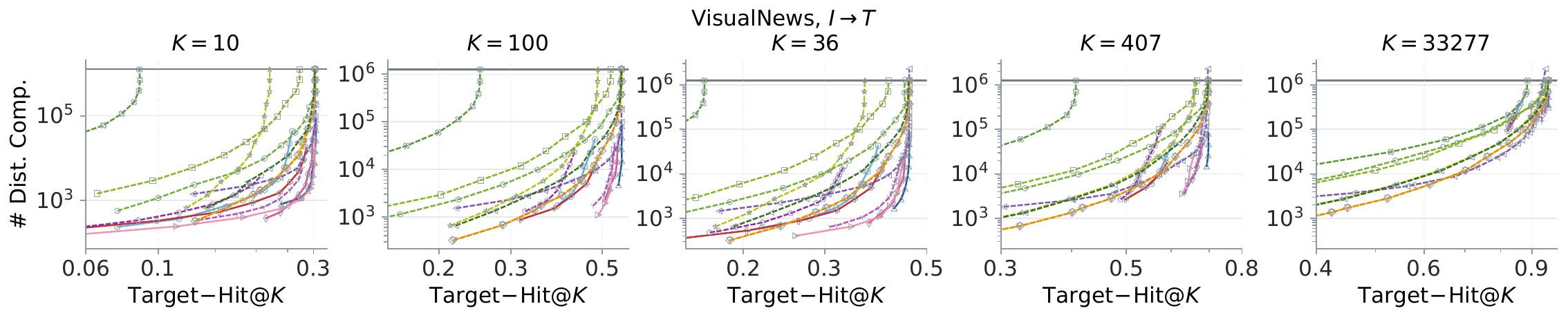}\par
  \includegraphics[width=\textwidth]{figure/frontier_legend.pdf}
  \caption{Average distance computations per query versus Target-Hit@\(K\) across five workloads at conventional and workload-calibrated depths, for the index configurations and rows of Figure~\ref{fig:app-full-hit}.}
  \label{fig:app-num-dist-hit}
\end{figure}

\subsection{Sensitivity to Accuracy Thresholds}
\label{app:threshold-sensitivity}

Tables~\ref{tab:threshold_sensitivity_knn} and~\ref{tab:threshold_sensitivity_targethit} repeat the winner selection of Tables~\ref{tab:winners-by-k} and~\ref{tab:winners-by-k-i2t} at \(\tau \in \{0.80,0.85,0.90,0.95\}\) for both retrieval directions. The fastest method changes in some cells, especially when two methods are close on the recall--QPS frontier or at \(\tau=0.80\) and \(\tau=0.95\), but the main pattern remains stable across thresholds and retrieval directions: SymphonyQG is consistently strong at conventional small depths, while workload-calibrated depths often shift the fastest feasible method toward partition/cluster-routing methods with compact scoring, such as IVF+SQ, IVF+PQFastScan, IVF+Ext-RaBitQ, ScaNN, and LoRANN.

\begin{table}[H]
\centering
\scriptsize
\setlength{\tabcolsep}{3.2pt}
\renewcommand{\arraystretch}{1.05}
\caption{Threshold sensitivity of the fastest feasible method under \(K\mathrm{NN\mbox{-}Recall@}K\). The threshold \(\tau\) denotes the required index-level recall. Each cell reports the fastest method satisfying the corresponding target.}
\label{tab:threshold_sensitivity_knn}
\vspace{-1em}
\begin{tabular}{lllcccc}
\toprule
\textbf{Dataset} & \textbf{Direction} & \(\boldsymbol{K}\) &
\(\boldsymbol{\tau=0.80}\) &
\(\boldsymbol{\tau=0.85}\) &
\(\boldsymbol{\tau=0.90}\) &
\(\boldsymbol{\tau=0.95}\) \\
\midrule
COCO & \(T\to I\) & 10 & SymphonyQG & SymphonyQG & SymphonyQG & SymphonyQG \\
COCO & \(T\to I\) & 100 & SymphonyQG & SymphonyQG & SymphonyQG & SymphonyQG \\
COCO & \(T\to I\) & 868 & ScaNN & IVF+SQ & IVF+SQ & IVF+SQ \\
COCO & \(T\to I\) & 1,560 & ScaNN & ScaNN & IVF+SQ & IVF+SQ \\
COCO & \(T\to I\) & 4,710 & ScaNN & ScaNN & IVF+SQ & IVF+SQ \\
\cmidrule(lr){2-7}
COCO & \(I\to T\) & 10 & SymphonyQG & SymphonyQG & SymphonyQG & SymphonyQG \\
COCO & \(I\to T\) & 100 & SymphonyQG & SymphonyQG & SymphonyQG & IVF+Ext-RaBitQ \\
COCO & \(I\to T\) & 299 & IVF+Ext-RaBitQ & IVF+Ext-RaBitQ & IVF+Ext-RaBitQ & IVF+Ext-RaBitQ \\
COCO & \(I\to T\) & 645 & IVF+Ext-RaBitQ & IVF+Ext-RaBitQ & IVF+Ext-RaBitQ & IVF+Ext-RaBitQ \\
COCO & \(I\to T\) & 2,055 & ScaNN & IVF+Ext-RaBitQ & IVF+Ext-RaBitQ & IVF+Ext-RaBitQ \\
\midrule
VisualNews & \(T\to I\) & 10 & SymphonyQG & SymphonyQG & SymphonyQG & SymphonyQG \\
VisualNews & \(T\to I\) & 38 & SymphonyQG & SymphonyQG & SymphonyQG & SymphonyQG \\
VisualNews & \(T\to I\) & 100 & SymphonyQG & SymphonyQG & SymphonyQG & SymphonyQG \\
VisualNews & \(T\to I\) & 430 & SymphonyQG & SymphonyQG & SymphonyQG & SymphonyQG \\
VisualNews & \(T\to I\) & 48,341 & ScaNN & IVF+SQ & IVF+SQ & IVF+SQ \\
\cmidrule(lr){2-7}
VisualNews &  \(I\to T\) & 10 & SymphonyQG & SymphonyQG & SymphonyQG & SymphonyQG \\
VisualNews &  \(I\to T\) & 36 & SymphonyQG & SymphonyQG & SymphonyQG & SymphonyQG \\
VisualNews &  \(I\to T\) & 100 & SymphonyQG & SymphonyQG & SymphonyQG & SymphonyQG \\
VisualNews &  \(I\to T\) & 407 & SymphonyQG & SymphonyQG & SymphonyQG & IVF+Ext-RaBitQ \\
VisualNews &  \(I\to T\) & 33,277 & ScaNN & IVF+SQ & IVF+SQ & IVF+SQ \\
\midrule
WIT & \(T\to I\) & 10 & SymphonyQG & SymphonyQG & SymphonyQG & SymphonyQG \\
WIT & \(T\to I\) & 100 & SymphonyQG & SymphonyQG & SymphonyQG & SymphonyQG \\
WIT & \(T\to I\) & 1,032 & IVF+Ext-RaBitQ & IVF+Ext-RaBitQ & IVF+Ext-RaBitQ & Vamana \\
WIT & \(T\to I\) & 4,193 & IVF+Ext-RaBitQ & IVF+Ext-RaBitQ & IVF+Ext-RaBitQ & IVF+SQ \\
WIT & \(T\to I\) & 17,054 & IVF+SQ & IVF+SQ & IVF+SQ & IVF+SQ \\
\bottomrule
\end{tabular}

\end{table}

\begin{table}[H]
\centering
\scriptsize
\setlength{\tabcolsep}{3.2pt}
\renewcommand{\arraystretch}{1.05}
\caption{Threshold sensitivity of the fastest feasible method under \(\mathrm{Target\mbox{-}Hit@}K\). The threshold \(\tau\) denotes the required fraction of the exact top-\(K\) \(\mathrm{Target\mbox{-}Hit@}K\). Each cell reports the fastest method satisfying the corresponding target; when multiple methods are indistinguishable under the reported frontier resolution, they are listed together.}
\label{tab:threshold_sensitivity_targethit}
\vspace{-1em}
\begin{tabular}{lllcccc}
\toprule
\textbf{Dataset} & \textbf{Direction} & \(\boldsymbol{K}\) &
\(\boldsymbol{\tau=0.80}\) &
\(\boldsymbol{\tau=0.85}\) &
\(\boldsymbol{\tau=0.90}\) &
\(\boldsymbol{\tau=0.95}\) \\
\midrule
COCO & \(T\to I\) & 10 & SymphonyQG & SymphonyQG & SymphonyQG & SymphonyQG \\
COCO & \(T\to I\) & 100 & ScaNN, IVF+PQFastScan & IVF+PQFastScan, ScaNN & ScaNN & ScaNN \\
COCO & \(T\to I\) & 868 & LoRANN & LoRANN & LoRANN & LoRANN \\
COCO & \(T\to I\) & 1,560 & LoRANN & LoRANN & LoRANN & LoRANN \\
COCO & \(T\to I\) & 4,710 & LoRANN & LoRANN & LoRANN & LoRANN \\
\cmidrule(lr){2-7}
COCO & \(I\to T\) & 10 & SymphonyQG & SymphonyQG & SymphonyQG & SymphonyQG \\
COCO & \(I\to T\) & 100 & IVF+PQFastScan, SymphonyQG & ScaNN, SymphonyQG & SymphonyQG, ScaNN & SymphonyQG \\
COCO & \(I\to T\) & 299 & IVF+PQFastScan & ScaNN, IVF+PQFastScan & ScaNN, IVF+PQFastScan & ScaNN \\
COCO & \(I\to T\) & 645 & IVF+PQFastScan & IVF+PQFastScan & ScaNN, IVF+PQFastScan & ScaNN \\
COCO & \(I\to T\) & 2,055 & IVF+PQFastScan & LoRANN, IVF+PQFastScan & ScaNN, IVF+PQFastScan & IVF+PQFastScan, LoRANN \\
\midrule
VisualNews & \(T\to I\) & 10 & SymphonyQG & SymphonyQG & SymphonyQG & SymphonyQG \\
VisualNews & \(T\to I\) & 38 & SymphonyQG & SymphonyQG & SymphonyQG & SymphonyQG \\
VisualNews & \(T\to I\) & 100 & SymphonyQG & SymphonyQG & SymphonyQG & SymphonyQG \\
VisualNews & \(T\to I\) & 430 & ScaNN, SymphonyQG & SymphonyQG & SymphonyQG & SymphonyQG \\
VisualNews & \(T\to I\) & 48,341 & ScaNN & LoRANN & ScaNN & ScaNN \\
\cmidrule(lr){2-7}
VisualNews & \(I\to T\) & 10 & SymphonyQG & SymphonyQG & SymphonyQG & SymphonyQG \\
VisualNews & \(I\to T\) & 36 & SymphonyQG & SymphonyQG & SymphonyQG & SymphonyQG \\
VisualNews & \(I\to T\) & 100 & SymphonyQG & SymphonyQG & SymphonyQG & SymphonyQG \\
VisualNews & \(I\to T\) & 407 & SymphonyQG & SymphonyQG & SymphonyQG & SymphonyQG \\
VisualNews & \(I\to T\) & 33,277 & IVF+PQFastScan & IVF+PQFastScan & IVF+PQFastScan & ScaNN, IVF+PQFastScan \\
\midrule
WIT & \(T\to I\) & 10 & SymphonyQG & SymphonyQG & SymphonyQG & SymphonyQG \\
WIT & \(T\to I\) & 100 & SymphonyQG & SymphonyQG & SymphonyQG & SymphonyQG \\
WIT & \(T\to I\) & 1,032 & IVF+PQFastScan & SymphonyQG, IVF+PQFastScan & SymphonyQG & SymphonyQG \\
WIT & \(T\to I\) & 4,193 & IVF+PQFastScan & IVF+PQFastScan & ScaNN & IVF+Ext-RaBitQ \\
WIT & \(T\to I\) & 17,054 & IVF+PQFastScan & IVF+PQFastScan & IVF+PQFastScan & ScaNN, IVF+PQFastScan \\
\bottomrule
\end{tabular}

\vspace{-1em}
\end{table}

\subsection{Sensitivity to Multi-threaded Execution}
\label{app:multithread}

The single-threaded comparison does not show whether the method rankings change under concurrent queries. We therefore repeat all operating points behind Tables~\ref{tab:winners-by-k} and~\ref{tab:winners-by-k-i2t} with 1, 4, 8, 16, and 32 search threads for all 16 methods, including exact search (Flat).

\noindent\textbf{Protocol.}
We use inter-query parallelism: each query is processed end-to-end by a single thread, the query loop is parallelized with the same OpenMP directive in every driver, and library-internal threading is disabled. The per-query algorithm is therefore identical to the single-threaded study. For each (index, \(K\), search parameter) configuration we sweep \(T \in \{1, 4, 8, 16, 32\}\) over the full query set on the machine of Section~\ref{sec:exp-setting} (two sockets, 16 physical cores per socket). QPS at \(T\) threads is the number of queries divided by the wall-clock time of the whole parallel query loop. Speedups are relative to the \(T=1\) run of these drivers. Operating points are selected with the rule of Table~\ref{tab:winners-by-k} at each thread count.

\begin{figure}[H]
  \centering
    \includegraphics[width=0.8\linewidth]{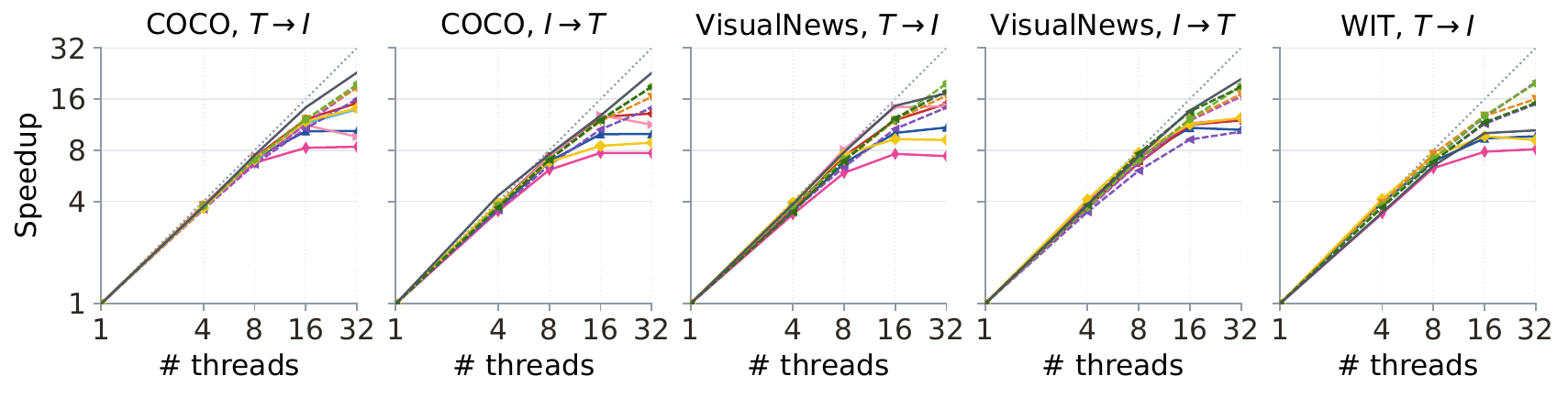}
    \includegraphics[width=0.8\linewidth]{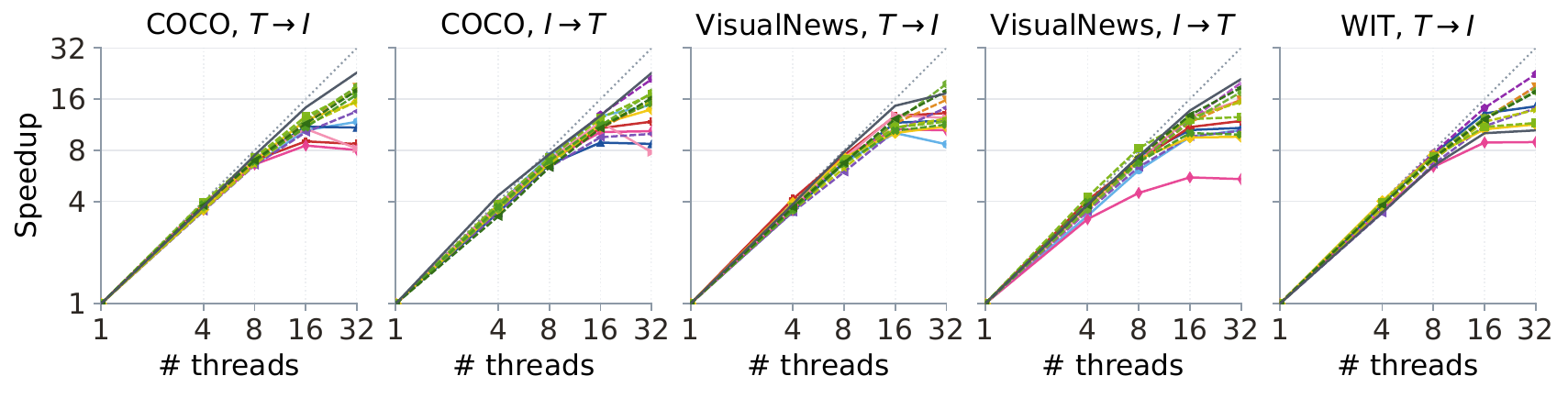}
    \includegraphics[width=0.8\linewidth]{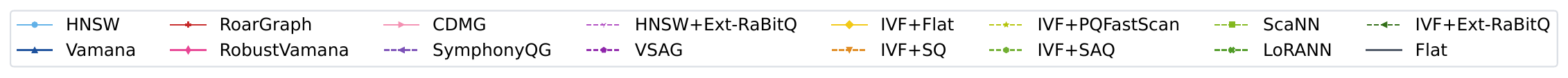}
  \caption{Speedup over one thread versus number of search threads at each index's fastest \(T=1\) configuration that meets the accuracy target (top: \(K\)NN-Recall@\(K \ge 0.90\); bottom: Target-Hit@\(K \ge 90\%\) of the exact-search reference), median over the \(K\) values of each workload. The dotted diagonal is linear speedup.}
  \Description{}
  \label{fig:app-multithread}
\end{figure}

\noindent\textbf{Results.}
Figure~\ref{fig:app-multithread} reports the speedup over one thread at the selected operating points, Tables~\ref{tab:app-multithread-winners-knn} and~\ref{tab:app-multithread-winners-hit} repeat the winner selection at every thread count, and Section~\ref{app:mt-frontiers} shows the complete recall--QPS frontiers at 4--32 threads.
\squishlist
\item \textit{Speedup by index.} Per-workload median speedups at 32 threads under \(K\)NN-Recall@\(K\) are 19--20\(\times\) for IVF+SAQ, 16--20\(\times\) for HNSW+Ext-RaBitQ, 16--19\(\times\) for IVF+SQ, 15--19\(\times\) for IVF+Ext-RaBitQ, 10--16\(\times\) for SymphonyQG, 7--15\(\times\) for the full-precision graph indexes (HNSW, Vamana, RobustVamana, RoarGraph, CDMG), and 9--14\(\times\) for IVF+Flat.
\item \textit{Most winners are preserved.} 45 of the 50 cells in Tables~\ref{tab:app-multithread-winners-knn} and~\ref{tab:app-multithread-winners-hit} keep the same fastest method at every thread count, and every workload-calibrated \(K\)NN-Recall cell is unchanged. The five changes are at the conventional depth \(K=100\) (COCO \(I\!\to\!T\), both objectives) or between methods within 5\% of each other at one thread (COCO \(I\!\to\!T\) at \(K=299\) and \(K=645\) under Target-Hit, and VisualNews \(T\!\to\!I\) at \(K=48{,}341\) under Target-Hit, where IVF+PQFastScan draws level with ScaNN at 32 threads). Every change stays within the partition family or moves from SymphonyQG to a partition method; no cell moves toward a graph index at any thread count.
\squishlistend

\begin{table}[H]
\centering
\scriptsize
\setlength{\tabcolsep}{3.2pt}
\renewcommand{\arraystretch}{1.05}
\caption{Fastest feasible method under \(K\)NN-Recall@\(K \ge 0.90\) at each number of search threads \(T\), using the selection rule of Table~\ref{tab:winners-by-k}. Rows whose winner changes with \(T\) are in bold.}
\label{tab:app-multithread-winners-knn}
\vspace{-1em}
\providecommand{\stackcell}[1]{\begin{tabular}[c]{@{}c@{}}#1\end{tabular}}
\begin{tabular}{lllccccc}
\toprule
\textbf{Dataset} & \textbf{Dir.} & \(\boldsymbol{K}\) & \(\boldsymbol{T=1}\) & \(\boldsymbol{T=4}\) & \(\boldsymbol{T=8}\) & \(\boldsymbol{T=16}\) & \(\boldsymbol{T=32}\) \\
\midrule
COCO & \(T\!\to\!I\) & 10 & SymphonyQG & SymphonyQG & SymphonyQG & SymphonyQG & SymphonyQG \\
COCO & \(T\!\to\!I\) & 100 & SymphonyQG & SymphonyQG & SymphonyQG & SymphonyQG & SymphonyQG \\
COCO & \(T\!\to\!I\) & 868 & IVF+SQ & IVF+SQ & IVF+SQ & IVF+SQ & IVF+SQ \\
COCO & \(T\!\to\!I\) & 1,560 & IVF+SQ & IVF+SQ & IVF+SQ & IVF+SQ & IVF+SQ \\
COCO & \(T\!\to\!I\) & 4,710 & IVF+SQ & IVF+SQ & IVF+SQ & IVF+SQ & IVF+SQ \\
\cmidrule(lr){2-8}
COCO & \(I\!\to\!T\) & 10 & SymphonyQG & SymphonyQG & SymphonyQG & SymphonyQG & SymphonyQG \\
COCO & \(I\!\to\!T\) & 100 & \textbf{SymphonyQG} & \textbf{IVF+Ext-RaBitQ} & \textbf{IVF+Ext-RaBitQ} & \textbf{IVF+Ext-RaBitQ} & \textbf{IVF+Ext-RaBitQ} \\
COCO & \(I\!\to\!T\) & 299 & IVF+Ext-RaBitQ & IVF+Ext-RaBitQ & IVF+Ext-RaBitQ & IVF+Ext-RaBitQ & IVF+Ext-RaBitQ \\
COCO & \(I\!\to\!T\) & 645 & IVF+Ext-RaBitQ & IVF+Ext-RaBitQ & IVF+Ext-RaBitQ & IVF+Ext-RaBitQ & IVF+Ext-RaBitQ \\
COCO & \(I\!\to\!T\) & 2,055 & IVF+Ext-RaBitQ & IVF+Ext-RaBitQ & IVF+Ext-RaBitQ & IVF+Ext-RaBitQ & IVF+Ext-RaBitQ \\
\midrule
VisualNews & \(T\!\to\!I\) & 10 & SymphonyQG & SymphonyQG & SymphonyQG & SymphonyQG & SymphonyQG \\
VisualNews & \(T\!\to\!I\) & 38 & SymphonyQG & SymphonyQG & SymphonyQG & SymphonyQG & SymphonyQG \\
VisualNews & \(T\!\to\!I\) & 100 & SymphonyQG & SymphonyQG & SymphonyQG & SymphonyQG & SymphonyQG \\
VisualNews & \(T\!\to\!I\) & 430 & SymphonyQG & SymphonyQG & SymphonyQG & SymphonyQG & SymphonyQG \\
VisualNews & \(T\!\to\!I\) & 48,341 & IVF+SQ & IVF+SQ & IVF+SQ & IVF+SQ & IVF+SQ \\
\cmidrule(lr){2-8}
VisualNews & \(I\!\to\!T\) & 10 & SymphonyQG & SymphonyQG & SymphonyQG & SymphonyQG & SymphonyQG \\
VisualNews & \(I\!\to\!T\) & 36 & SymphonyQG & SymphonyQG & SymphonyQG & SymphonyQG & SymphonyQG \\
VisualNews & \(I\!\to\!T\) & 100 & SymphonyQG & SymphonyQG & SymphonyQG & SymphonyQG & SymphonyQG \\
VisualNews & \(I\!\to\!T\) & 407 & SymphonyQG & SymphonyQG & SymphonyQG & SymphonyQG & SymphonyQG \\
VisualNews & \(I\!\to\!T\) & 33,277 & IVF+SQ & IVF+SQ & IVF+SQ & IVF+SQ & IVF+SQ \\
\midrule
WIT & \(T\!\to\!I\) & 10 & SymphonyQG & SymphonyQG & SymphonyQG & SymphonyQG & SymphonyQG \\
WIT & \(T\!\to\!I\) & 100 & SymphonyQG & SymphonyQG & SymphonyQG & SymphonyQG & SymphonyQG \\
WIT & \(T\!\to\!I\) & 1,032 & IVF+Ext-RaBitQ & IVF+Ext-RaBitQ & IVF+Ext-RaBitQ & IVF+Ext-RaBitQ & IVF+Ext-RaBitQ \\
WIT & \(T\!\to\!I\) & 4,193 & IVF+Ext-RaBitQ & IVF+Ext-RaBitQ & IVF+Ext-RaBitQ & IVF+Ext-RaBitQ & IVF+Ext-RaBitQ \\
WIT & \(T\!\to\!I\) & 17,054 & IVF+SQ & IVF+SQ & IVF+SQ & IVF+SQ & IVF+SQ \\
\bottomrule
\end{tabular}

\end{table}

\begin{table}[H]
\centering
\scriptsize
\setlength{\tabcolsep}{3.2pt}
\renewcommand{\arraystretch}{1.05}
\caption{Fastest feasible method under Target-Hit@\(K \ge 90\%\) of the exact-search reference at each number of search threads \(T\), using the selection rule of Table~\ref{tab:winners-by-k}. Rows whose winner changes with \(T\) are in bold.}
\label{tab:app-multithread-winners-hit}
\vspace{-1em}
\providecommand{\stackcell}[1]{\begin{tabular}[c]{@{}c@{}}#1\end{tabular}}
\begin{tabular}{lllccccc}
\toprule
\textbf{Dataset} & \textbf{Dir.} & \(\boldsymbol{K}\) & \(\boldsymbol{T=1}\) & \(\boldsymbol{T=4}\) & \(\boldsymbol{T=8}\) & \(\boldsymbol{T=16}\) & \(\boldsymbol{T=32}\) \\
\midrule
COCO & \(T\!\to\!I\) & 10 & SymphonyQG & SymphonyQG & SymphonyQG & SymphonyQG & SymphonyQG \\
COCO & \(T\!\to\!I\) & 100 & ScaNN & ScaNN & ScaNN & ScaNN & ScaNN \\
COCO & \(T\!\to\!I\) & 868 & LoRANN & LoRANN & LoRANN & LoRANN & LoRANN \\
COCO & \(T\!\to\!I\) & 1,560 & LoRANN & LoRANN & LoRANN & LoRANN & LoRANN \\
COCO & \(T\!\to\!I\) & 4,710 & LoRANN & LoRANN & LoRANN & LoRANN & LoRANN \\
\cmidrule(lr){2-8}
COCO & \(I\!\to\!T\) & 10 & SymphonyQG & SymphonyQG & SymphonyQG & SymphonyQG & SymphonyQG \\
COCO & \(I\!\to\!T\) & 100 & \textbf{\stackcell{SymphonyQG,\\ScaNN}} & \textbf{ScaNN} & \textbf{ScaNN} & \textbf{ScaNN} & \textbf{ScaNN} \\
COCO & \(I\!\to\!T\) & 299 & \textbf{\stackcell{ScaNN,\\IVF+PQFastScan}} & \textbf{ScaNN} & \textbf{ScaNN} & \textbf{ScaNN} & \textbf{ScaNN} \\
COCO & \(I\!\to\!T\) & 645 & \textbf{\stackcell{ScaNN,\\IVF+PQFastScan}} & \textbf{ScaNN} & \textbf{ScaNN} & \textbf{ScaNN} & \textbf{ScaNN} \\
COCO & \(I\!\to\!T\) & 2,055 & \stackcell{ScaNN,\\IVF+PQFastScan} & \stackcell{ScaNN,\\IVF+PQFastScan} & \stackcell{ScaNN,\\IVF+PQFastScan} & \stackcell{ScaNN,\\IVF+PQFastScan} & \stackcell{ScaNN,\\IVF+PQFastScan} \\
\midrule
VisualNews & \(T\!\to\!I\) & 10 & SymphonyQG & SymphonyQG & SymphonyQG & SymphonyQG & SymphonyQG \\
VisualNews & \(T\!\to\!I\) & 38 & SymphonyQG & SymphonyQG & SymphonyQG & SymphonyQG & SymphonyQG \\
VisualNews & \(T\!\to\!I\) & 100 & SymphonyQG & SymphonyQG & SymphonyQG & SymphonyQG & SymphonyQG \\
VisualNews & \(T\!\to\!I\) & 430 & SymphonyQG & SymphonyQG & SymphonyQG & SymphonyQG & SymphonyQG \\
VisualNews & \(T\!\to\!I\) & 48,341 & \textbf{ScaNN} & \textbf{ScaNN} & \textbf{ScaNN} & \textbf{ScaNN} & \textbf{\stackcell{ScaNN,\\IVF+PQFastScan}} \\
\cmidrule(lr){2-8}
VisualNews & \(I\!\to\!T\) & 10 & SymphonyQG & SymphonyQG & SymphonyQG & SymphonyQG & SymphonyQG \\
VisualNews & \(I\!\to\!T\) & 36 & SymphonyQG & SymphonyQG & SymphonyQG & SymphonyQG & SymphonyQG \\
VisualNews & \(I\!\to\!T\) & 100 & SymphonyQG & SymphonyQG & SymphonyQG & SymphonyQG & SymphonyQG \\
VisualNews & \(I\!\to\!T\) & 407 & SymphonyQG & SymphonyQG & SymphonyQG & SymphonyQG & SymphonyQG \\
VisualNews & \(I\!\to\!T\) & 33,277 & IVF+PQFastScan & IVF+PQFastScan & IVF+PQFastScan & IVF+PQFastScan & IVF+PQFastScan \\
\midrule
WIT & \(T\!\to\!I\) & 10 & SymphonyQG & SymphonyQG & SymphonyQG & SymphonyQG & SymphonyQG \\
WIT & \(T\!\to\!I\) & 100 & SymphonyQG & SymphonyQG & SymphonyQG & SymphonyQG & SymphonyQG \\
WIT & \(T\!\to\!I\) & 1,032 & SymphonyQG & SymphonyQG & SymphonyQG & SymphonyQG & SymphonyQG \\
WIT & \(T\!\to\!I\) & 4,193 & ScaNN & ScaNN & ScaNN & ScaNN & ScaNN \\
WIT & \(T\!\to\!I\) & 17,054 & IVF+PQFastScan & IVF+PQFastScan & IVF+PQFastScan & IVF+PQFastScan & IVF+PQFastScan \\
\bottomrule
\end{tabular}

\end{table}

\section{Mechanism and OOD Analysis}
\label{app:mechanism}

\subsection{Image-to-Text Latency Breakdown}
\label{app:latency-breakdown-i2t}

\begin{figure}[H]
\centering
\begin{subfigure}[t]{\linewidth}
    \centering
    \includegraphics[width=0.5\linewidth]{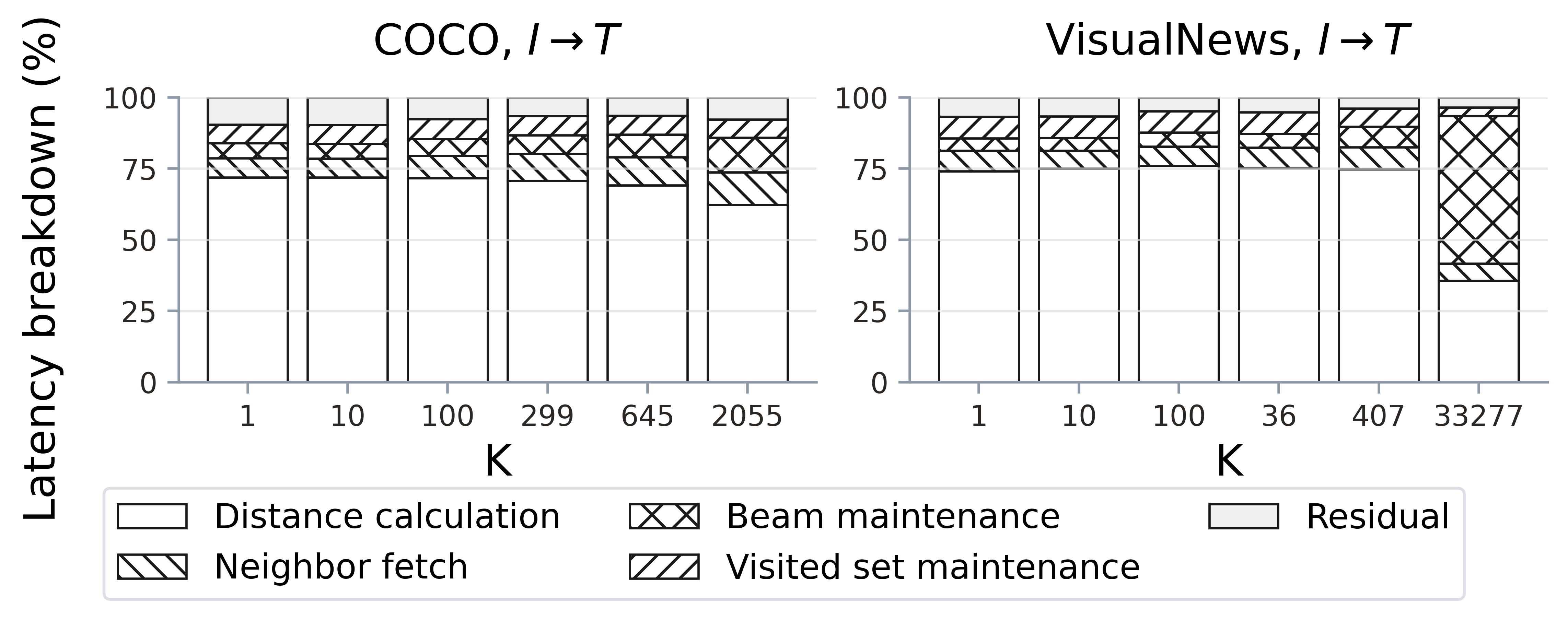}
    \caption{Vamana latency breakdown.}
    \Description{}
    \label{fig:app-latency-breakdown-vamana-i2t}
\end{subfigure}
\begin{subfigure}[t]{\linewidth}
    \centering
    \includegraphics[width=0.7\linewidth]{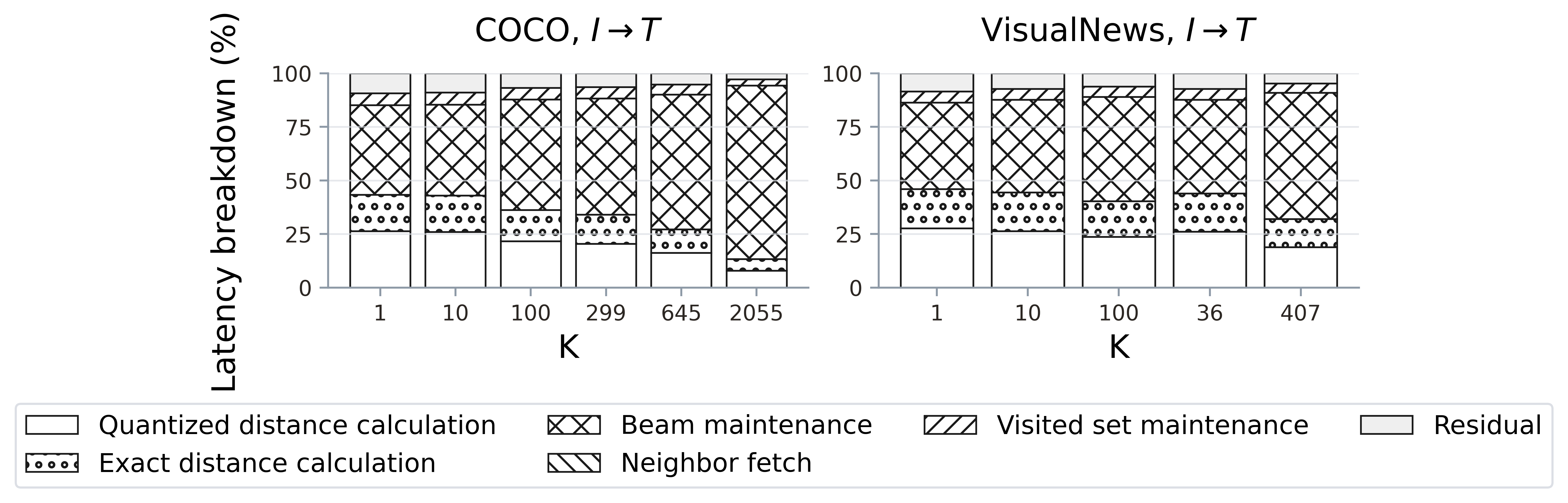}
    \caption{SymphonyQG latency breakdown.}
    \Description{}
    \label{fig:app-latency-breakdown-symphonyqg-i2t}
\end{subfigure}
\begin{subfigure}[t]{\linewidth}
    \centering
    \includegraphics[width=0.5\linewidth]{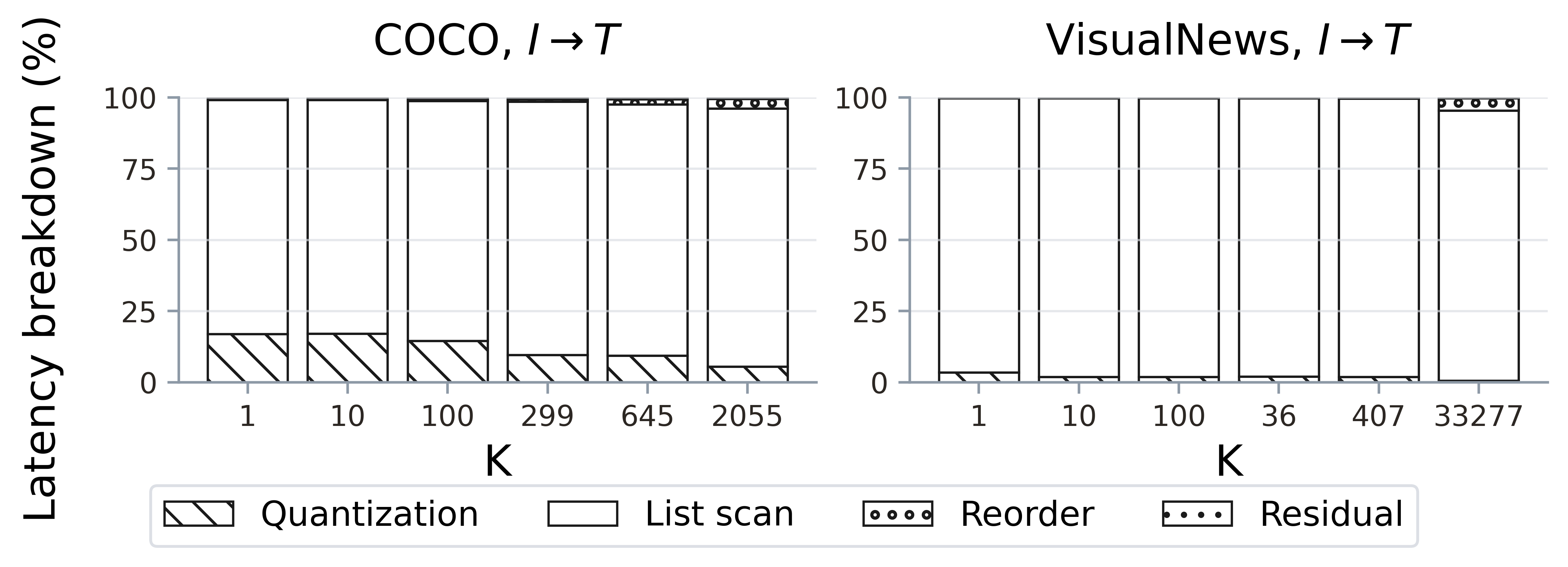}
    \caption{IVF+Flat latency breakdown.}
    \Description{}
    \label{fig:app-latency-breakdown-ivf-i2t}
\end{subfigure}
\caption{Latency breakdown on the \(I\!\to\!T\) direction for COCO and VisualNews, as in Figure~\ref{fig:latency_breakdown_comparison}. WIT has no \(I\!\to\!T\) workload.}
\label{fig:app-latency-breakdown-i2t}
\end{figure}

\subsection{Frontier--Result Decoupling Across Workloads}
\label{sec:appendix_decoupling}

\begin{figure}[H]
  \centering
    \includegraphics[width=\linewidth]{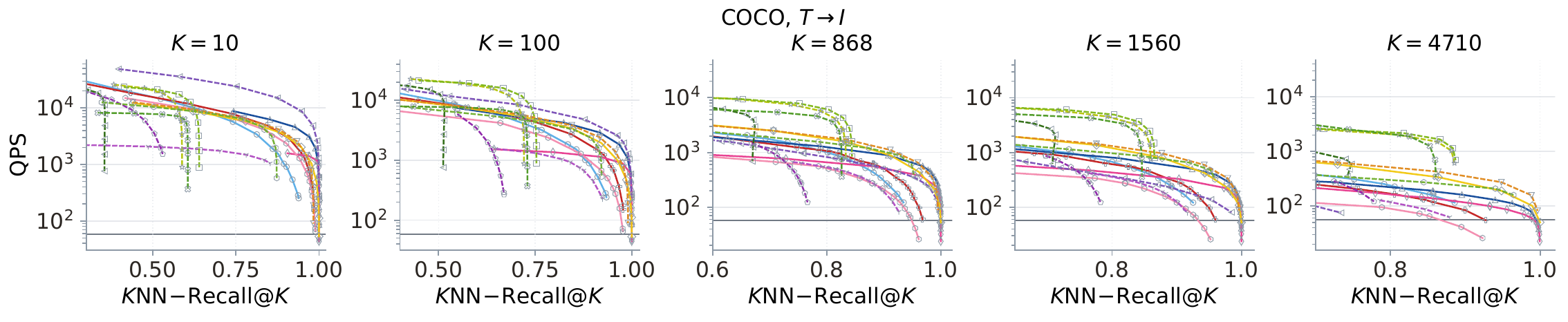}
    \includegraphics[width=\linewidth]{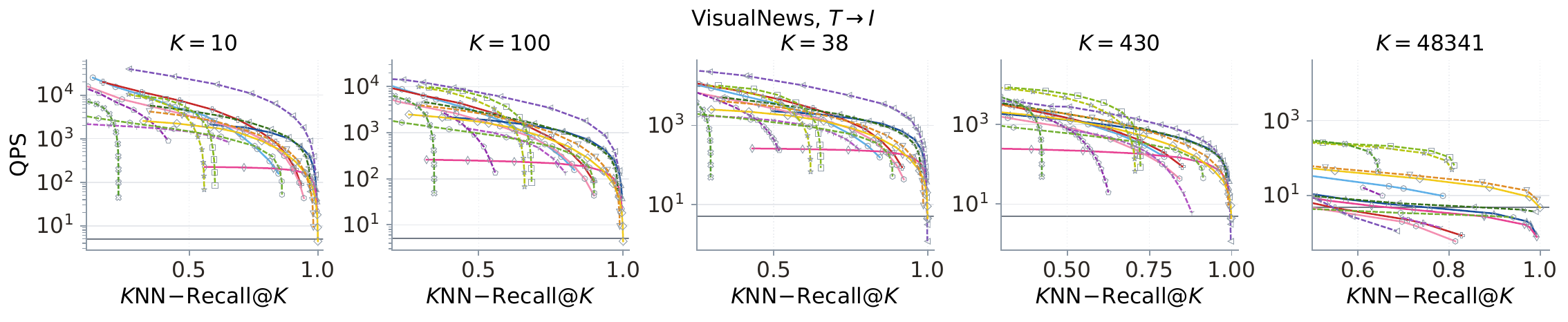}
    \includegraphics[width=\linewidth]{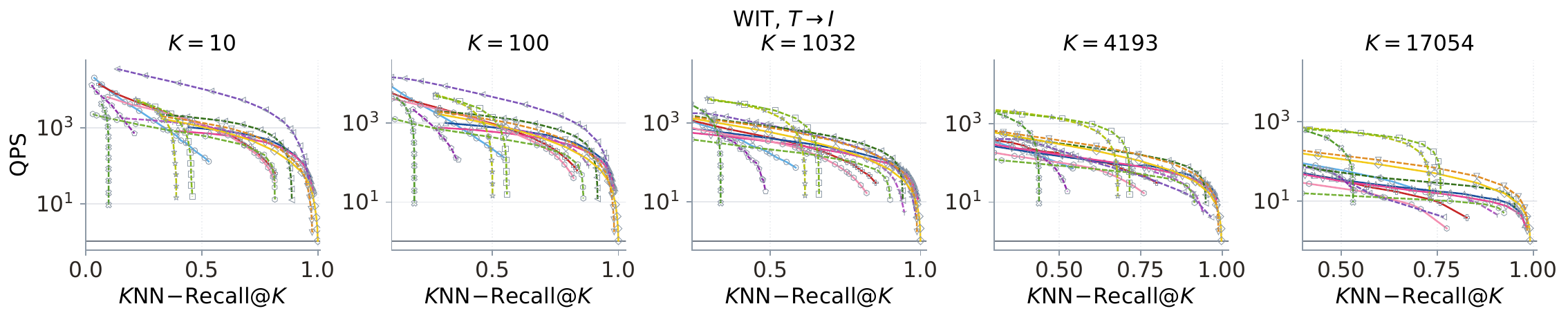}
    \includegraphics[width=\linewidth]{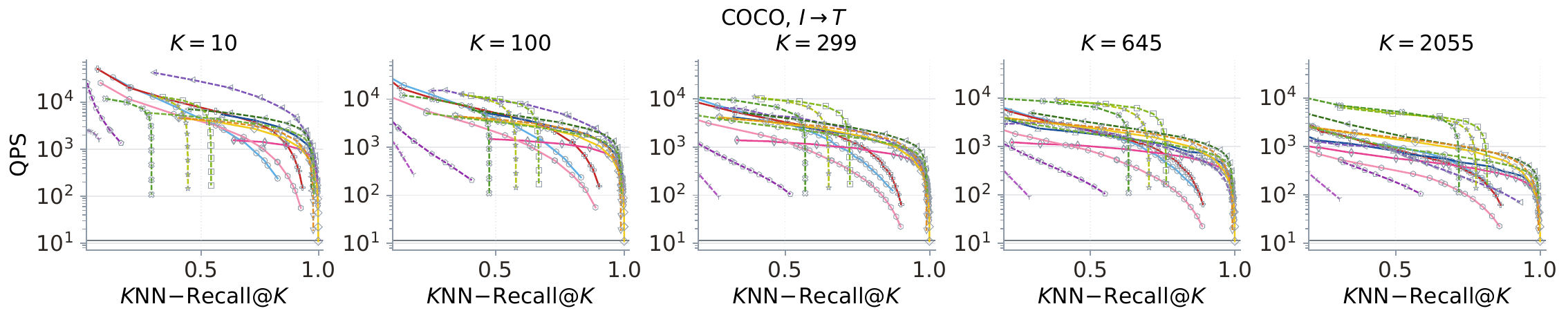}
    \includegraphics[width=\linewidth]{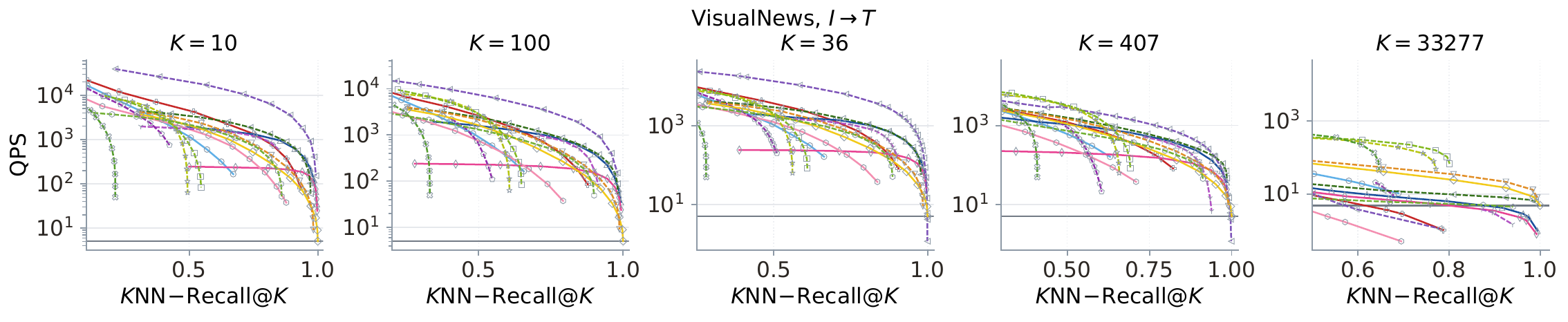}
    \includegraphics[width=0.5\linewidth]{figure/decoupling_legend.pdf}
  \caption{\(K\)NN-Recall@\(K\)--QPS frontiers for decoupled graph-search variants across
  workloads and directions. This generalizes
  Figure~\ref{fig:decoupling-speedup}(a).}
  \Description{}
  \label{fig:appendix-decoupling-knnrecall}
\end{figure}

\begin{figure}[H]
  \centering
    \includegraphics[width=\linewidth]{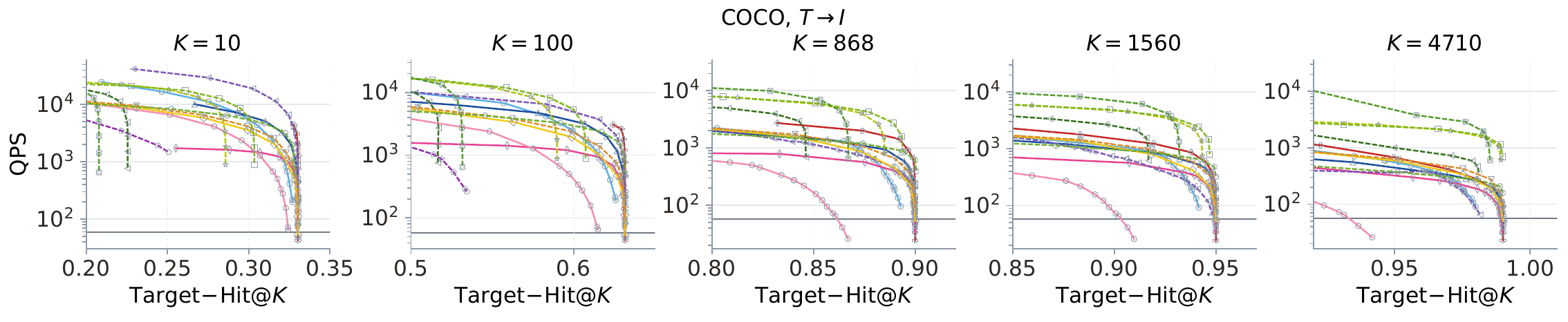}
    \includegraphics[width=\linewidth]{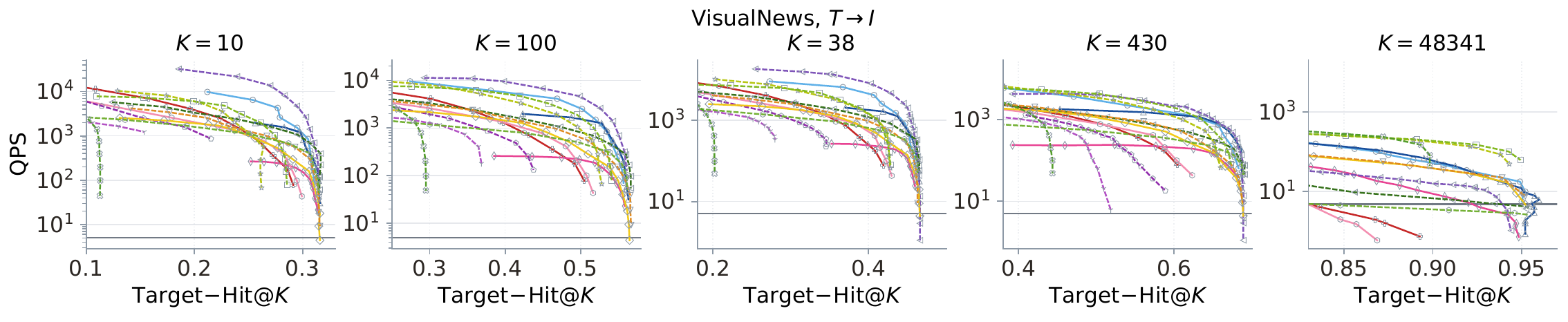}
    \includegraphics[width=\linewidth]{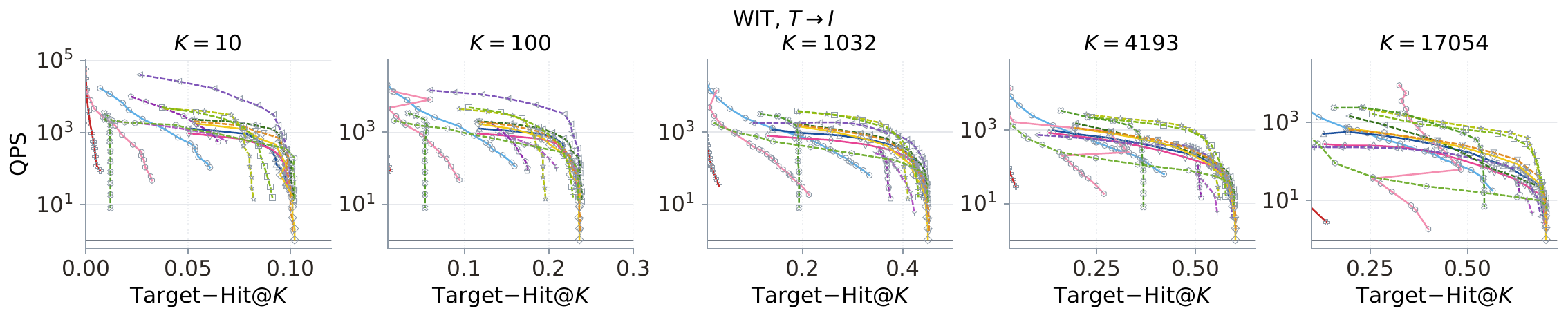}
    \includegraphics[width=\linewidth]{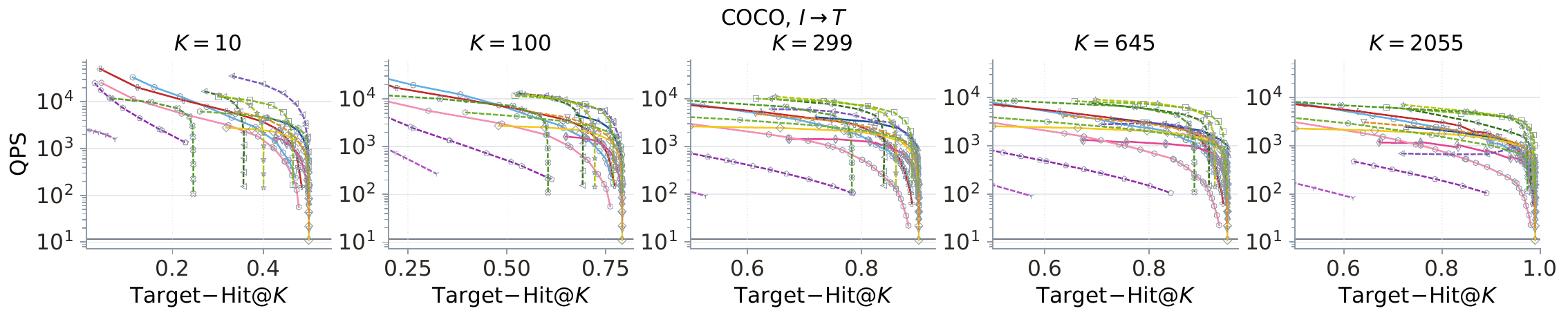}
    \includegraphics[width=\linewidth]{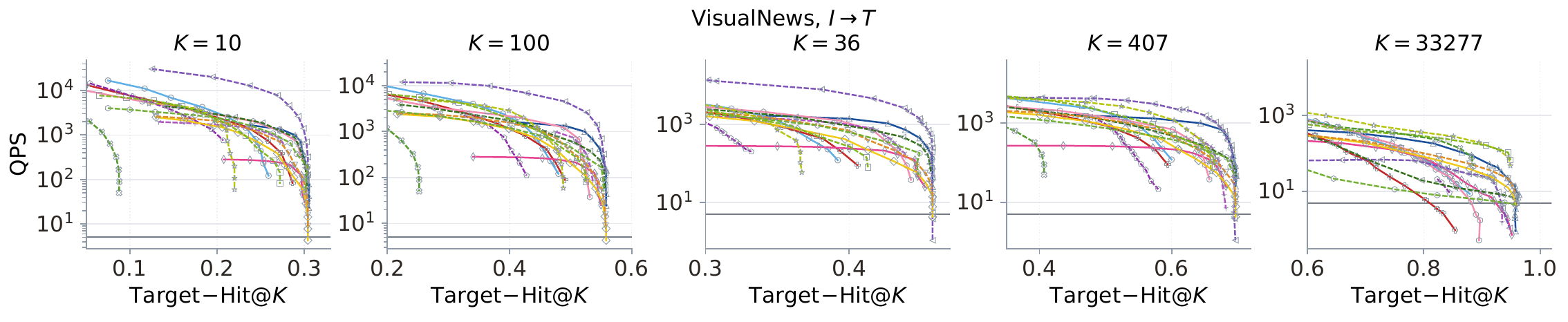}
    \includegraphics[width=0.5\linewidth]{figure/decoupling_legend.pdf}
  \caption{Target-Hit@\(K\)--QPS frontiers for decoupled graph-search variants across
  workloads and directions. This generalizes
  Figure~\ref{fig:decoupling-speedup}(a) under the task-level accuracy notion.}
  \Description{}
  \label{fig:appendix-decoupling-targethit}
\end{figure}

\begin{figure}[H]
  \centering
    \includegraphics[width=0.54\linewidth]{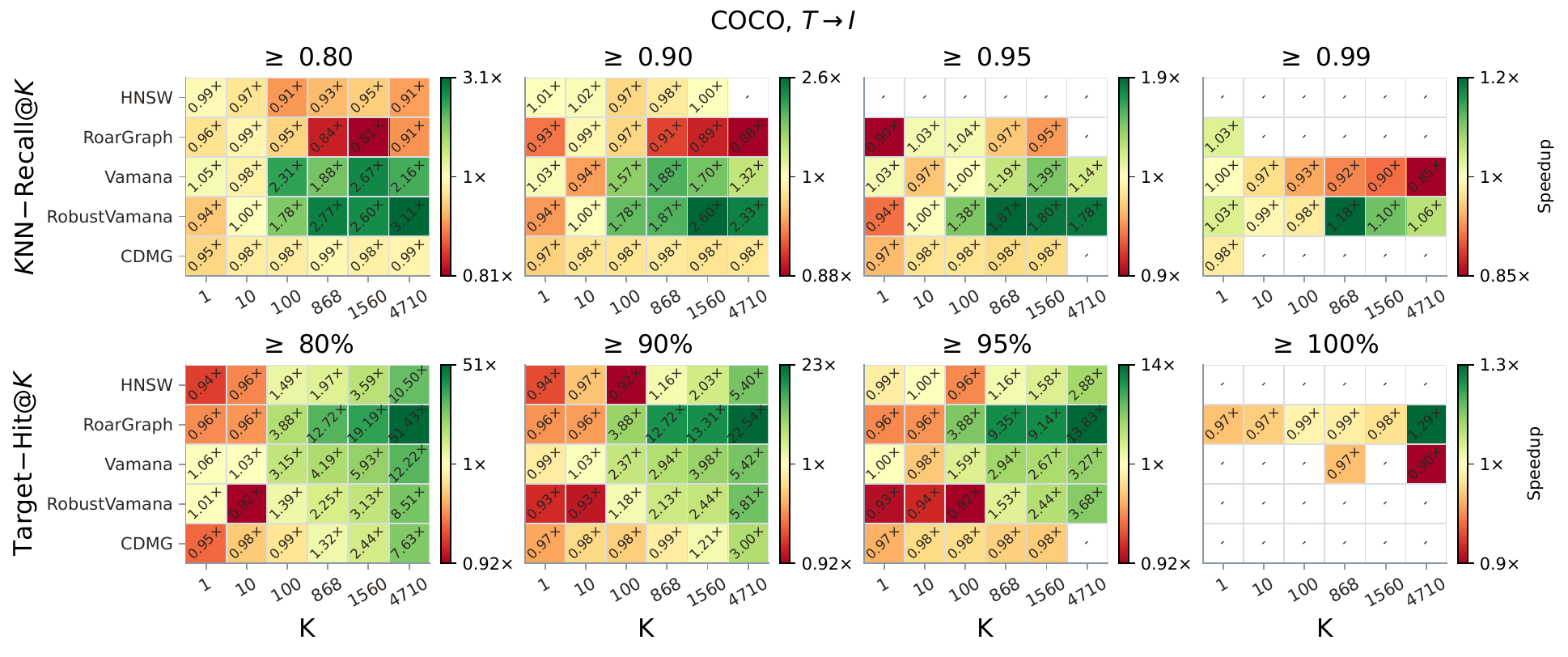}
    \includegraphics[width=0.54\linewidth]{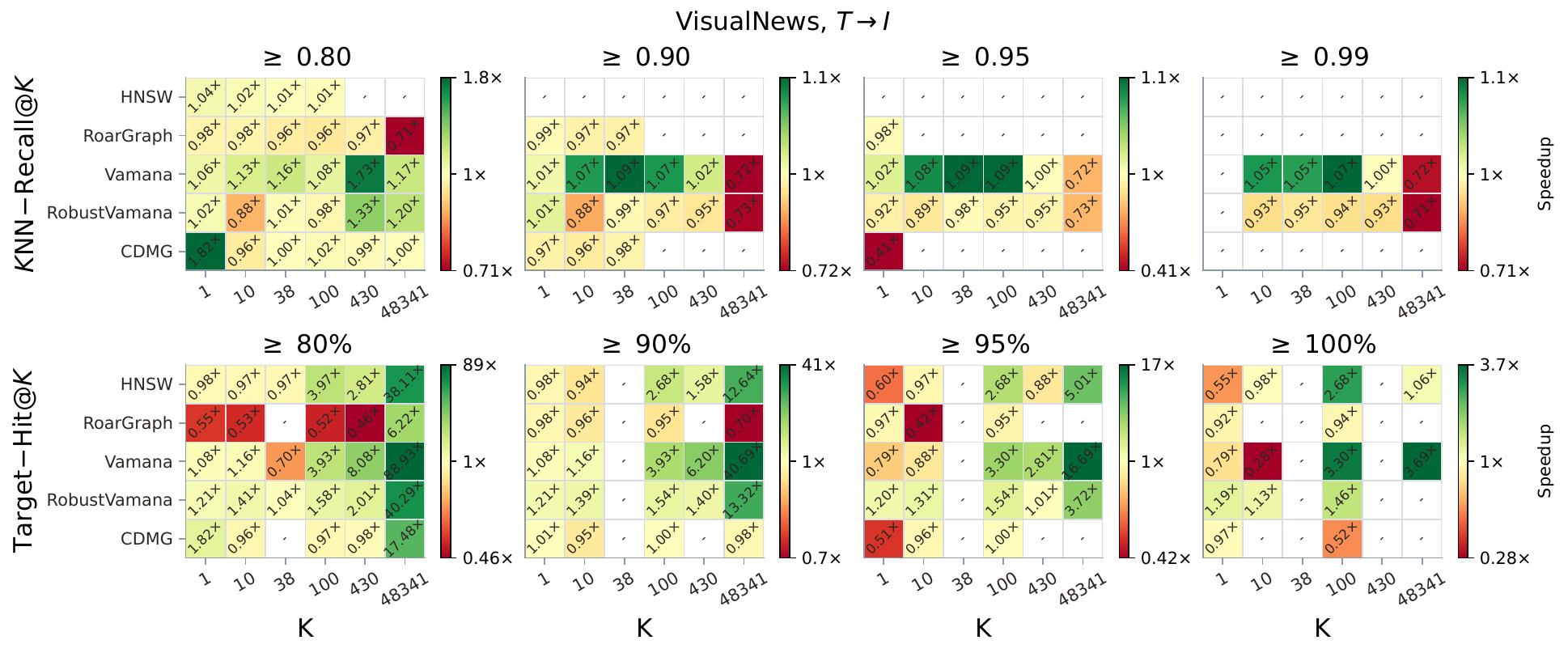}
    \includegraphics[width=0.54\linewidth]{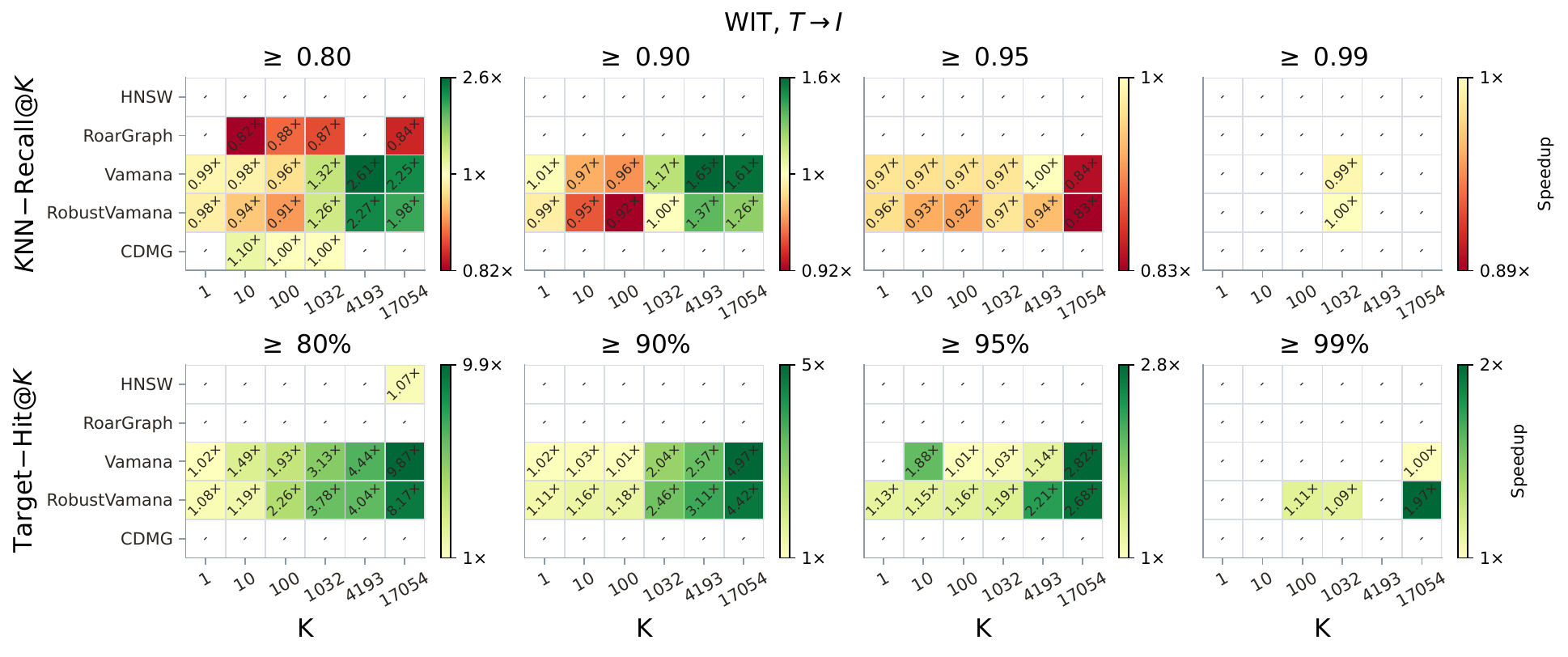}
    \includegraphics[width=0.54\linewidth]{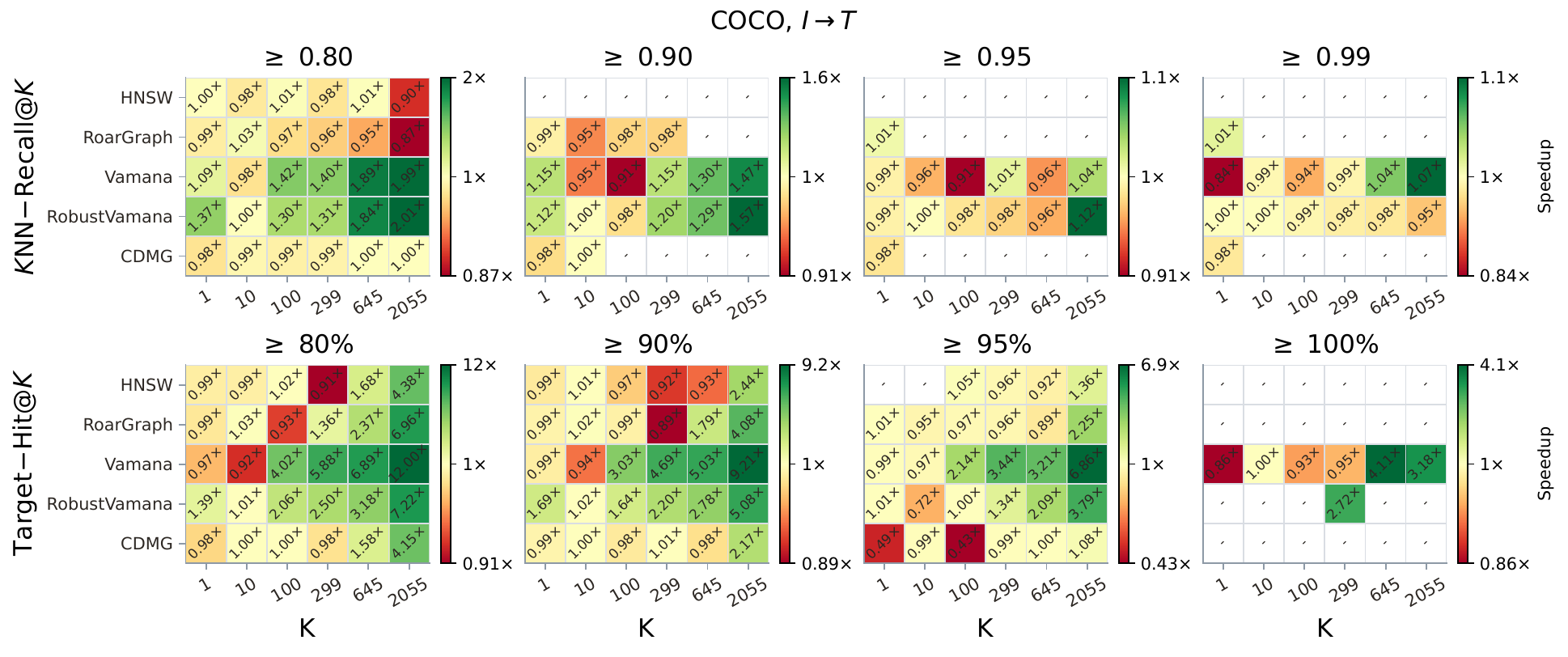}
    \includegraphics[width=0.54\linewidth]{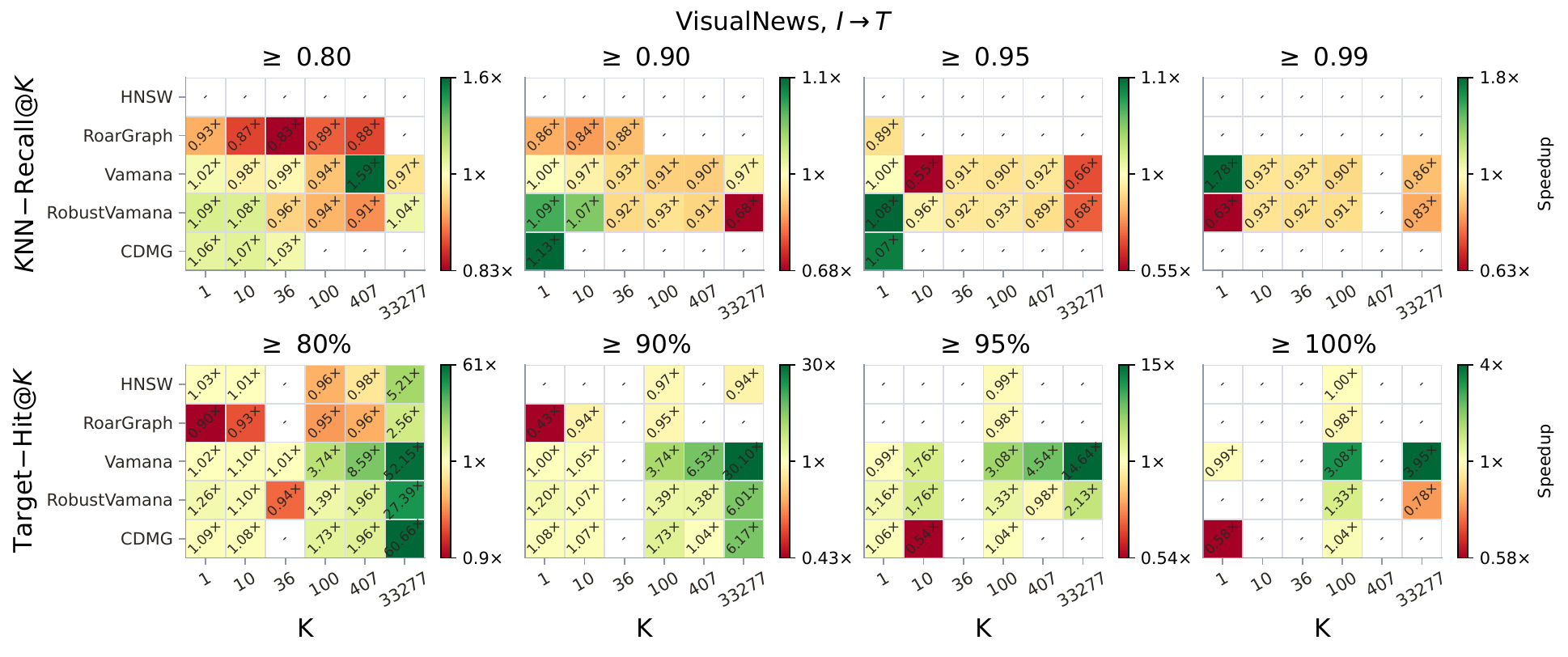}
  \caption{Throughput speedup of decoupled graph search over baseline graph search under \(K\)NN-Recall@\(K\) (top row of each panel) and Target-Hit@\(K\) (bottom row) targets, across datasets and directions (workloads in the order of Figure~\ref{fig:app-full-knn}). This
  generalizes Figure~\ref{fig:decoupling-speedup}(b). The speedup varies by graph index, accuracy target, and retrieval depth.}
  \Description{}
  \label{fig:appendix-decoupling-speedup}
\end{figure}

\subsection{Image-to-Text Mutual Proximity}
\label{app:nn-distance-i2t}

\begin{figure}[H]
\centering
\includegraphics[width=0.6\linewidth]{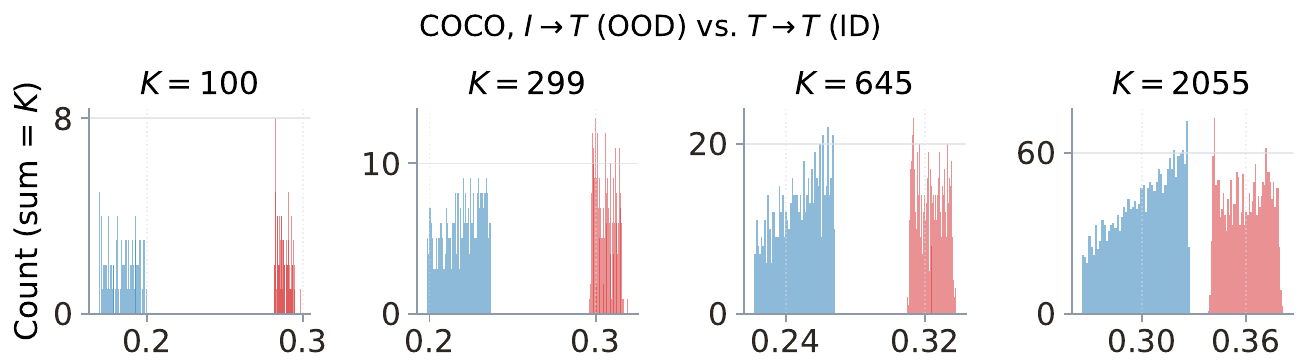}
\includegraphics[width=0.6\linewidth]{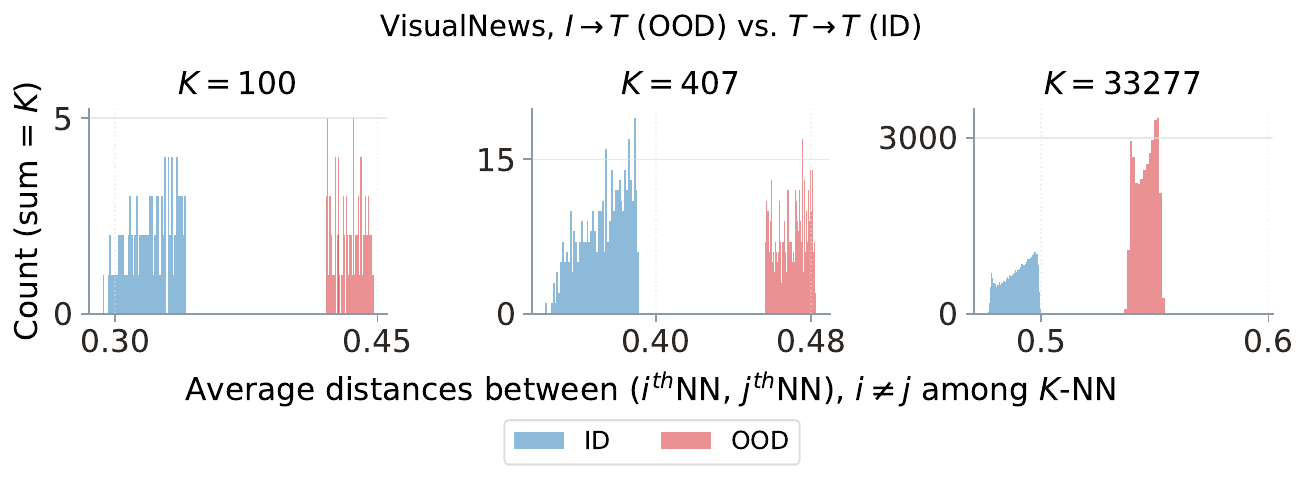}
\caption{Distribution of average pairwise distances among \(K\)NN for ID \((T \rightarrow T)\) and OOD \((I \rightarrow T)\) queries on COCO and VisualNews, as in Figure~\ref{fig:ood-nndist}. WIT has no \(I\!\to\!T\) workload.}
\Description{}
\label{fig:app-nn-distance-i2t}
\end{figure}

\subsection{Image-to-Text Routing Effort}
\label{app:ood-routing-i2t}

\begin{figure}[H]
\centering
\begin{subfigure}[t]{0.2\linewidth}
\centering
\includegraphics[width=\linewidth]{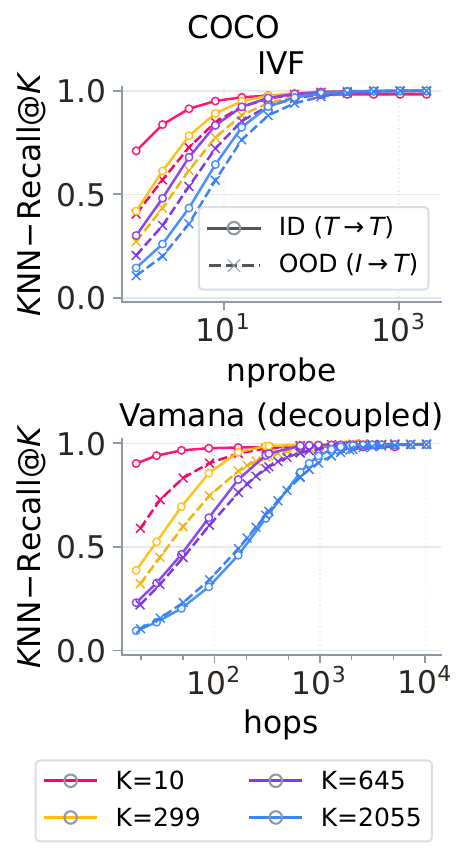}
\end{subfigure}
\hspace{0.04\linewidth}
\begin{subfigure}[t]{0.2\linewidth}
\centering
\includegraphics[width=\linewidth]{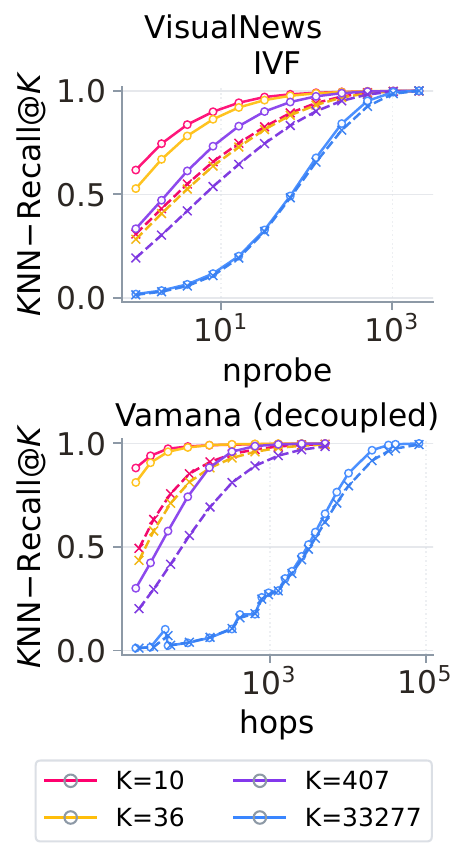}
\end{subfigure}
\caption{\(K\)NN-Recall@\(K\) versus routing effort for ID \((T \rightarrow T)\) and OOD \((I \rightarrow T)\) queries on COCO and VisualNews, as in Figure~\ref{fig:ood-routing}. WIT has no \(I\!\to\!T\) workload.}
\Description{}
\label{fig:app-ood-routing-i2t}
\end{figure}

\section{Multi-Threaded Recall--QPS Frontiers}
\label{app:mt-frontiers}

\begin{figure}[H]
  \centering
  \includegraphics[width=\textwidth]{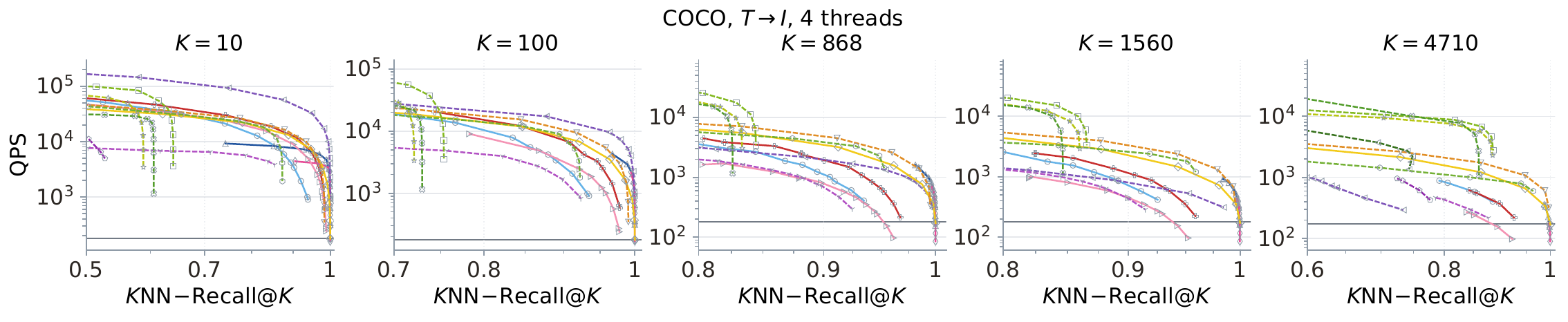}
  \includegraphics[width=\textwidth]{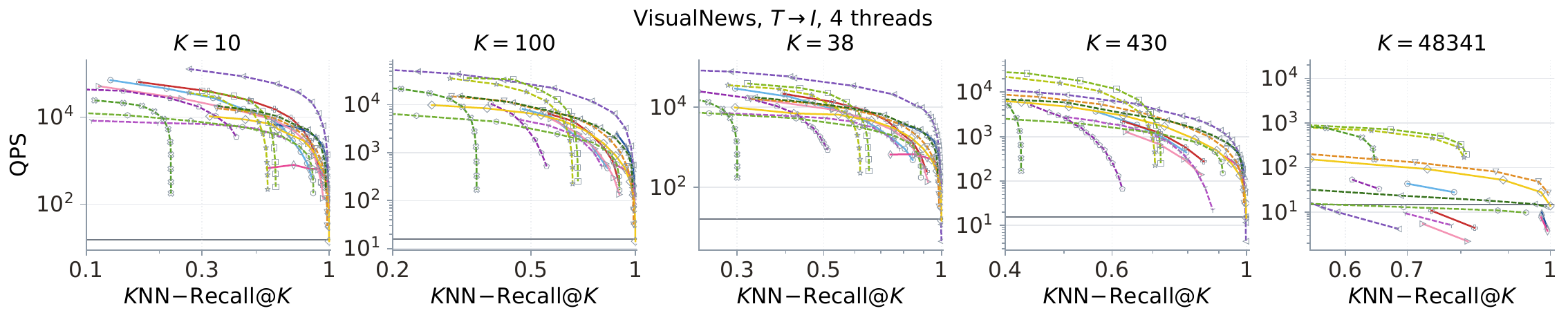}
  \includegraphics[width=\textwidth]{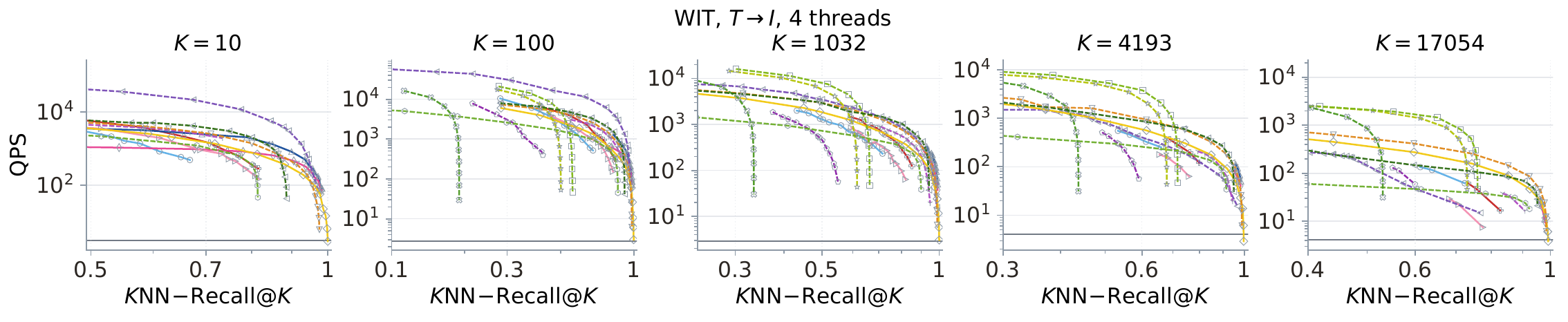}
  \includegraphics[width=\textwidth]{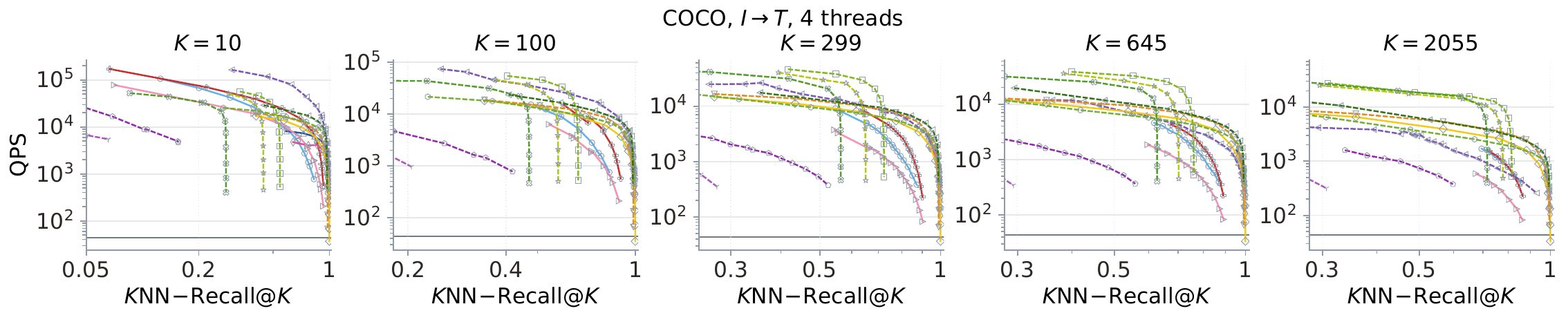}
  \includegraphics[width=\textwidth]{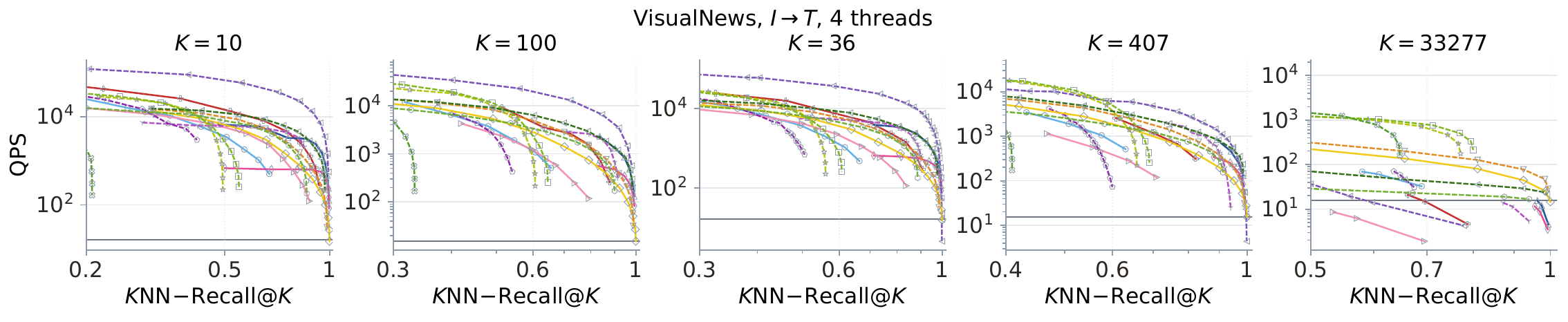}
  \includegraphics[width=\textwidth]{figure/frontier_legend.pdf}
  \caption{\(K\)NN-Recall@\(K\)--QPS frontiers with \(T=4\) search threads (Section~\ref{app:multithread}).}
  \Description{}
  \label{fig:app-mt-knn-4}
\end{figure}

\begin{figure}[H]
  \centering
  \includegraphics[width=\textwidth]{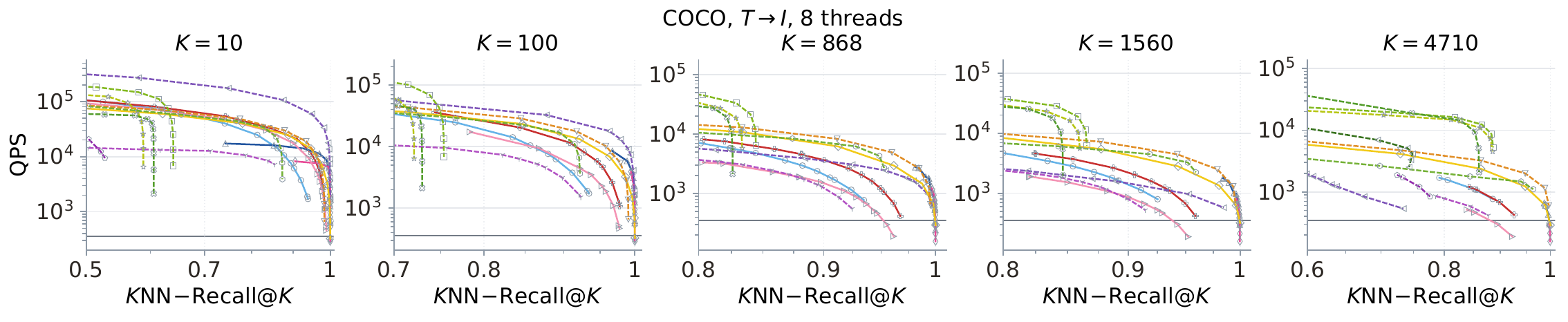}
  \includegraphics[width=\textwidth]{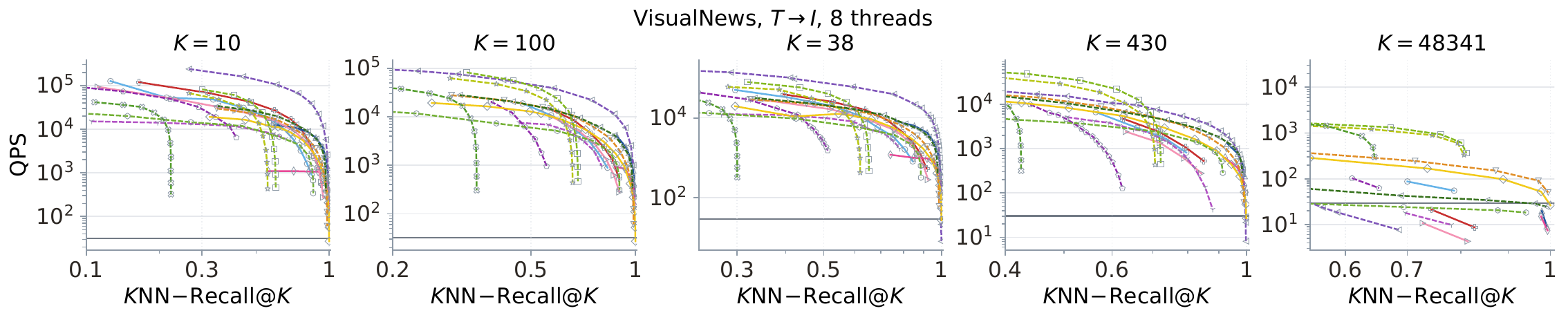}
  \includegraphics[width=\textwidth]{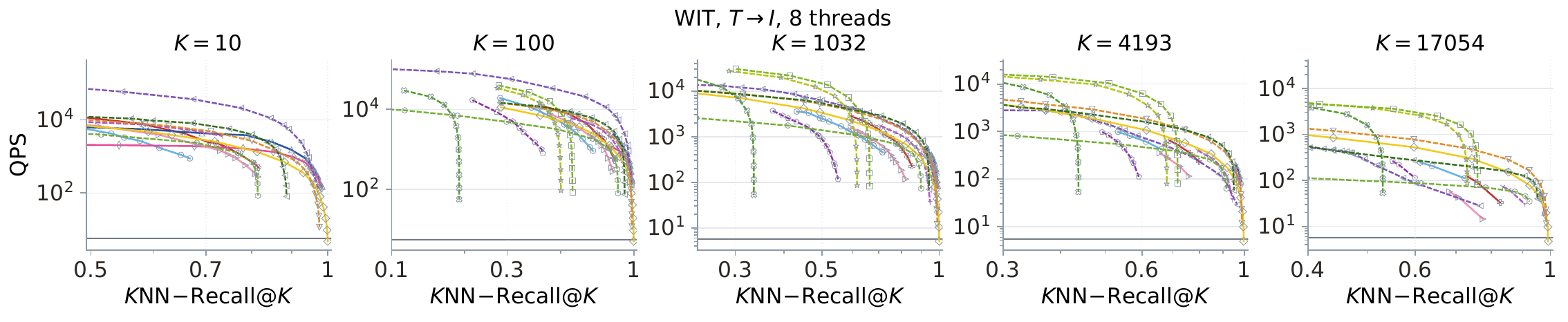}
  \includegraphics[width=\textwidth]{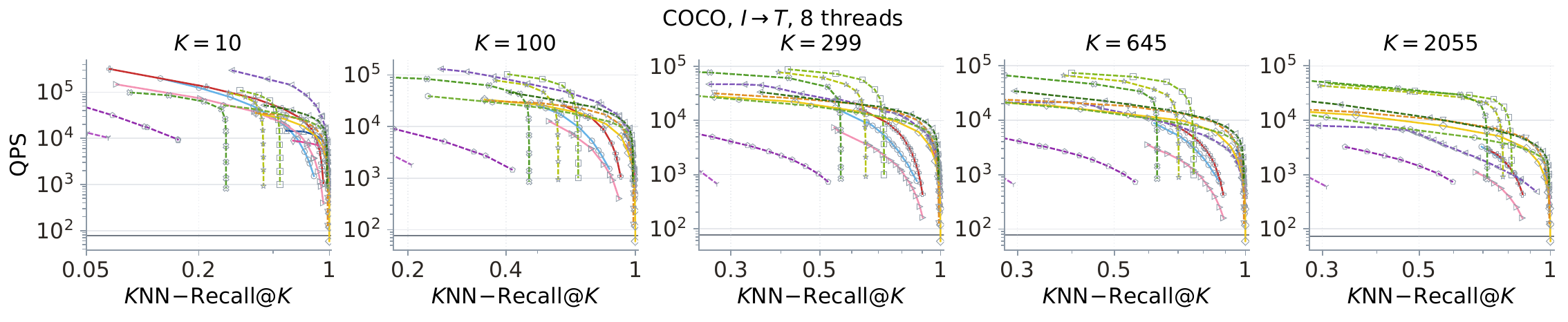}
  \includegraphics[width=\textwidth]{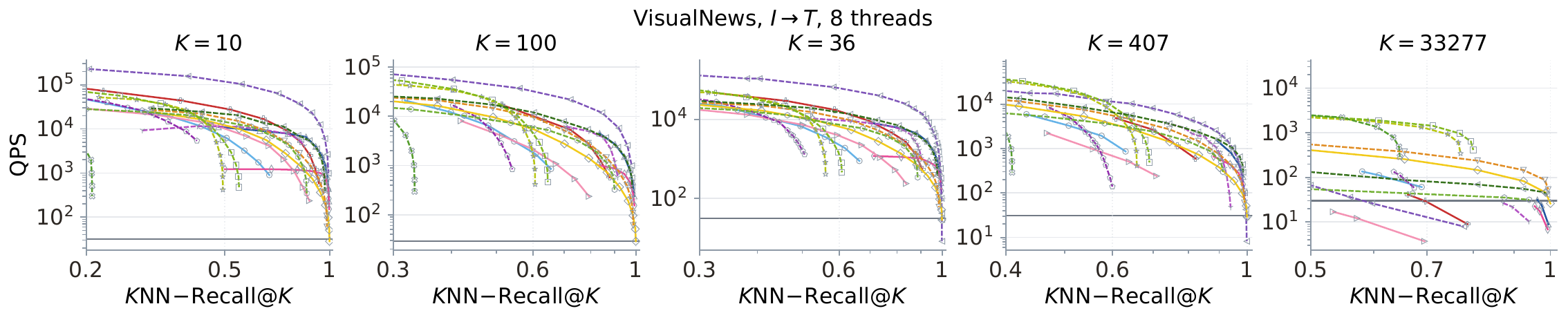}
  \includegraphics[width=\textwidth]{figure/frontier_legend.pdf}
  \caption{\(K\)NN-Recall@\(K\)--QPS frontiers with \(T=8\) search threads (Section~\ref{app:multithread}).}
  \Description{}
  \label{fig:app-mt-knn-8}
\end{figure}

\begin{figure}[H]
  \centering
  \includegraphics[width=\textwidth]{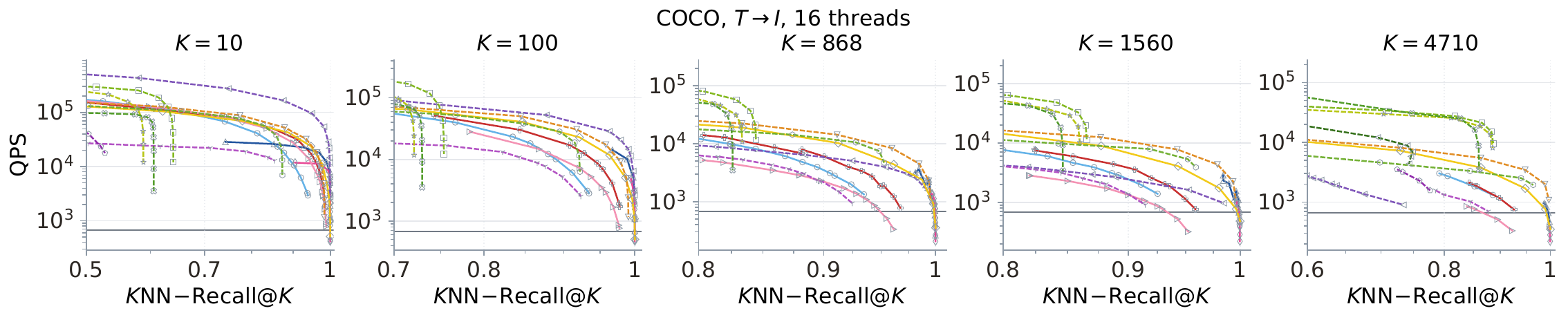}
  \includegraphics[width=\textwidth]{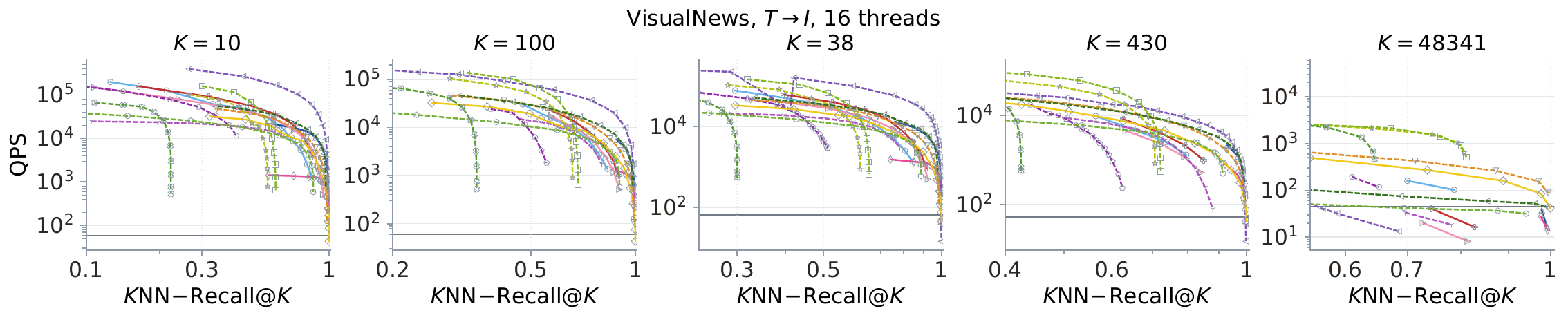}
  \includegraphics[width=\textwidth]{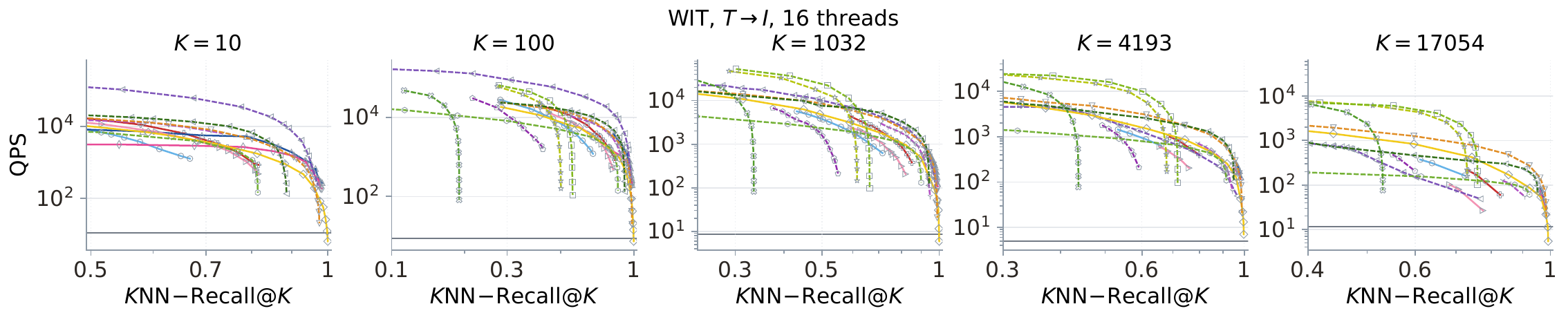}
  \includegraphics[width=\textwidth]{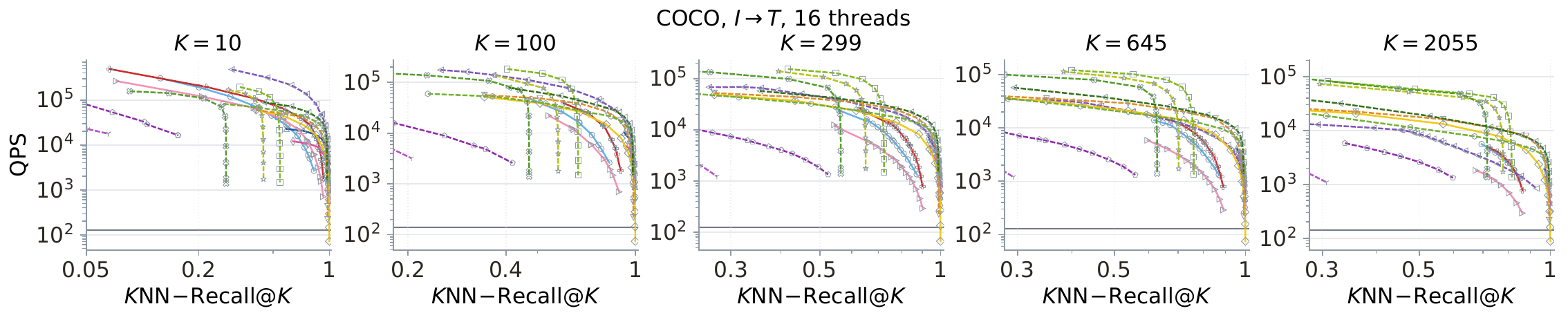}
  \includegraphics[width=\textwidth]{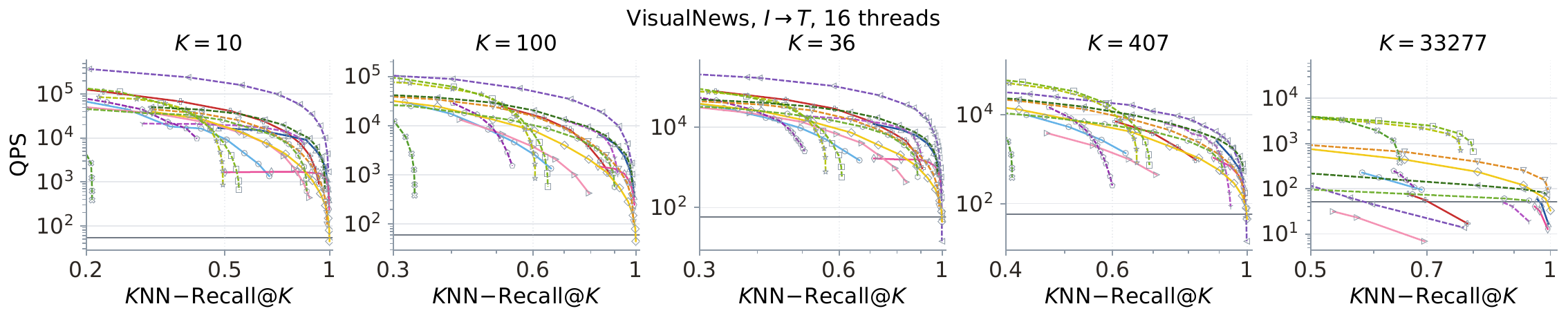}
  \includegraphics[width=\textwidth]{figure/frontier_legend.pdf}
  \caption{\(K\)NN-Recall@\(K\)--QPS frontiers with \(T=16\) search threads (Section~\ref{app:multithread}).}
  \Description{}
  \label{fig:app-mt-knn-16}
\end{figure}

\begin{figure}[H]
  \centering
  \includegraphics[width=\textwidth]{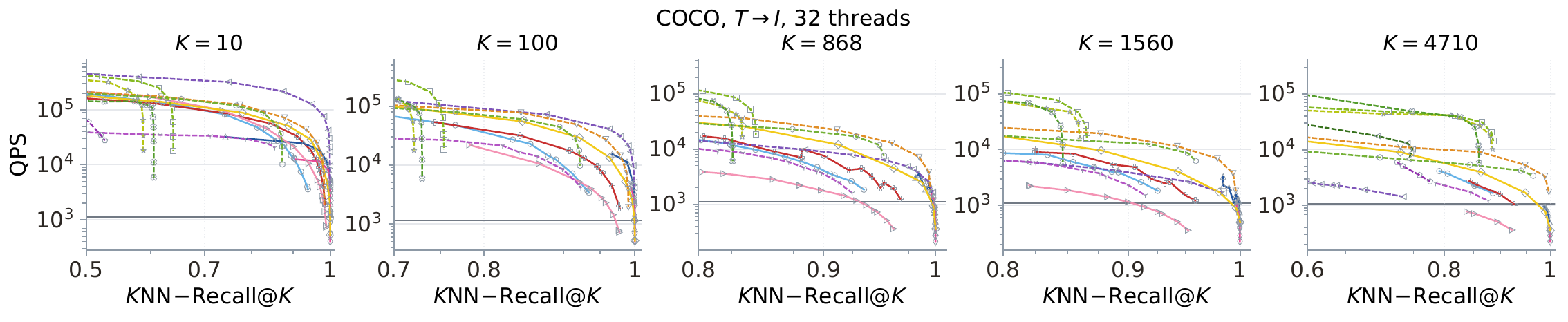}
  \includegraphics[width=\textwidth]{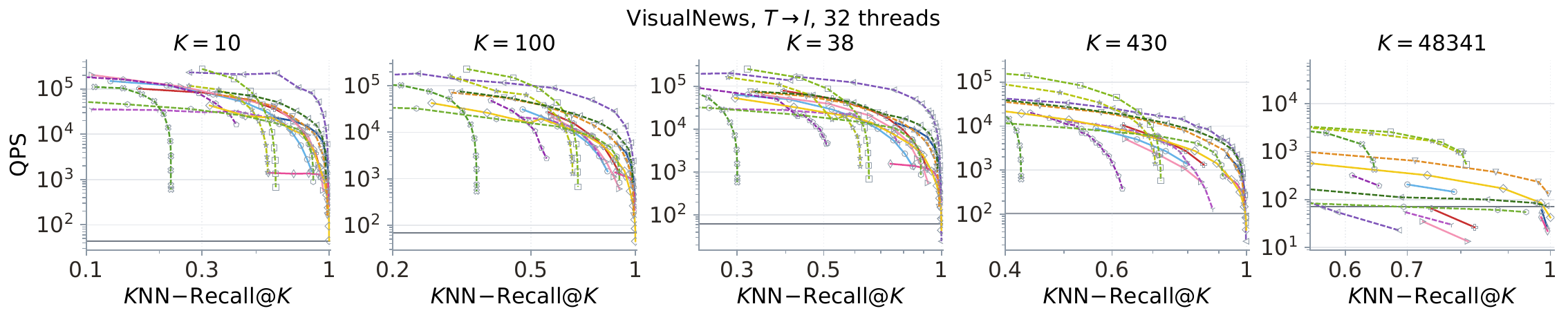}
  \includegraphics[width=\textwidth]{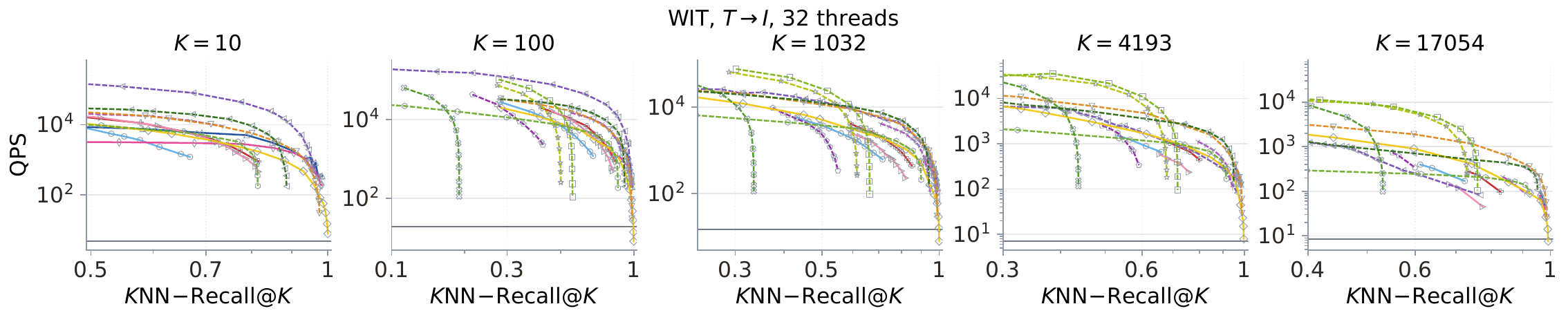}
  \includegraphics[width=\textwidth]{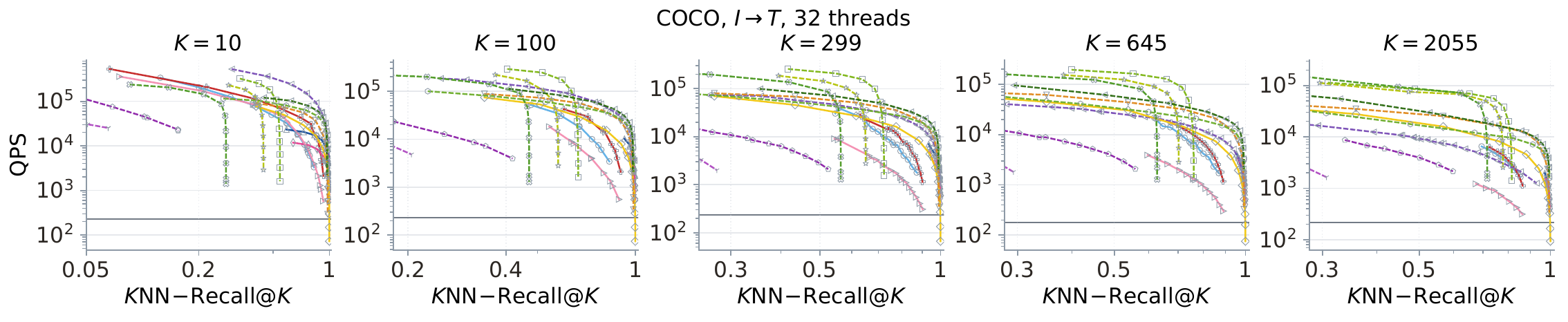}
  \includegraphics[width=\textwidth]{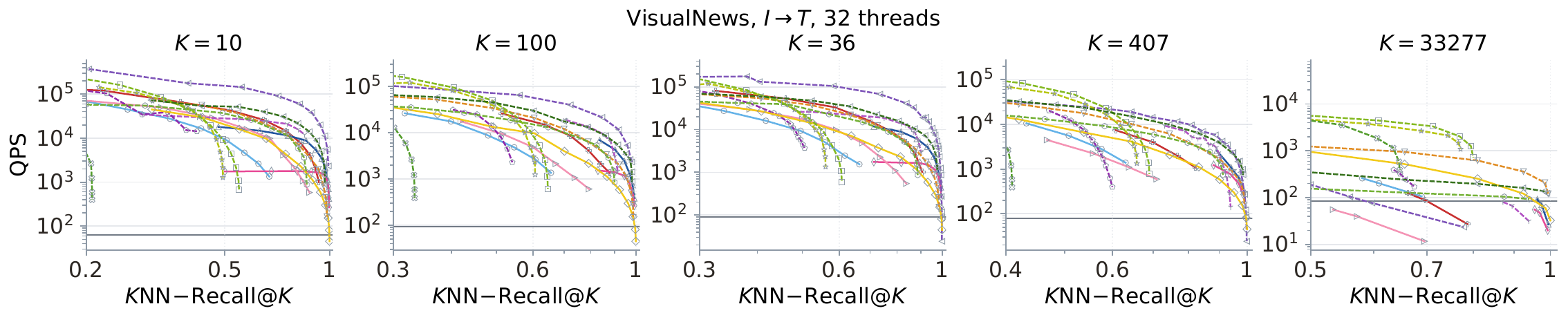}
  \includegraphics[width=\textwidth]{figure/frontier_legend.pdf}
  \caption{\(K\)NN-Recall@\(K\)--QPS frontiers with \(T=32\) search threads (Section~\ref{app:multithread}).}
  \Description{}
  \label{fig:app-mt-knn-32}
\end{figure}

\begin{figure}[H]
  \centering
  \includegraphics[width=\textwidth]{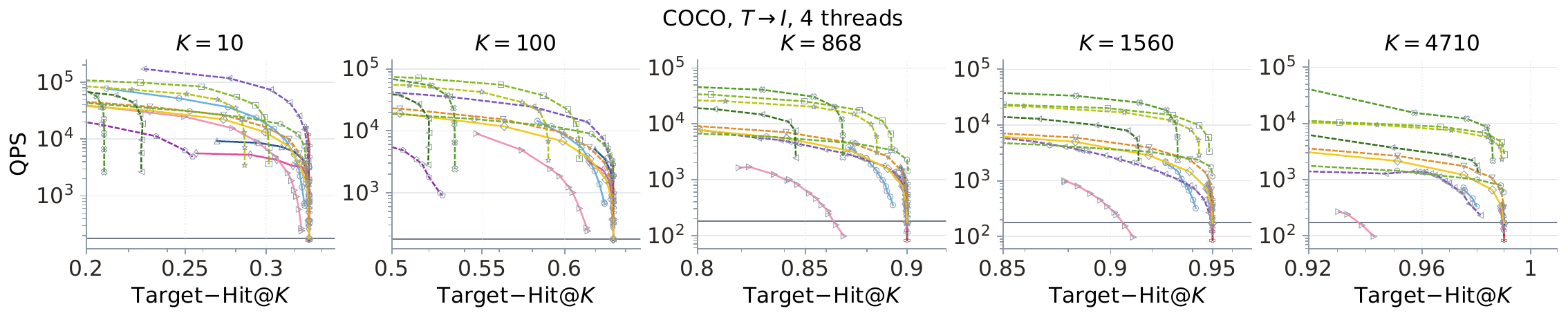}
  \includegraphics[width=\textwidth]{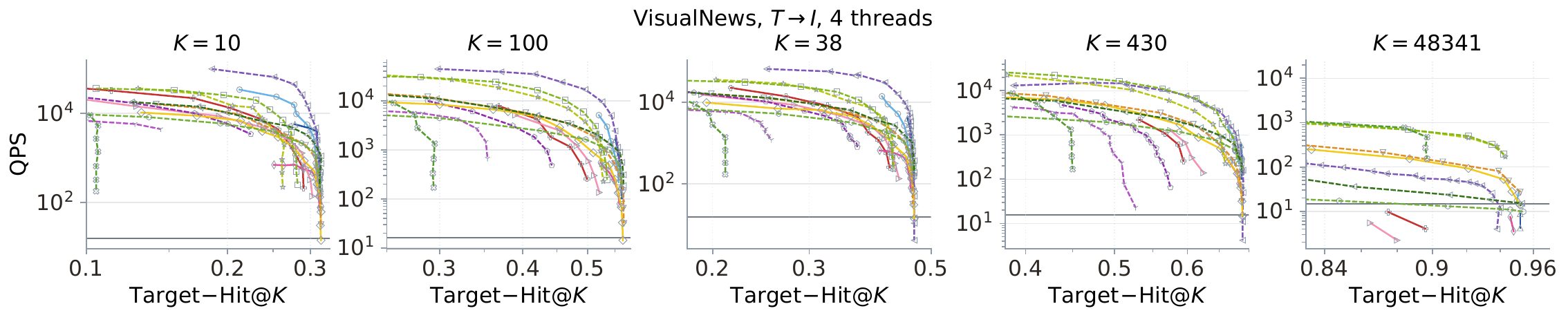}
  \includegraphics[width=\textwidth]{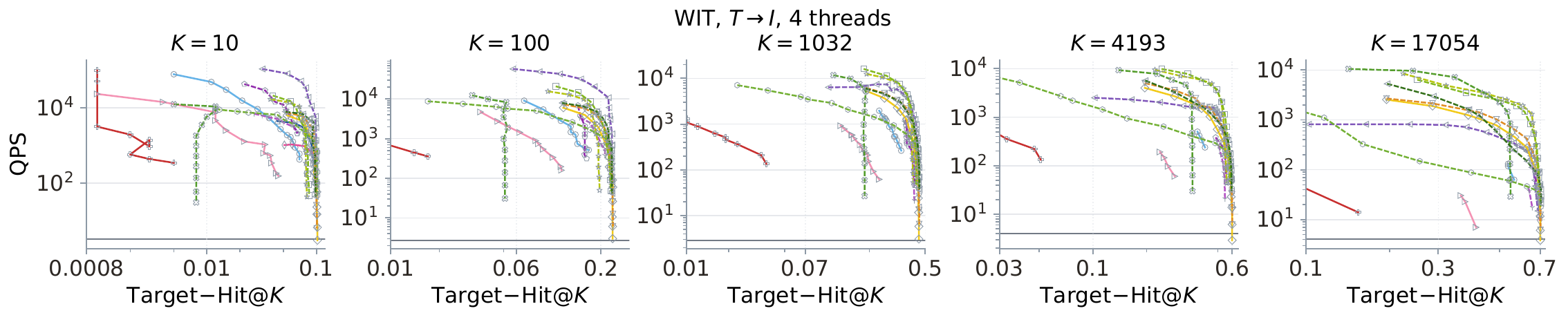}
  \includegraphics[width=\textwidth]{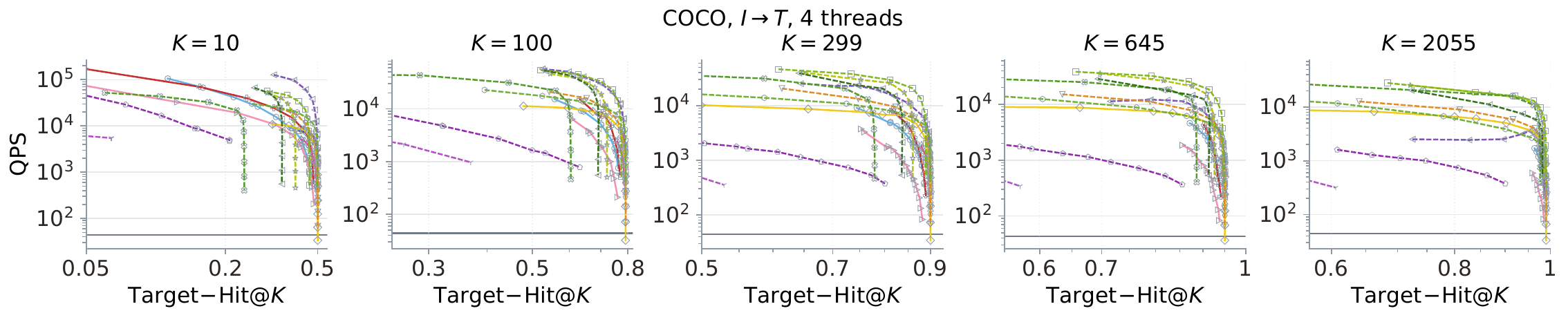}
  \includegraphics[width=\textwidth]{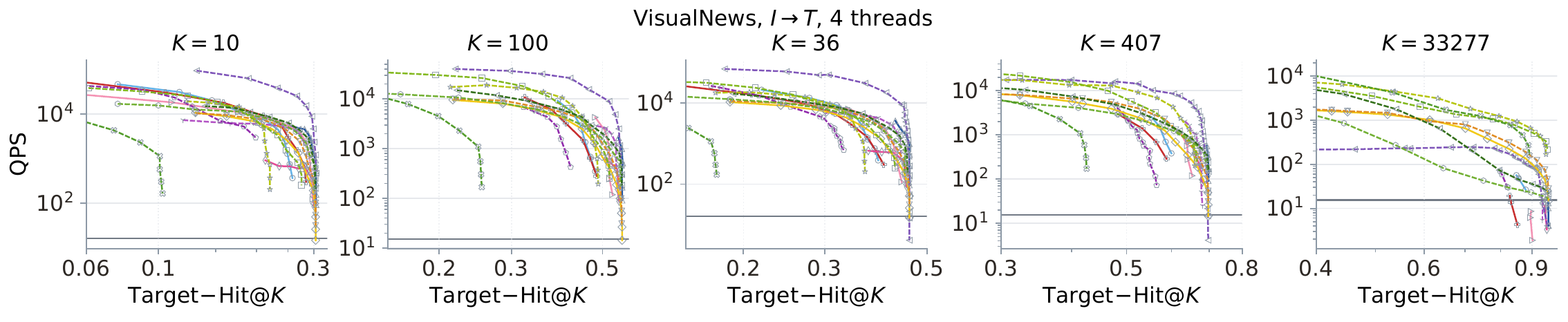}
  \includegraphics[width=\textwidth]{figure/frontier_legend.pdf}
  \caption{Target-Hit@\(K\)--QPS frontiers with \(T=4\) search threads (Section~\ref{app:multithread}).}
  \Description{}
  \label{fig:app-mt-hit-4}
\end{figure}

\begin{figure}[H]
  \centering
  \includegraphics[width=\textwidth]{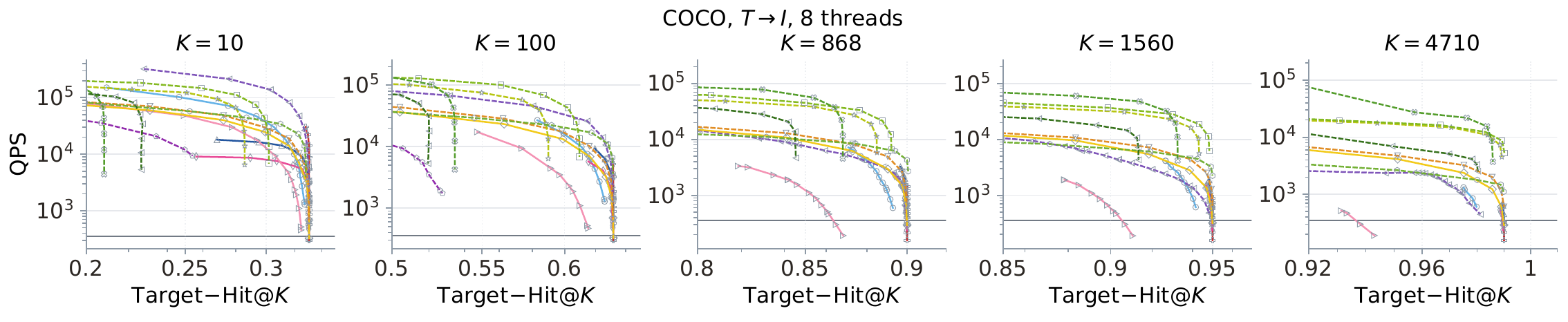}
  \includegraphics[width=\textwidth]{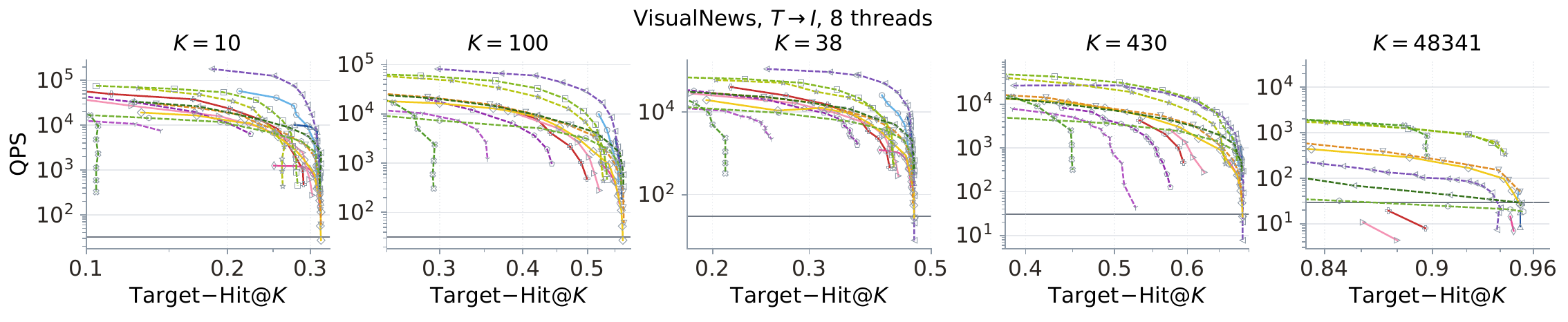}
  \includegraphics[width=\textwidth]{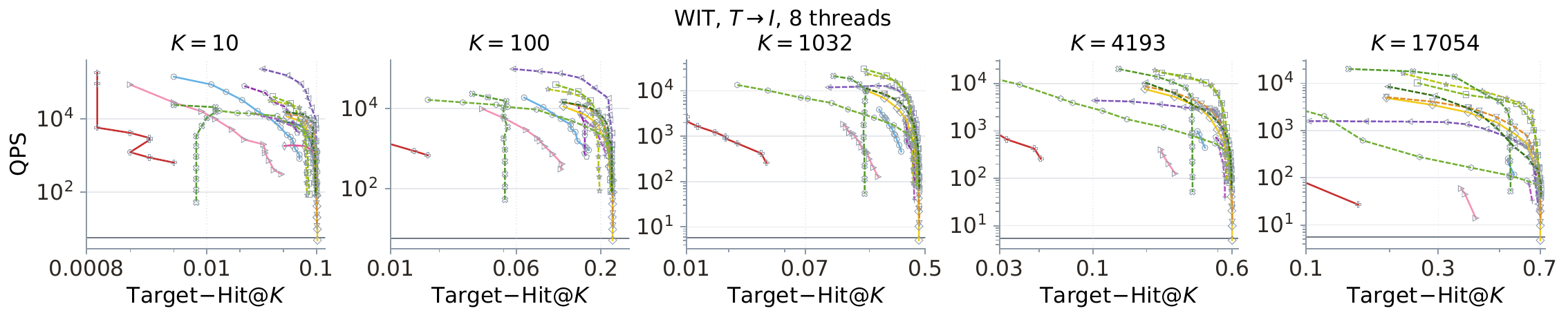}
  \includegraphics[width=\textwidth]{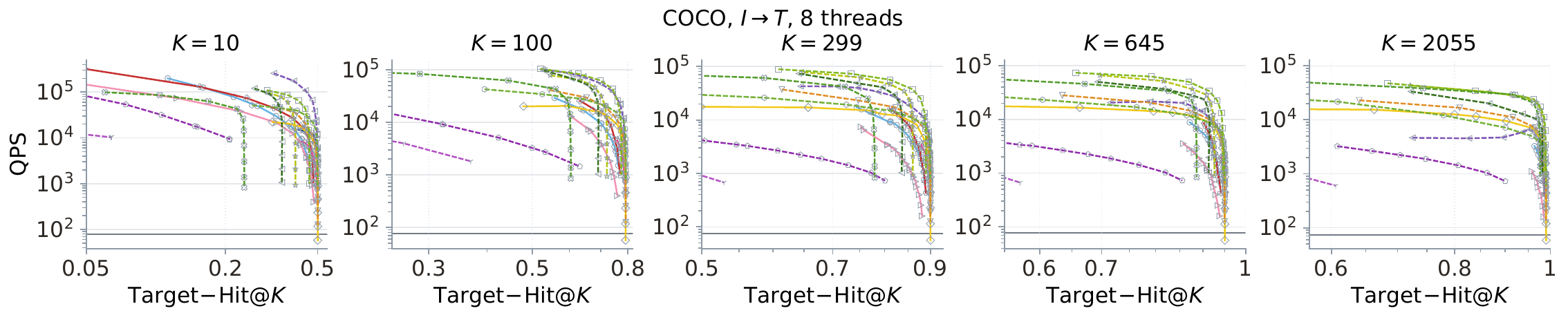}
  \includegraphics[width=\textwidth]{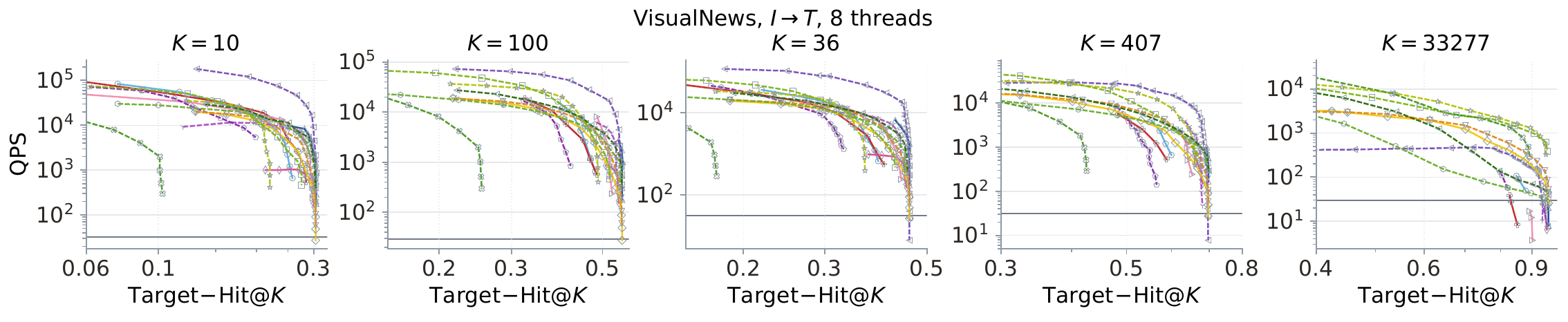}
  \includegraphics[width=\textwidth]{figure/frontier_legend.pdf}
  \caption{Target-Hit@\(K\)--QPS frontiers with \(T=8\) search threads (Section~\ref{app:multithread}).}
  \Description{}
  \label{fig:app-mt-hit-8}
\end{figure}

\begin{figure}[H]
  \centering
  \includegraphics[width=\textwidth]{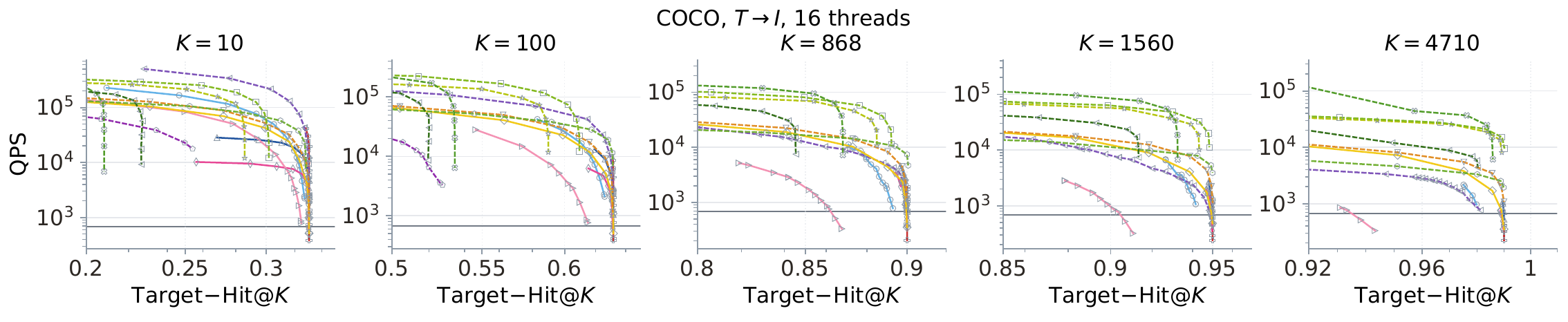}
  \includegraphics[width=\textwidth]{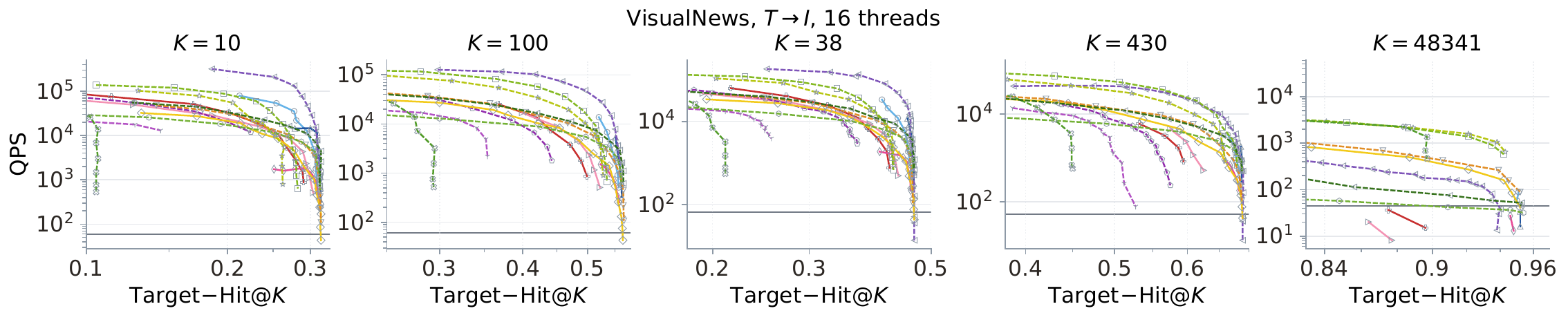}
  \includegraphics[width=\textwidth]{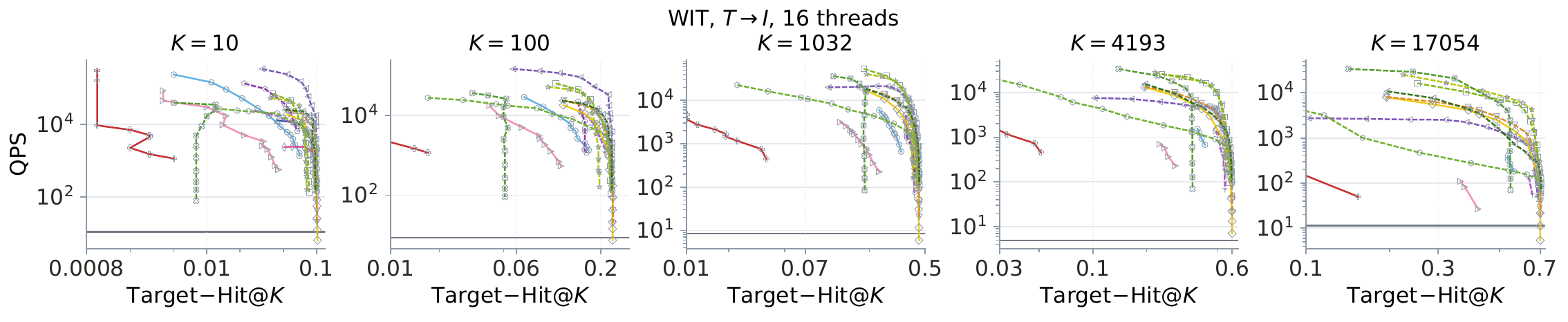}
  \includegraphics[width=\textwidth]{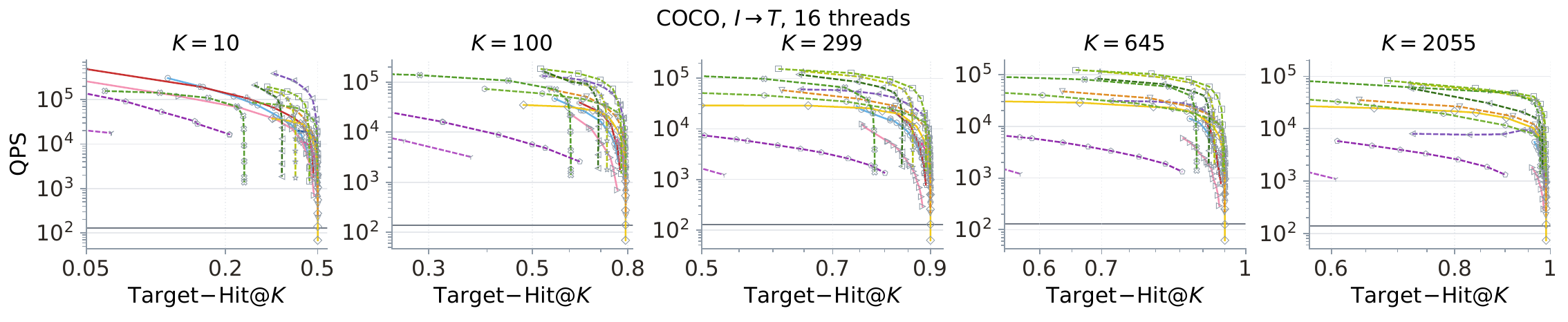}
  \includegraphics[width=\textwidth]{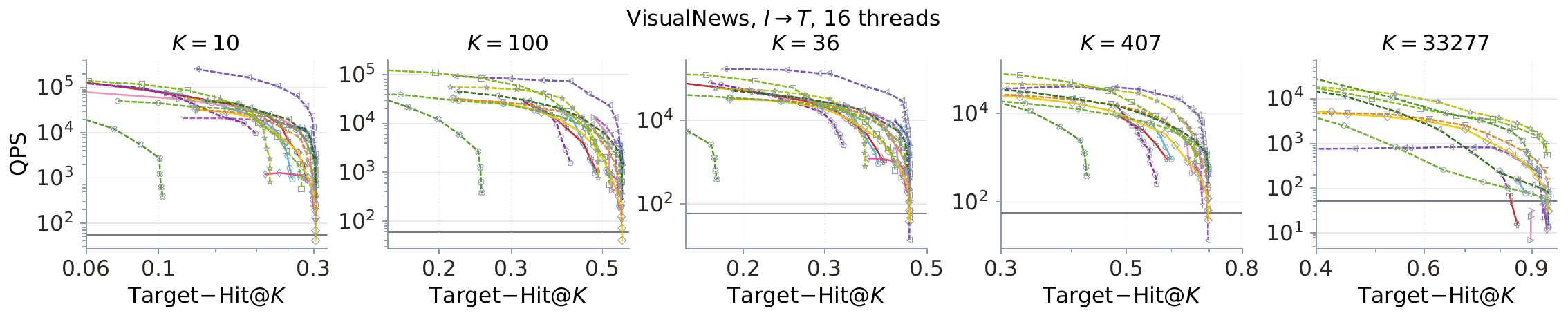}
  \includegraphics[width=\textwidth]{figure/frontier_legend.pdf}
  \caption{Target-Hit@\(K\)--QPS frontiers with \(T=16\) search threads (Section~\ref{app:multithread}).}
  \Description{}
  \label{fig:app-mt-hit-16}
\end{figure}

\begin{figure}[H]
  \centering
  \includegraphics[width=\textwidth]{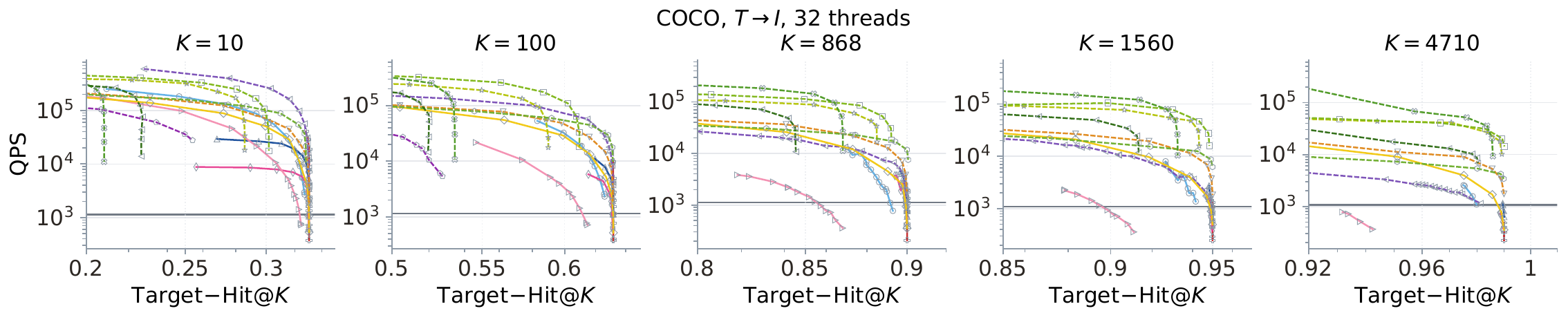}
  \includegraphics[width=\textwidth]{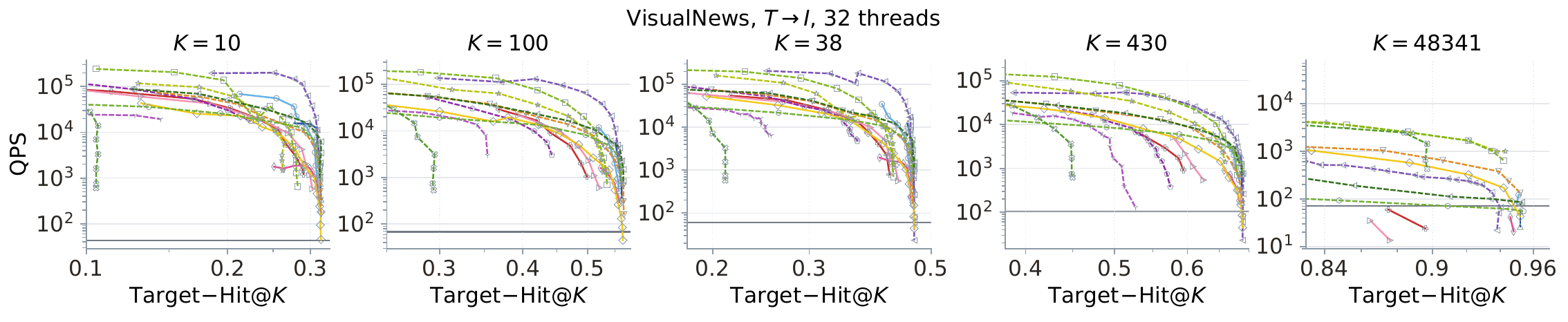}
  \includegraphics[width=\textwidth]{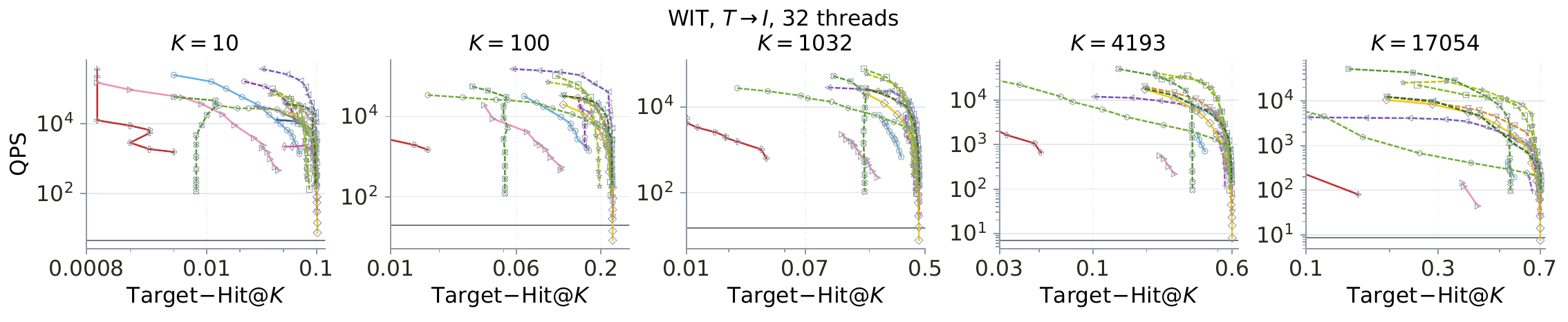}
  \includegraphics[width=\textwidth]{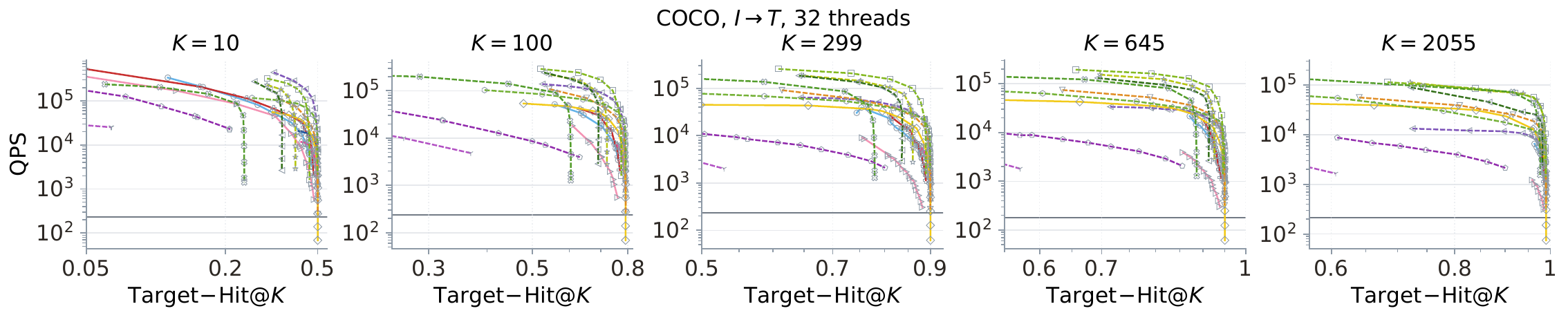}
  \includegraphics[width=\textwidth]{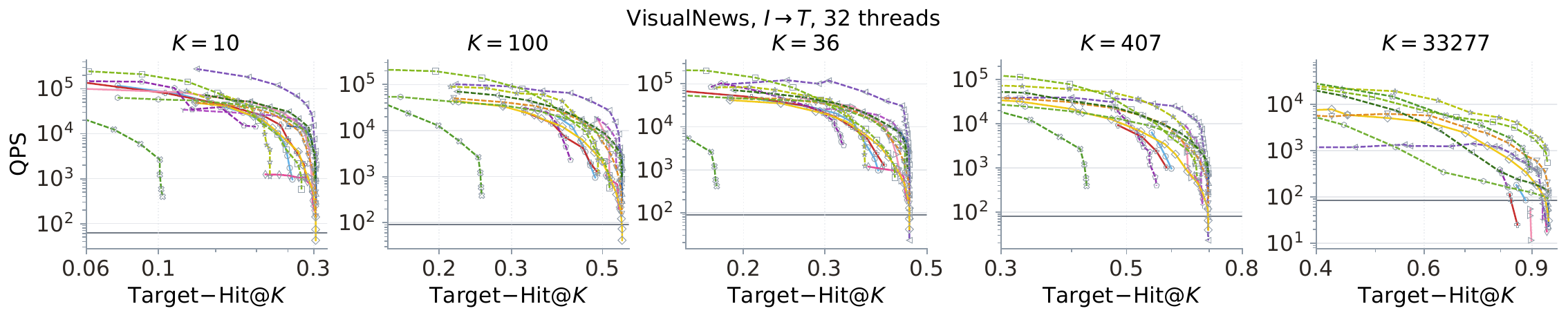}
  \includegraphics[width=\textwidth]{figure/frontier_legend.pdf}
  \caption{Target-Hit@\(K\)--QPS frontiers with \(T=32\) search threads (Section~\ref{app:multithread}).}
  \Description{}
  \label{fig:app-mt-hit-32}
\end{figure}

\end{document}